\documentclass[journal,onecolumn]{IEEEtran}
\usepackage[T1]{fontenc}
\usepackage{amsmath,amssymb,mathtools}
\usepackage{cite}
\usepackage{pgfplots}
\usepackage{placeins}
\pgfplotsset{compat=1.18}
\usepgfplotslibrary{groupplots}
\definecolor{titblue}{HTML}{0072B2}
\definecolor{titorange}{HTML}{D55E00}
\definecolor{titgreen}{HTML}{009E73}
\definecolor{titblack}{HTML}{222222}
\definecolor{titgray}{HTML}{888888}
\usepackage[colorlinks=true,linkcolor=blue,citecolor=blue,urlcolor=blue]{hyperref}
\allowdisplaybreaks[1]
\newtheorem{theorem}{Theorem}[section]
\newtheorem{lemma}[theorem]{Lemma}
\newtheorem{proposition}[theorem]{Proposition}

\newtheorem{remark}[theorem]{Remark}
\newenvironment{proof}[1][\IEEEproofname]{\begin{IEEEproof}[#1]}{\end{IEEEproof}}
\newcommand{\E}{\mathbf E}

\newcommand{\C}{\mathbb C}
\newcommand{\R}{\mathbb R}
\newcommand{\tr}{\operatorname{tr}}
\newcommand{\diag}{\operatorname{diag}}
\newcommand{\Var}{\operatorname{Var}}
\newcommand{\rank}{\operatorname{rank}}

\newcommand{\Id}{\mathbf I}
\newcommand{\bA}{\mathbf A}
\newcommand{\bX}{\mathbf X}
\newcommand{\bS}{\mathbf S}
\newcommand{\bF}{\mathbf F}
\newcommand{\bP}{\mathbf P}
\newcommand{\bs}{\mathbf s}
\newcommand{\bB}{\mathbf B}
\newcommand{\bC}{\mathbf C}
\newcommand{\bD}{\mathbf D}
\newcommand{\bM}{\mathbf M}
\newcommand{\bW}{\mathbf W}
\newcommand{\bY}{\mathbf Y}
\newcommand{\bH}{\mathbf H}
\newcommand{\bQ}{\mathbf Q}

\newcommand{\bG}{\mathbf G}
\newcommand{\bT}{\mathbf T}
\newcommand{\bK}{\mathbf K}
\newcommand{\bSigma}{\boldsymbol\Sigma}
\newcommand{\bu}{\mathbf u}
\newcommand{\bU}{\mathbf U}
\newcommand{\bv}{\mathbf v}
\newcommand{\bV}{\mathbf V}

\newcommand{\be}{\mathbf e}
\newcommand{\bt}{\mathbf t}
\newcommand{\ba}{\mathbf a}
\newcommand{\bw}{\mathbf w}
\newcommand{\bb}{\mathbf b}
\newcommand{\cC}{\mathcal C}
\newcommand{\cT}{\mathcal T}

\newcommand{\cH}{\mathcal H}
\newcommand{\cP}{\mathcal P}
\title{Mutual Information and Outage Analysis of Correlated Non-Gaussian MIMO Channels}
\author{}
\begin{document}
	
	\author{
		HUIQIN LI, XIAOYU LIU, 
		and GUANGMING PAN
		
		\thanks{This work was supported in part by the Priority Academic Program Development of Jiangsu Higher Education Institutions (Statistics), and the Open Project of the Nanjing Audit University Joint Lab for Statistics and Finance (Grant No. 2026JLSF303)}
		
		\thanks{Huiqin Li, School of Statistics and Data Science,
			Nanjing Audit University (e-mail: lihq@nau.edu.cn).}
		
		\thanks{Xiaoyu Liu, Department of Statistics and Data Science, School of Economics, Jinan University (e-mail: xyliu0075@jnu.edu.cn).}
		
		\thanks{Guangming Pan, Division of Mathematical Sciences, Nanyang Technological University (e-mail: gmpan@ntu.edu.sg).}
	}
	
\maketitle
\begin{abstract}
We analyze the mutual-information distribution and outage rates of real-valued MIMO channels with non-Gaussian coefficients and correlation at both the transmitter and receiver. As the number of antennas grows proportionally, we derive a Gaussian approximation with explicit bias and variance formulas. This approximation enables the evaluation of transmission rates at prescribed outage probabilities via only two scalar fixed-point equations, traces, and diagonal sums, avoiding costly numerical integration. We show that the non-Gaussian corrections depend not only on the fourth cumulant of the underlying coefficients but also on the coordinate orientations of the transmit and receive correlation factors. Consequently, channels sharing the exact same covariance structure can exhibit different outage-rate margins. These results are established through a central limit theorem for linear spectral statistics of separable channel Gram matrices under a finite fourth-moment condition, permitting non-diagonal correlation matrices. Numerical results confirm the theoretical predictions and demonstrate the robustness of the approximation, even for distributions with infinite higher-order moments.

\end{abstract}

\section{Introduction}
\label{sec:introduction}
Transmission rates at a prescribed outage probability depend on the
distribution of mutual information. When a channel remains fixed over a
codeword, its fluctuations matter alongside its average. This makes the
mutual-information distribution a central object in the analysis of
spatially correlated multiple-input multiple-output (MIMO) channels.

Separable channel models represent transmit and receive correlation by
two deterministic matrices. Their limiting spectral distributions give
deterministic approximations of mutual information per antenna. Tulino,
Lozano and Verd\'u \cite{TulinoLozanoVerdu2005} studied antenna correlation
in a model that also includes nonseparable variance profiles. Couillet,
Debbah and Silverstein \cite{CouilletDebbahSilverstein2011} derived
deterministic equivalents for correlated multiple-access channels and
used them to characterize rate regions and precoders. Wen et al.
\cite{WenEtAl2013} extended this analysis to non-Gaussian correlated
channels. These results describe first-order performance through
deterministic channel parameters.

Fluctuations around these deterministic approximations govern outage
performance. Simon, Moustakas and Marinelli
\cite{SimonMoustakasMarinelli2006} obtained exact generating-function
formulas for correlated Gaussian channels, and Hachem et al.
\cite{HachemEtAl2008TIT} established a central limit theorem with explicit
centering and variance for the Gaussian Kronecker model. McKay et al.
\cite{McKayEtAl2008} studied mutual-information distributions for MIMO
channels with orthogonal frequency-division multiplexing, and Zhang and
Song \cite{ZhangSong2023} treated double-scattering channels.
Large-deviation methods \cite{KazakopoulosEtAl2011} and Painlev\'e-based
analyses \cite{ChenMcKay2012,LiMcKayChen2013} give further descriptions of
the distribution and its tails.

Non-Gaussian channel coefficients introduce a further dependence on
their distribution. Hachem, Loubaton and Najim
\cite{HachemLoubatonNajim2008} obtained a central limit theorem for
information-theoretic statistics of matrices with independent entries
and a variance profile. Hachem et al.
\cite{HachemKharoufNajimSilverstein2012} treated non-centered models with
diagonal separable factors. Zhang and Song \cite{ZhangSong2022} evaluated
the bias for non-Gaussian, non-centered channels with a separable diagonal
variance profile and used it in mutual-information and outage
approximations. With two general non-diagonal correlation matrices, the
fourth-cumulant correction also depends on {the orientation of their factors.} We
characterize this dependence and its effect on outage rates in the real
separable channel model.

We derive a Gaussian approximation of mutual information for Gaussian
inputs and proportionally growing antenna arrays, with explicit bias
and variance formulas. These formulas give rates that attain a prescribed
fixed outage probability asymptotically and require two scalar fixed-point
equations, matrix traces and diagonal sums. While the deterministic center
depends on the correlation eigenvalues, the non-Gaussian corrections
also involve the eigenvectors in the coordinates of the independent
coefficients. Numerical comparisons show how these corrections change
outage curves and rate margins across antenna configurations,
signal-to-noise ratios and correlation strengths.

The eigenvector dependence arises because an orthogonal change of basis
preserves the law of a Gaussian array but generally changes the joint law
of a non-Gaussian array. Diagonal entries of deterministic matrix
functions record this dependence in the fourth-cumulant term. Channels
with the same {transmit and receive covariances} can therefore
have different mutual-information fluctuations and outage-rate margins.
{We examine this effect by varying the receive factor at fixed channel covariance.}

The analysis rests on a Gaussian approximation for linear spectral
statistics under a finite fourth-moment condition. We obtain explicit
mean and covariance formulas for non-Gaussian arrays with general
non-diagonal correlation matrices. A kernel that couples the diagonal
entries of deterministic resolvents at both ends of the channel gives
the fourth-cumulant correction. In the proof, the third-order terms
vanish after summation, and averaged coordinate estimates determine the
fourth-order contribution. Truncation controls the accumulated comparison
remainder as the antenna dimensions grow proportionally, with bounded
correlation norms.
Applied to mutual information, the kernel yields the bias and variance
corrections used to compute the outage-rate margin.

Section~\ref{sec:statement} specifies the channel model, assumptions and
deterministic quantities. We present the mutual-information distribution
and outage-rate approximation in Section~\ref{sec:mi-application}, and
assess them numerically in Section~\ref{sec:numerics}.
Section~\ref{sec:spectral-statistics} states the general approximation for
spectral statistics that underlies these formulas, with its proof in
Section~\ref{sec:strategy}. The appendices give the technical estimates and the proof of the
mutual-information result. Throughout the paper, $\|\cdot\|$, $\|\cdot\|_F$ and $\|\cdot\|_*$ denote the operator,
Frobenius and nuclear norms, respectively.

\section{Channel model and deterministic equivalents}
\label{sec:statement}

This section presents the channel model and outage probability problem. It then introduces the finite-sample deterministic equivalents and fluctuation kernels that form the basis for the later asymptotic analysis.

\subsection{Channel model and outage probability}
Consider a real-valued channel with \(n\) transmit and \(p\) receive antennas,
\begin{equation}
	\mathbf y=\sqrt{\rho}\,\bH_n\bs+\boldsymbol\epsilon,
	\qquad
	\bH_n=\frac1{\sqrt n}{\bT_{1n}}\bX_n\bT_{2n}^{1/2},
	\label{eq:mi-channel}
\end{equation}
where \(\bs\sim N_n(\mathbf0,\Id_n)\) and
\(\boldsymbol\epsilon\sim N_p(\mathbf0,\Id_p)\) are independent of each
other and of \(\bX_n\), and \(\rho>0\) is the nominal signal-to-noise ratio (SNR). 
Here
\(\bSigma_n\) and \(\bT_{2n}\) describe the receive and transmit
correlation, respectively, and \(\bT_{1n}\) is any real \(p\times p\) matrix satisfying \(\bT_{1n}\bT_{1n}^T=\bSigma_n\). The square root \(\bT_{2n}^{1/2}\) is symmetric and nonnegative definite. The channel Gram matrix is
\begin{equation*}
	\bS_n=\frac1n\bT_{1n}\bX_n\bT_{2n}\bX_n^T\bT_{1n}^T.
\end{equation*}

The receiver observes \(\bH_n\), and the mutual information under the
specified Gaussian input is
\begin{equation}
 I_n(\rho)=\frac12\log\det(\Id_p+\rho\bH_n\bH_n^T)
          =\frac12\log\det(\Id_p+\rho\bS_n),
 \label{eq:mi-statistic}
\end{equation}
where the logarithm is natural, so information is measured in nats per
real channel use. This formula follows from the Gaussian input and noise
model \cite{Telatar1999}. At a target transmission rate \(r\), the outage
probability is
\[
P_{{\rm out},n}(r) = {\rm P}\{I_n(\rho) < r\},
\]
where probability is over the channel matrix \(\bH_n\).
Given \(\alpha \in (0,1)\), we seek a rate \(r_{n,\alpha}\) whose outage
probability satisfies
\[
\lim_{n\to\infty} P_{{\rm out},n}(r_{n,\alpha}) = \alpha.
\]

\subsection{Asymptotic assumptions}
The channel matrices satisfy the following assumptions.
\begin{itemize}
\item[(A1)] Let \(\bX_n=(x_{jk})\) be \(p\times n\) with i.i.d. entries \(x_{jk}\) satisfying
\[
\E (x_{11})=0,\qquad \E (x_{11}^2)=1,\qquad \E|x_{11}|^4<\infty.
\]
Set
\[
\kappa_3=\E (x_{11}^3),\qquad \kappa_4=\E (x_{11}^4)-3.
\]
\item[(A2)] Let \(\bT_{1n}\) be any {deterministic} matrix such that
\(\bT_{1n}\bT_{1n}^T=\bSigma_n\), and { \(\bT_{2n}\succeq0\) be deterministic}. Assume
\[
\sup_n(\|\bSigma_n\|+\|\bT_{2n}\|)<\infty,
\]
and that the empirical spectral distributions (ESDs) \(H_{1n},H_{2n}\) of \(\bSigma_n,\bT_{2n}\) converge weakly to some non-random limiting distributions \(H_1\) and \(H_2\), respectively.
\item[(A3)] $c_n=p/n\to c\in(0,\infty)$.
\end{itemize}
\subsection{Deterministic spectral quantities}
Under (A1)--(A3), the ESD \(F^{\bS_n}\) of \(\bS_n\) converges weakly almost surely to a non-random \(F\). If {\(H_1=\delta_0\) or \(H_2=\delta_0\), then \(F=\delta_0\), where \(\delta_0\) is the point mass at zero}. Otherwise, for \(z\in\mathbb C^+\), the Stieltjes transform \(m(z)\) of \(F\), together with \(g_1(z),g_2(z)\), is the unique solution in
\[
U=\{(m,g_1,g_2): \operatorname{Im}(-z^{-1}(1-c)+c m)>0,\ \operatorname{Im}(z g_1)>0,\ \operatorname{Im} g_2>0\}
\]
to
\begin{equation*}
	\begin{cases}
		m(z) = -z^{-1}(1-c^{-1}) - z^{-1}c^{-1}\displaystyle\int\frac{dH_2(y)}{1+g_1(z) y},\\[1ex]
		m(z) = -z^{-1}\displaystyle\int\frac{dH_1(x)}{1+g_2(z) x},\\[1ex]
		m(z) = -z^{-1} - c^{-1}g_1(z) g_2(z).
	\end{cases}
\end{equation*}

Let \(F_n^0=F^{c_n,H_{1n},H_{2n}}\) be the deterministic finite-sample
analogue of \(F\), with \((c,H_1,H_2)\) replaced by
\((c_n,H_{1n},H_{2n})\). Denote its auxiliary transforms by $g_{1n}(z)$
and $g_{2n}(z)$, and define
\begin{align*}
	\bQ_1(z)&={\bT_{1n}^T\left(\Id+g_{2n}(z)\bSigma_n\right)^{-1}\bT_{1n}},\qquad\quad
	\bQ_2(z)=\bT_{2n}\left(\Id+g_{1n}(z)\bT_{2n}\right)^{-1}.
\end{align*}
{By cyclicity of the trace,} it follows that
\[
{\tr\!\left\{\prod_{\ell=1}^r\bQ_1(z_\ell)\right\}=\tr\!\left\{\prod_{\ell=1}^r\left[\bSigma_n(\Id+g_{2n}(z_\ell)\bSigma_n)^{-1}\right]\right\},\qquad r\ge1.}
\]
The auxiliary transforms satisfy
\begin{equation}
	zg_{1n}(z)=-\frac1n\tr\left(\bQ_1(z)\right),\qquad
	zg_{2n}(z)=-\frac1n\tr\left(\bQ_2(z)\right).
	\label{eq:fixed-point}
\end{equation}
For \(z\in\mathbb C^+\), let \(\zeta\) be the square root of \(z\) with \(\Im\zeta>0\). The branch is fixed by the Nevanlinna condition 
\[
\Im q_j(\zeta)\ge 0,\qquad
q_j(\zeta)=\zeta\,g_{jn}(\zeta^2),\qquad
j=1,2,\quad \Im\zeta>0,
\]
together with the infinity asymptotics
\begin{equation*}
	g_{1n}(z)=-\frac{1}{nz}\tr(\bSigma_{n})+O(z^{-2}),\qquad
	g_{2n}(z)=-\frac1{nz}{\tr(\bT_{2n})}+O(z^{-2}),
\end{equation*}
which follow from \eqref{eq:fixed-point} as \(z\to\infty\).
These conditions specify the analytic branch of \(g_{jn}\) on
\(\mathbb C^+\). 
{By analytic continuation along this branch, the transforms extend to the cut plane \(\mathbb{C} \setminus [0,\infty)\).}
The Stieltjes transform of \(F_n^0\) is
\[
m_n^0(z)=-\frac{1}{pz}\tr\left[\left(\Id+g_{2n}(z)\bSigma_{n}\right)^{-1}\right].
\]
Lemma~\ref{lem:support-stability} establishes the existence and uniqueness
of the auxiliary transforms and the support bound for $F_n^0(x)$.

Two deterministic kernels describe the fluctuations of linear spectral
statistics. The kernel \(d_n(z,w)\) gives the Gaussian covariance
structure, and \(a_n(z,w)\) gives the fourth-cumulant correction.
With $\circ$ denoting the Hadamard product, define, for
$z,w \in \mathbb{C}^+$,
\begin{align}
 d_n(z,w)&=\frac{1}{n^2zw}\tr\{\bQ_1(z)\bQ_1(w)\}
 \tr\{\bQ_2(z)\bQ_2(w)\},
 \label{eq:Delta}\\
a_n(z,w)&=\frac{1}{n^2zw}\tr\{\bQ_1(z)\circ\bQ_1(w)\}
 \tr\{\bQ_2(z)\circ\bQ_2(w)\}.\notag
\end{align}
In the special case where{ \(\bT_{1n}^T\bT_{1n}\) is diagonal, \(\bQ_1(z)\) is diagonal, and the associated trace factors in \(a_n\) and \(d_n\) coincide. }

\section{Mutual-information distribution and outage rates}
\label{sec:mi-application}

For the mutual-information results, assume in addition to (A1)--(A3)
that neither \(H_1\) nor \(H_2\) is the point mass at zero. Mutual
information in \eqref{eq:mi-statistic} is a linear spectral statistic of
\(\bS_n\) with test function
\[
f_\rho(x)=\frac12\log(1+\rho x),
\]
so that \(I_n(\rho)=\tr f_\rho(\bS_n)\). We evaluate the fluctuation
formulas at \(z_\rho=-1/\rho\) and use the notation
\begin{equation*}
	u_{n,\rho}=g_{1n}(z_\rho),\qquad
	v_{n,\rho}=g_{2n}(z_\rho),\qquad
	d_{n,\rho}=d_n(z_\rho,z_\rho),\qquad
	a_{n,\rho}=a_n(z_\rho,z_\rho).
\end{equation*}

Define the deterministic center by
\begin{equation*}
	\mathcal I_n(\rho)
	=p\int f_\rho(x)\,dF_n^0(x).
\end{equation*}
While the definition above represents \(\mathcal I_n(\rho)\) as an integral over the limiting spectral distribution \(F_n^0\), direct numerical quadrature of \(F_n^0\) is impractical. Instead, \(\mathcal I_n(\rho)\) has a closed-form representation in terms of the fixed-point pair \((u_{n,\rho},v_{n,\rho})\), \[
\mathcal I_n(\rho)=\frac12\log\det(\Id_p+v_{n,\rho}\bSigma_n)
+\frac12\log\det(\Id_n+u_{n,\rho}\bT_{2n})-\frac{nu_{n,\rho}v_{n,\rho}}{2\rho}.
\]
{ For numerical evaluation, eliminate \(v_{n,\rho}\) from \eqref{eq:fixed-point} at \(z=-1/\rho\) and solve for \(u_{n,\rho}\) by bisection on \([0,\rho\,\tr\bSigma_n/n]\).}

The bias and variance depend on \(d_{n,\rho}\) and \(a_{n,\rho}\) through
\begin{align}
	\mu_n(\rho)&=\frac14\log(1-d_{n,\rho})
	-\frac{\kappa_4}{4}a_{n,\rho},
	\label{eq:mi-mean}\\
		\sigma_n^2(\rho)&=-\frac12\log(1-d_{n,\rho})
	+\frac{\kappa_4}{4}a_{n,\rho}.
	\label{eq:mi-variance}
\end{align}
Then, we give the Gaussian approximation and outage rate.

\begin{theorem}
\label{thm:mi-clt}
Assume (A1)--(A3), and suppose that neither $H_1$ nor $H_2$ is the point
mass at zero. For each fixed $\rho>0${, we} have \(0<d_{n,\rho}<1\) for all sufficiently 
large \(n\) and \(\liminf_n\sigma_n^2(\rho)>0\). Moreover,
\begin{equation*}
 \frac{I_n(\rho)-\mathcal I_n(\rho)-\mu_n(\rho)}{\sigma_n(\rho)}
 \ \xrightarrow{D}\ N(0,1).
\end{equation*}
Consequently, for each fixed $\alpha\in(0,1)$, {the rate}
\begin{equation*}
 r_{n,\alpha}
 =\mathcal I_n(\rho)+\mu_n(\rho)
                  +\sigma_n(\rho)\Phi^{-1}(\alpha)
\end{equation*}
{satisfies} $P_{{\rm out},n}(r_{n,\alpha})\to\alpha$, where $\Phi$ is the
standard normal distribution function.
\end{theorem}

Theorem~\ref{thm:mi-clt} gives an explicit transmission rate at each
prescribed outage probability, with SNR and the target probability fixed as the antenna dimensions grow. Its bias and variance involve the
two kernels at \(z_\rho\), through which the correlation structure affects
outage. Appendix~\ref{sec:mi-proof} derives the formulas from
Theorem~\ref{thm:main} with test function \(f_\rho\) and proves that the
variance is positive. Specifically, while the exact moment checks in Section~\ref{sec:Gaussian} show that the trace variance can vanish for simple test functions (e.g., \(f(x)=x\) with \(\kappa_4=-2\) and diagonal factors), the higher-order terms inherently preserved in the log-determinant functional ensure that \(\sigma_n^2(\rho)\) remains strictly positive.

\begin{remark}
	\label{rem:mi-coordinates}
	Both the center \(\mathcal I_n(\rho)\) and the kernel \(d_{n,\rho}\)
	depend only on the eigenvalues of the correlation matrices. The alignment of the eigenvectors of \(\bT_{1n}^T\bT_{1n}\) and \(\bT_{2n}\) with the coordinate system of \(\bX_n\) also enters \(a_{n,\rho}\).
	Gaussian coefficients have \(\kappa_4=0\), so this correction vanishes. {For \(\bT_{1n}=\bSigma_n^{1/2}\bU\) with \(\bU\) orthogonal, every choice of \(\bU\) gives the same channel covariance. However, changing \(\bU\) can change the diagonal of \(\bQ_1(z_\rho)\) and hence \(a_{n,\rho}\). Consequently, for \(\kappa_4\ne0\), the outage rate can depend on the receive factor even at fixed covariance. Although an orthogonal rotation of the receive factor preserves mutual information for each realization, it alters the asymptotic variance correction \(a_{n,\rho}\) in our coordinate-dependent analysis.
	At fixed spectra and \(0<\alpha<1/2\), the rate \(r_{n,\alpha}\) decreases with \(a_{n,\rho}\) when \(\kappa_4>0\) and increases when \(\kappa_4<0\), since
	\[
	\frac{\partial r_{n,\alpha}}{\partial a_{n,\rho}}
	=\frac{\kappa_4}{4}\left(\frac{\Phi^{-1}(\alpha)}{2\sigma_n(\rho)}-1\right).
	\]}
\end{remark}

\section{Numerical results}
\label{sec:numerics}

We assess the approximation in Theorem~\ref{thm:mi-clt} through Monte Carlo simulations. 
First, we plot the outage curves and rate margins to show how the fourth-cumulant correction affects rate selection across different coefficient laws and SNRs. 
Second, we conduct experiments with fixed correlation spectra and fixed full covariance to isolate the effect of the correlation eigenvectors on the variance and outage-rate margins. 
Finally, we provide a stress test using distributions with matched fourth moments to verify the sufficiency of the finite fourth-moment condition.

\subsection{Channel parameters and numerical evaluation}
The first two experiments use exponentially decaying spatial correlations,
\[
 [\bSigma_n]_{ij}=q^{|i-j|},\qquad
 [\bT_{2n}]_{kl}=q^{|k-l|},\qquad 0\le q<1.
\]
At \(q=0\), both correlation matrices are identities. Their diagonal
entries equal one for every \(q\), so their traces are \(p\) and \(n\).
With this normalization, the average received signal-to-noise ratio (SNR)
per receive antenna in \eqref{eq:mi-channel} equals \(\rho\).
We report SNR as \(10\log_{10}\rho\) dB and rates in bits per real channel
use. Conversion from nats to bits multiplies means by \(1/\log 2\)
and variances by \(1/(\log 2)^2\).

In the first three experiments, the entries of \(\bX_n\) are drawn from the standard Gaussian, Rademacher, or centered exponential distribution. Rademacher entries take the values \(-1\) and \(1\) with equal probability, while centered exponential entries take the form \(E-1\), where \(E\) is exponential with mean one. All three laws have unit variance, with fourth cumulants of \(0\), \(-2\), and \(6\), respectively, representing zero, negative, and positive non-Gaussianity. We use the symmetric square root \(\bT_{1n}=\bSigma_n^{1/2}\) for the receive factor, except in the experiment with fixed covariance where \(\bT_{1n}\) is varied. Each setting uses \(20\,000\) independent channel realizations, generated using the base seed \(20260930\) for the first three experiments and \(20261123\) for Section~\ref{sec:mi-numerical-checks}. Realizations are reused across SNR values and the two analytical approximations.

We compare the full approximation in \eqref{eq:mi-mean} and
\eqref{eq:mi-variance} with the Gaussian reference, which sets $\kappa_4=0$
and retains the same correlation matrices and deterministic center.
This comparison isolates the fourth-cumulant term. Empirical distribution
functions and quantiles give the Monte Carlo outage probabilities and
rates. Error bars on the outage curves are approximate pointwise $95\%$
binomial intervals. For the rate plots, we use order statistics at the
corresponding binomial rank bounds.

\subsection{Outage curves and rate margins}

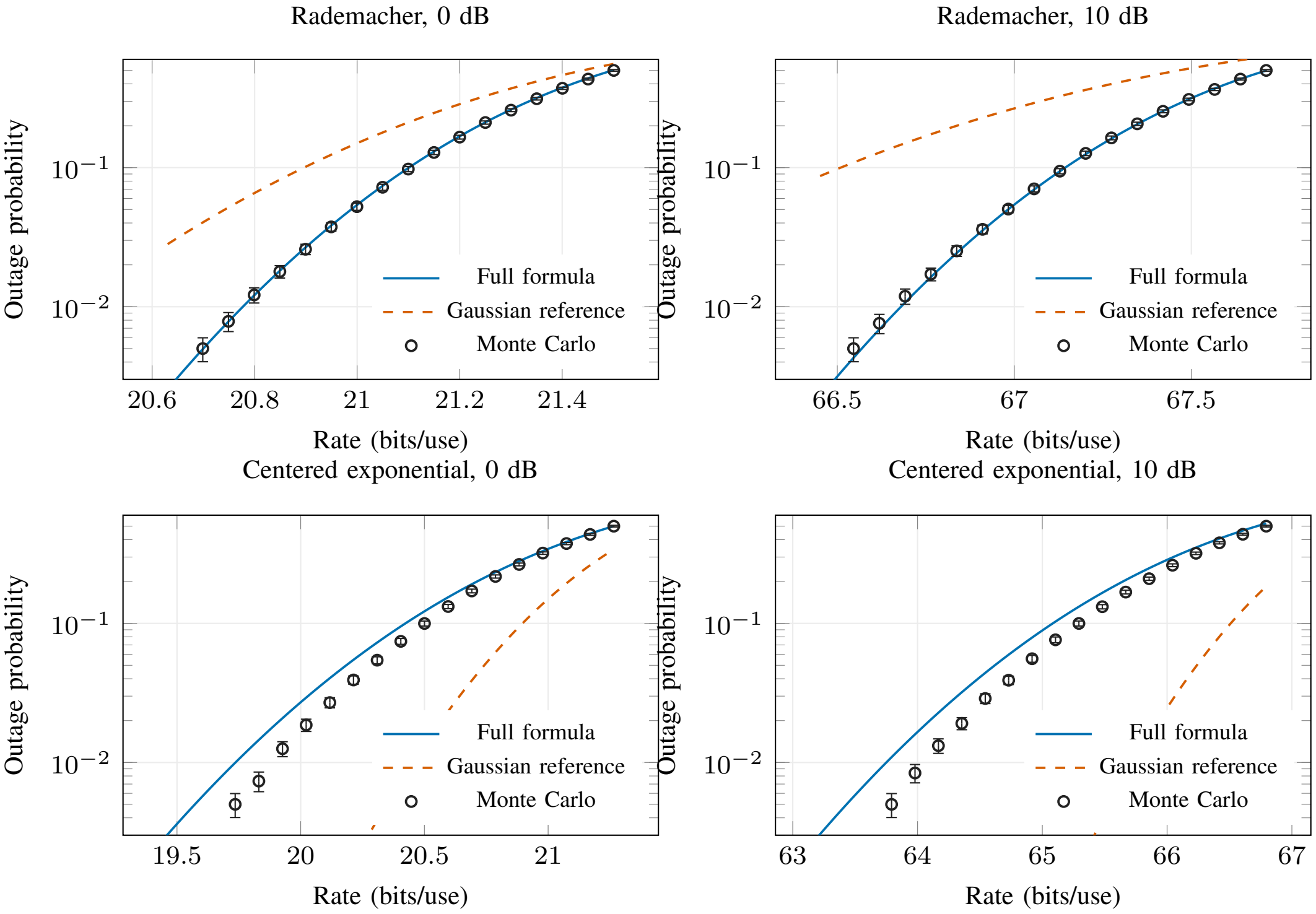
\begin{figure}[htbp]
\centering
\begin{tikzpicture}
\begin{groupplot}[group style={group size=2 by 2,horizontal sep=1.25cm,vertical sep=1.45cm},width=7.3cm,height=5.0cm,scale only axis=false,tick label style={font=\footnotesize},label style={font=\footnotesize},title style={font=\footnotesize},legend style={font=\scriptsize,draw=none,fill=white},grid=major,grid style={gray!15},scaled ticks=false]
\nextgroupplot[title={Rademacher, 0 dB},xlabel={Rate (bits/use)},ylabel={Outage probability},ymode=log,log basis y=10,ymin=0.003,ymax=0.6,legend pos=south east]
\addplot[titblue,line width=0.7pt,mark=none] coordinates {
(20.630244,0.0025551303)
(20.639037,0.0027887767)
(20.64783,0.0030415318)
(20.656623,0.0033147385)
(20.665416,0.0036098141)
(20.674209,0.0039282528)
(20.683002,0.0042716282)
(20.691795,0.0046415951)
(20.700588,0.0050398923)
(20.709381,0.0054683445)
(20.718174,0.0059288639)
(20.726966,0.0064234526)
(20.735759,0.0069542038)
(20.744552,0.0075233035)
(20.753345,0.0081330319)
(20.762138,0.0087857641)
(20.770931,0.0094839713)
(20.779724,0.010230221)
(20.788517,0.011027177)
(20.79731,0.011877601)
(20.806103,0.012784351)
(20.814896,0.013750378)
(20.823689,0.014778731)
(20.832482,0.015872551)
(20.841274,0.017035069)
(20.850067,0.018269607)
(20.85886,0.019579572)
(20.867653,0.020968455)
(20.876446,0.022439825)
(20.885239,0.023997329)
(20.894032,0.025644682)
(20.902825,0.027385667)
(20.911618,0.029224125)
(20.920411,0.031163954)
(20.929204,0.033209095)
(20.937997,0.035363534)
(20.946789,0.037631284)
(20.955582,0.040016388)
(20.964375,0.042522899)
(20.973168,0.04515488)
(20.981961,0.047916389)
(20.990754,0.050811471)
(20.999547,0.053844144)
(21.00834,0.057018394)
(21.017133,0.060338158)
(21.025926,0.063807315)
(21.034719,0.067429671)
(21.043512,0.071208952)
(21.052304,0.075148783)
(21.061097,0.079252682)
(21.06989,0.083524045)
(21.078683,0.087966129)
(21.087476,0.092582042)
(21.096269,0.09737473)
(21.105062,0.10234696)
(21.113855,0.10750131)
(21.122648,0.11284016)
(21.131441,0.11836565)
(21.140234,0.12407973)
(21.149027,0.12998406)
(21.15782,0.13608008)
(21.166612,0.14236896)
(21.175405,0.14885157)
(21.184198,0.15552851)
(21.192991,0.16240007)
(21.201784,0.16946625)
(21.210577,0.1767267)
(21.21937,0.18418077)
(21.228163,0.19182747)
(21.236956,0.19966547)
(21.245749,0.2076931)
(21.254542,0.21590832)
(21.263335,0.22430877)
(21.272127,0.23289171)
(21.28092,0.24165405)
(21.289713,0.25059235)
(21.298506,0.25970281)
(21.307299,0.26898127)
(21.316092,0.27842325)
(21.324885,0.28802388)
(21.333678,0.29777799)
(21.342471,0.30768007)
(21.351264,0.31772426)
(21.360057,0.32790442)
(21.36885,0.33821409)
(21.377643,0.34864653)
(21.386435,0.3591947)
(21.395228,0.36985131)
(21.404021,0.38060881)
(21.412814,0.39145944)
(21.421607,0.40239519)
(21.4304,0.41340787)
(21.439193,0.42448911)
(21.447986,0.43563035)
(21.456779,0.44682292)
(21.465572,0.45805802)
(21.474365,0.46932672)
(21.483158,0.48062006)
(21.49195,0.49192897)
(21.500743,0.50324437)
};
\addlegendentry{Full formula}
\addplot[titorange,line width=0.7pt,dashed,mark=none] coordinates {
(20.630244,0.028178021)
(20.639037,0.029543115)
(20.64783,0.030962656)
(20.656623,0.032438183)
(20.665416,0.033971244)
(20.674209,0.035563401)
(20.683002,0.03721622)
(20.691795,0.038931278)
(20.700588,0.040710153)
(20.709381,0.042554428)
(20.718174,0.044465686)
(20.726966,0.046445512)
(20.735759,0.048495483)
(20.744552,0.050617174)
(20.753345,0.052812152)
(20.762138,0.055081974)
(20.770931,0.057428183)
(20.779724,0.05985231)
(20.788517,0.062355867)
(20.79731,0.064940346)
(20.806103,0.067607219)
(20.814896,0.070357931)
(20.823689,0.073193899)
(20.832482,0.07611651)
(20.841274,0.07912712)
(20.850067,0.082227046)
(20.85886,0.085417569)
(20.867653,0.088699925)
(20.876446,0.09207531)
(20.885239,0.095544869)
(20.894032,0.099109699)
(20.902825,0.10277084)
(20.911618,0.10652929)
(20.920411,0.11038597)
(20.929204,0.11434176)
(20.937997,0.11839745)
(20.946789,0.12255378)
(20.955582,0.12681143)
(20.964375,0.13117099)
(20.973168,0.13563299)
(20.981961,0.14019787)
(20.990754,0.14486599)
(20.999547,0.14963766)
(21.00834,0.15451305)
(21.017133,0.15949231)
(21.025926,0.16457545)
(21.034719,0.16976241)
(21.043512,0.17505304)
(21.052304,0.18044711)
(21.061097,0.18594426)
(21.06989,0.19154407)
(21.078683,0.197246)
(21.087476,0.20304943)
(21.096269,0.20895362)
(21.105062,0.21495774)
(21.113855,0.22106088)
(21.122648,0.22726199)
(21.131441,0.23355994)
(21.140234,0.2399535)
(21.149027,0.24644134)
(21.15782,0.25302203)
(21.166612,0.25969401)
(21.175405,0.26645567)
(21.184198,0.27330525)
(21.192991,0.28024093)
(21.201784,0.28726078)
(21.210577,0.29436276)
(21.21937,0.30154475)
(21.228163,0.30880453)
(21.236956,0.31613981)
(21.245749,0.32354817)
(21.254542,0.33102715)
(21.263335,0.33857416)
(21.272127,0.34618657)
(21.28092,0.35386163)
(21.289713,0.36159655)
(21.298506,0.36938845)
(21.307299,0.37723437)
(21.316092,0.3851313)
(21.324885,0.39307616)
(21.333678,0.40106581)
(21.342471,0.40909705)
(21.351264,0.41716663)
(21.360057,0.42527126)
(21.36885,0.4334076)
(21.377643,0.44157226)
(21.386435,0.44976182)
(21.395228,0.45797283)
(21.404021,0.46620182)
(21.412814,0.47444529)
(21.421607,0.48269971)
(21.4304,0.49096156)
(21.439193,0.49922728)
(21.447986,0.50749334)
(21.456779,0.51575618)
(21.465572,0.52401225)
(21.474365,0.53225804)
(21.483158,0.54049)
(21.49195,0.54870464)
(21.500743,0.55689848)
};
\addlegendentry{Gaussian reference}
\addplot[titblack,line width=0.7pt,only marks,mark=o,mark size=1.6pt,error bars/.cd,y dir=both,y explicit] coordinates {
(20.69881,0.005) +- (0,0.00097754693)
(20.748931,0.00785) +- (0,0.0012231073)
(20.799052,0.01215) +- (0,0.0015183599)
(20.849173,0.0179) +- (0,0.0018375766)
(20.899294,0.0259) +- (0,0.0022013684)
(20.949414,0.0375) +- (0,0.0026330377)
(20.999535,0.0524) +- (0,0.0030882983)
(21.049656,0.07225) +- (0,0.0035881904)
(21.099777,0.09765) +- (0,0.004114004)
(21.149898,0.12855) +- (0,0.0046387221)
(21.200019,0.16565) +- (0,0.0051524161)
(21.250139,0.211) +- (0,0.0056548463)
(21.30026,0.25895) +- (0,0.0060711755)
(21.350381,0.31285) +- (0,0.0064259143)
(21.400502,0.37205) +- (0,0.0066989118)
(21.450623,0.4331) +- (0,0.0068673375)
(21.500743,0.5) +- (0,0.0069296465)
};
\addlegendentry{Monte Carlo}
\nextgroupplot[title={Rademacher, 10 dB},xlabel={Rate (bits/use)},ylabel={Outage probability},ymode=log,log basis y=10,ymin=0.003,ymax=0.6,legend pos=south east]
\addplot[titblue,line width=0.7pt,mark=none] coordinates {
(66.451285,0.002246559)
(66.464015,0.0024570003)
(66.476744,0.0026851152)
(66.489474,0.0029321849)
(66.502204,0.0031995646)
(66.514933,0.0034886858)
(66.527663,0.0038010597)
(66.540392,0.004138279)
(66.553122,0.0045020206)
(66.565852,0.0048940481)
(66.578581,0.0053162139)
(66.591311,0.0057704613)
(66.60404,0.0062588267)
(66.61677,0.0067834411)
(66.6295,0.007346532)
(66.642229,0.0079504246)
(66.654959,0.0085975433)
(66.667689,0.0092904123)
(66.680418,0.010031656)
(66.693148,0.010824001)
(66.705877,0.011670274)
(66.718607,0.012573402)
(66.731337,0.013536412)
(66.744066,0.014562433)
(66.756796,0.015654687)
(66.769525,0.016816495)
(66.782255,0.018051272)
(66.794985,0.01936252)
(66.807714,0.020753832)
(66.820444,0.022228883)
(66.833173,0.023791428)
(66.845903,0.025445297)
(66.858633,0.027194388)
(66.871362,0.029042664)
(66.884092,0.030994145)
(66.896822,0.033052899)
(66.909551,0.035223038)
(66.922281,0.03750871)
(66.93501,0.039914085)
(66.94774,0.042443354)
(66.96047,0.045100712)
(66.973199,0.047890351)
(66.985929,0.05081645)
(66.998658,0.05388316)
(67.011388,0.057094599)
(67.024118,0.060454832)
(67.036847,0.063967865)
(67.049577,0.067637626)
(67.062306,0.071467958)
(67.075036,0.075462602)
(67.087766,0.079625182)
(67.100495,0.083959193)
(67.113225,0.088467989)
(67.125955,0.093154761)
(67.138684,0.098022533)
(67.151414,0.10307414)
(67.164143,0.10831221)
(67.176873,0.11373918)
(67.189603,0.11935722)
(67.202332,0.12516829)
(67.215062,0.13117408)
(67.227791,0.13737602)
(67.240521,0.14377524)
(67.253251,0.1503726)
(67.26598,0.15716864)
(67.27871,0.16416359)
(67.291439,0.17135736)
(67.304169,0.17874951)
(67.316899,0.18633929)
(67.329628,0.19412556)
(67.342358,0.20210684)
(67.355088,0.21028131)
(67.367817,0.21864675)
(67.380547,0.2272006)
(67.393276,0.2359399)
(67.406006,0.24486134)
(67.418736,0.25396123)
(67.431465,0.26323552)
(67.444195,0.27267977)
(67.456924,0.2822892)
(67.469654,0.29205867)
(67.482384,0.30198267)
(67.495113,0.31205537)
(67.507843,0.32227059)
(67.520572,0.33262183)
(67.533302,0.34310229)
(67.546032,0.35370486)
(67.558761,0.36442215)
(67.571491,0.37524649)
(67.58422,0.38616998)
(67.59695,0.39718445)
(67.60968,0.40828154)
(67.622409,0.41945269)
(67.635139,0.43068914)
(67.647869,0.44198199)
(67.660598,0.4533222)
(67.673328,0.46470059)
(67.686057,0.47610793)
(67.698787,0.48753489)
(67.711517,0.49897209)
};
\addlegendentry{Full formula}
\addplot[titorange,line width=0.7pt,dashed,mark=none] coordinates {
(66.451285,0.086974038)
(66.464015,0.089709942)
(66.476744,0.092509319)
(66.489474,0.095372804)
(66.502204,0.098301011)
(66.514933,0.10129453)
(66.527663,0.10435392)
(66.540392,0.10747973)
(66.553122,0.11067246)
(66.565852,0.11393259)
(66.578581,0.11726058)
(66.591311,0.12065684)
(66.60404,0.12412177)
(66.61677,0.12765572)
(66.6295,0.13125901)
(66.642229,0.13493194)
(66.654959,0.13867476)
(66.667689,0.14248768)
(66.680418,0.14637089)
(66.693148,0.15032452)
(66.705877,0.15434868)
(66.718607,0.15844343)
(66.731337,0.16260879)
(66.744066,0.16684475)
(66.756796,0.17115124)
(66.769525,0.17552817)
(66.782255,0.17997538)
(66.794985,0.18449269)
(66.807714,0.18907985)
(66.820444,0.1937366)
(66.833173,0.19846261)
(66.845903,0.20325751)
(66.858633,0.20812088)
(66.871362,0.21305227)
(66.884092,0.21805115)
(66.896822,0.22311699)
(66.909551,0.22824918)
(66.922281,0.23344707)
(66.93501,0.23870996)
(66.94774,0.24403712)
(66.96047,0.24942775)
(66.973199,0.25488102)
(66.985929,0.26039605)
(66.998658,0.26597191)
(67.011388,0.27160762)
(67.024118,0.27730217)
(67.036847,0.28305449)
(67.049577,0.28886348)
(67.062306,0.29472797)
(67.075036,0.30064677)
(67.087766,0.30661864)
(67.100495,0.3126423)
(67.113225,0.31871643)
(67.125955,0.32483966)
(67.138684,0.33101058)
(67.151414,0.33722776)
(67.164143,0.34348971)
(67.176873,0.34979491)
(67.189603,0.35614181)
(67.202332,0.36252883)
(67.215062,0.36895433)
(67.227791,0.37541667)
(67.240521,0.38191417)
(67.253251,0.38844509)
(67.26598,0.39500771)
(67.27871,0.40160025)
(67.291439,0.40822092)
(67.304169,0.41486789)
(67.316899,0.42153932)
(67.329628,0.42823336)
(67.342358,0.4349481)
(67.355088,0.44168167)
(67.367817,0.44843213)
(67.380547,0.45519755)
(67.393276,0.461976)
(67.406006,0.4687655)
(67.418736,0.4755641)
(67.431465,0.48236983)
(67.444195,0.48918069)
(67.456924,0.49599472)
(67.469654,0.50280991)
(67.482384,0.50962428)
(67.495113,0.51643584)
(67.507843,0.52324261)
(67.520572,0.5300426)
(67.533302,0.53683385)
(67.546032,0.54361437)
(67.558761,0.55038222)
(67.571491,0.55713545)
(67.58422,0.56387211)
(67.59695,0.5705903)
(67.60968,0.5772881)
(67.622409,0.58396364)
(67.635139,0.59061503)
(67.647869,0.59724044)
(67.660598,0.60383805)
(67.673328,0.61040604)
(67.686057,0.61694266)
(67.698787,0.62344614)
(67.711517,0.62991477)
};
\addlegendentry{Gaussian reference}
\addplot[titblack,line width=0.7pt,only marks,mark=o,mark size=1.6pt,error bars/.cd,y dir=both,y explicit] coordinates {
(66.545857,0.005) +- (0,0.00097754693)
(66.618711,0.0076) +- (0,0.0012036251)
(66.691564,0.0119) +- (0,0.0015028478)
(66.764418,0.01715) +- (0,0.0017993546)
(66.837272,0.0252) +- (0,0.0021721965)
(66.910126,0.036) +- (0,0.002581849)
(66.982979,0.05035) +- (0,0.003030558)
(67.055833,0.07035) +- (0,0.0035443195)
(67.128687,0.0943) +- (0,0.0040503178)
(67.20154,0.12665) +- (0,0.0046093303)
(67.274394,0.16365) +- (0,0.0051273517)
(67.347248,0.20655) +- (0,0.0056106536)
(67.420102,0.2541) +- (0,0.0060337)
(67.492955,0.3094) +- (0,0.0064064068)
(67.565809,0.3651) +- (0,0.0066726701)
(67.638663,0.433) +- (0,0.0068671503)
(67.711517,0.5) +- (0,0.0069296465)
};
\addlegendentry{Monte Carlo}
\nextgroupplot[title={{Centered exponential}, 0 dB},xlabel={Rate (bits/use)},ylabel={Outage probability},ymode=log,log basis y=10,ymin=0.003,ymax=0.6,legend pos=south east]
\addplot[titblue,line width=0.7pt,mark=none] coordinates {
(19.425049,0.0025551303)
(19.443638,0.0027880644)
(19.462227,0.0030399914)
(19.480815,0.0033122421)
(19.499404,0.003606221)
(19.517993,0.0039234083)
(19.536581,0.0042653626)
(19.55517,0.0046337231)
(19.573759,0.0050302117)
(19.592347,0.0054566351)
(19.610936,0.0059148865)
(19.629524,0.0064069481)
(19.648113,0.0069348918)
(19.666702,0.0075008815)
(19.68529,0.0081071737)
(19.703879,0.0087561191)
(19.722468,0.0094501631)
(19.741056,0.010191846)
(19.759645,0.010983805)
(19.778234,0.011828771)
(19.796822,0.012729571)
(19.815411,0.013689128)
(19.834,0.014710457)
(19.852588,0.015796664)
(19.871177,0.016950948)
(19.889766,0.018176595)
(19.908354,0.019476976)
(19.926943,0.020855545)
(19.945532,0.022315835)
(19.96412,0.023861454)
(19.982709,0.025496079)
(20.001298,0.027223455)
(20.019886,0.029047384)
(20.038475,0.030971723)
(20.057064,0.033000379)
(20.075652,0.035137294)
(20.094241,0.037386447)
(20.112829,0.039751842)
(20.131418,0.042237495)
(20.150007,0.044847433)
(20.168595,0.04758568)
(20.187184,0.050456247)
(20.205773,0.053463121)
(20.224361,0.056610258)
(20.24295,0.059901566)
(20.261539,0.063340898)
(20.280127,0.066932039)
(20.298716,0.07067869)
(20.317305,0.074584461)
(20.335893,0.078652855)
(20.354482,0.082887255)
(20.373071,0.08729091)
(20.391659,0.091866925)
(20.410248,0.096618244)
(20.428837,0.10154764)
(20.447425,0.1066577)
(20.466014,0.1119508)
(20.484603,0.11742913)
(20.503191,0.12309462)
(20.52178,0.128949)
(20.540369,0.13499371)
(20.558957,0.14122997)
(20.577546,0.14765868)
(20.596134,0.15428051)
(20.614723,0.16109579)
(20.633312,0.16810456)
(20.6519,0.17530657)
(20.670489,0.18270121)
(20.689078,0.19028757)
(20.707666,0.19806441)
(20.726255,0.20603012)
(20.744844,0.21418278)
(20.763432,0.22252009)
(20.782021,0.23103943)
(20.80061,0.23973781)
(20.819198,0.24861189)
(20.837787,0.25765799)
(20.856376,0.26687205)
(20.874964,0.27624971)
(20.893553,0.28578623)
(20.912142,0.29547656)
(20.93073,0.30531529)
(20.949319,0.31529672)
(20.967908,0.32541482)
(20.986496,0.33566326)
(21.005085,0.34603543)
(21.023674,0.35652442)
(21.042262,0.36712306)
(21.060851,0.37782395)
(21.079439,0.38861943)
(21.098028,0.39950163)
(21.116617,0.41046248)
(21.135205,0.42149372)
(21.153794,0.43258692)
(21.172383,0.44373351)
(21.190971,0.4549248)
(21.20956,0.46615199)
(21.228149,0.47740618)
(21.246737,0.48867841)
(21.265326,0.4999597)
};
\addlegendentry{Full formula}
\addplot[titorange,line width=0.7pt,dashed,mark=none] coordinates {
(19.425049,1.0252339e-06)
(19.443638,1.2719432e-06)
(19.462227,1.5751039e-06)
(19.480815,1.946919e-06)
(19.499404,2.4020623e-06)
(19.517993,2.9581404e-06)
(19.536581,3.6362351e-06)
(19.55517,4.4615346e-06)
(19.573759,5.4640698e-06)
(19.592347,6.6795682e-06)
(19.610936,8.150444e-06)
(19.629524,9.9269402e-06)
(19.648113,1.2068447e-05)
(19.666702,1.4645013e-05)
(19.68529,1.7739081e-05)
(19.703879,2.1447469e-05)
(19.722468,2.5883631e-05)
(19.741056,3.1180221e-05)
(19.759645,3.7492003e-05)
(19.778234,4.4999142e-05)
(19.796822,5.3910905e-05)
(19.815411,6.4469828e-05)
(19.834,7.6956375e-05)
(19.852588,9.1694149e-05)
(19.871177,0.00010905568)
(19.889766,0.00012946889)
(19.908354,0.00015342415)
(19.926943,0.00018148221)
(19.945532,0.00021428274)
(19.96412,0.00025255384)
(19.982709,0.00029712232)
(20.001298,0.0003489249)
(20.019886,0.00040902038)
(20.038475,0.00047860272)
(20.057064,0.00055901509)
(20.075652,0.00065176502)
(20.094241,0.00075854038)
(20.112829,0.00088122645)
(20.131418,0.0010219239)
(20.150007,0.0011829677)
(20.168595,0.0013669468)
(20.187184,0.0015767247)
(20.205773,0.0018154606)
(20.224361,0.0020866312)
(20.24295,0.0023940527)
(20.261539,0.0027419031)
(20.280127,0.0031347448)
(20.298716,0.0035775467)
(20.317305,0.0040757058)
(20.335893,0.0046350685)
(20.354482,0.0052619503)
(20.373071,0.0059631546)
(20.391659,0.0067459896)
(20.410248,0.0076182833)
(20.428837,0.0085883954)
(20.447425,0.0096652273)
(20.466014,0.010858228)
(20.484603,0.012177396)
(20.503191,0.013633279)
(20.52178,0.015236966)
(20.540369,0.017000075)
(20.558957,0.018934741)
(20.577546,0.021053586)
(20.596134,0.023369697)
(20.614723,0.025896586)
(20.633312,0.028648152)
(20.6519,0.031638627)
(20.670489,0.034882527)
(20.689078,0.038394582)
(20.707666,0.042189672)
(20.726255,0.046282745)
(20.744844,0.050688737)
(20.763432,0.05542248)
(20.782021,0.060498607)
(20.80061,0.065931448)
(20.819198,0.071734925)
(20.837787,0.077922441)
(20.856376,0.084506765)
(20.874964,0.091499913)
(20.893553,0.098913034)
(20.912142,0.10675629)
(20.93073,0.11503872)
(20.949319,0.12376817)
(20.967908,0.13295112)
(20.986496,0.14259261)
(21.005085,0.15269614)
(21.023674,0.16326356)
(21.042262,0.17429498)
(21.060851,0.1857887)
(21.079439,0.19774114)
(21.098028,0.21014679)
(21.116617,0.22299814)
(21.135205,0.2362857)
(21.153794,0.24999794)
(21.172383,0.2641213)
(21.190971,0.27864023)
(21.20956,0.2935372)
(21.228149,0.30879276)
(21.246737,0.3243856)
(21.265326,0.34029261)
};
\addlegendentry{Gaussian reference}
\addplot[titblack,line width=0.7pt,only marks,mark=o,mark size=1.6pt,error bars/.cd,y dir=both,y explicit] coordinates {
(19.735178,0.005) +- (0,0.00097754693)
(19.830812,0.00735) +- (0,0.0011838122)
(19.926446,0.01255) +- (0,0.0015428386)
(20.022081,0.0186) +- (0,0.0018724946)
(20.117715,0.02695) +- (0,0.0022443368)
(20.213349,0.0392) +- (0,0.0026896799)
(20.308983,0.0544) +- (0,0.003143361)
(20.404618,0.0743) +- (0,0.0036347171)
(20.500252,0.09985) +- (0,0.0041550146)
(20.595886,0.13225) +- (0,0.0046950068)
(20.69152,0.1711) +- (0,0.0052193587)
(20.787155,0.2175) +- (0,0.0057175883)
(20.882789,0.26545) +- (0,0.006119883)
(20.978423,0.32025) +- (0,0.0064663655)
(21.074058,0.37515) +- (0,0.0067101378)
(21.169692,0.43615) +- (0,0.0068729123)
(21.265326,0.5) +- (0,0.0069296465)
};
\addlegendentry{Monte Carlo}
\nextgroupplot[title={{Centered exponential}, 10 dB},xlabel={Rate (bits/use)},ylabel={Outage probability},ymode=log,log basis y=10,ymin=0.003,ymax=0.6,legend pos=south east]
\addplot[titblue,line width=0.7pt,mark=none] coordinates {
(63.145157,0.0025551303)
(63.182019,0.0027931439)
(63.21888,0.0030509833)
(63.255741,0.0033300672)
(63.292602,0.0036318943)
(63.329463,0.0039580458)
(63.366324,0.0043101886)
(63.403185,0.0046900769)
(63.440047,0.0050995554)
(63.476908,0.0055405611)
(63.513769,0.0060151256)
(63.55063,0.006525377)
(63.587491,0.0070735418)
(63.624352,0.0076619462)
(63.661213,0.008293018)
(63.698074,0.008969287)
(63.734936,0.0096933863)
(63.771797,0.010468053)
(63.808658,0.011296127)
(63.845519,0.012180554)
(63.88238,0.01312438)
(63.919241,0.014130757)
(63.956102,0.015202935)
(63.992963,0.016344265)
(64.029825,0.017558194)
(64.066686,0.018848264)
(64.103547,0.02021811)
(64.140408,0.021671451)
(64.177269,0.023212092)
(64.21413,0.024843916)
(64.250991,0.02657088)
(64.287853,0.028397006)
(64.324714,0.030326381)
(64.361575,0.032363143)
(64.398436,0.034511478)
(64.435297,0.036775608)
(64.472158,0.039159787)
(64.509019,0.041668288)
(64.54588,0.044305394)
(64.582742,0.047075388)
(64.619603,0.049982543)
(64.656464,0.053031107)
(64.693325,0.056225294)
(64.730186,0.059569272)
(64.767047,0.063067148)
(64.803908,0.066722955)
(64.840769,0.070540641)
(64.877631,0.074524051)
(64.914492,0.078676915)
(64.951353,0.083002834)
(64.988214,0.087505264)
(65.025075,0.092187503)
(65.061936,0.097052674)
(65.098797,0.10210371)
(65.135658,0.10734334)
(65.17252,0.11277409)
(65.209381,0.11839822)
(65.246242,0.12421777)
(65.283103,0.13023452)
(65.319964,0.13644996)
(65.356825,0.1428653)
(65.393686,0.14948146)
(65.430548,0.15629903)
(65.467409,0.16331829)
(65.50427,0.17053919)
(65.541131,0.17796133)
(65.577992,0.18558396)
(65.614853,0.19340597)
(65.651714,0.20142589)
(65.688575,0.20964186)
(65.725437,0.21805169)
(65.762298,0.22665275)
(65.799159,0.23544207)
(65.83602,0.24441629)
(65.872881,0.25357165)
(65.909742,0.26290404)
(65.946603,0.27240895)
(65.983464,0.2820815)
(66.020326,0.29191645)
(66.057187,0.30190818)
(66.094048,0.31205074)
(66.130909,0.32233782)
(66.16777,0.33276279)
(66.204631,0.3433187)
(66.241492,0.35399828)
(66.278354,0.36479398)
(66.315215,0.37569796)
(66.352076,0.38670214)
(66.388937,0.39779817)
(66.425798,0.40897751)
(66.462659,0.42023139)
(66.49952,0.43155087)
(66.536381,0.44292685)
(66.573243,0.45435007)
(66.610104,0.46581117)
(66.646965,0.47730071)
(66.683826,0.48880914)
(66.720687,0.50032691)
(66.757548,0.5118444)
(66.794409,0.52335202)
};
\addlegendentry{Full formula}
\addplot[titorange,line width=0.7pt,dashed,mark=none] coordinates {
(63.145157,3.3854114e-09)
(63.182019,4.5408564e-09)
(63.21888,6.0761542e-09)
(63.255741,8.1111963e-09)
(63.292602,1.080206e-08)
(63.329463,1.4351397e-08)
(63.366324,1.902165e-08)
(63.403185,2.5151799e-08)
(63.440047,3.3178535e-08)
(63.476908,4.3662957e-08)
(63.513769,5.732411e-08)
(63.55063,7.5081034e-08)
(63.587491,9.8105286e-08)
(63.624352,1.2788639e-07)
(63.661213,1.6631312e-07)
(63.698074,2.1577421e-07)
(63.734936,2.7928261e-07)
(63.771797,3.6062862e-07)
(63.808658,4.6456767e-07)
(63.845519,5.9705022e-07)
(63.88238,7.6550218e-07)
(63.919241,9.7916594e-07)
(63.956102,1.2495139e-06)
(63.992963,1.5907484e-06)
(64.029825,2.0204036e-06)
(64.066686,2.5600691e-06)
(64.103547,3.2362559e-06)
(64.140408,4.0814302e-06)
(64.177269,5.1352423e-06)
(64.21413,6.4459855e-06)
(64.250991,8.0723184e-06)
(64.287853,1.0085295e-05)
(64.324714,1.2570748e-05)
(64.361575,1.5632075e-05)
(64.398436,1.939349e-05)
(64.435297,2.4003804e-05)
(64.472158,2.964079e-05)
(64.509019,3.6516237e-05)
(64.54588,4.4881746e-05)
(64.582742,5.5035375e-05)
(64.619603,6.7329216e-05)
(64.656464,8.2178016e-05)
(64.693325,0.00010006893)
(64.730186,0.00012157254)
(64.767047,0.00014735518)
(64.803908,0.0001781928)
(64.840769,0.00021498638)
(64.877631,0.00025877894)
(64.914492,0.00031077451)
(64.951353,0.00037235876)
(64.988214,0.00044512174)
(65.025075,0.00053088252)
(65.061936,0.00063171593)
(65.098797,0.00074998129)
(65.135658,0.00088835327)
(65.17252,0.0010498546)
(65.209381,0.0012378909)
(65.246242,0.0014562869)
(65.283103,0.0017093245)
(65.319964,0.002001782)
(65.356825,0.0023389747)
(65.393686,0.0027267953)
(65.430548,0.0031717553)
(65.467409,0.003681026)
(65.50427,0.0042624777)
(65.541131,0.004924719)
(65.577992,0.0056771318)
(65.614853,0.0065299051)
(65.651714,0.0074940637)
(65.688575,0.0085814923)
(65.725437,0.0098049544)
(65.762298,0.011178104)
(65.799159,0.012715488)
(65.83602,0.014432544)
(65.872881,0.016345584)
(65.909742,0.018471768)
(65.946603,0.020829072)
(65.983464,0.02343623)
(66.020326,0.026312679)
(66.057187,0.029478478)
(66.094048,0.032954222)
(66.130909,0.036760928)
(66.16777,0.040919924)
(66.204631,0.045452709)
(66.241492,0.050380804)
(66.278354,0.055725593)
(66.315215,0.061508144)
(66.352076,0.067749025)
(66.388937,0.074468103)
(66.425798,0.081684342)
(66.462659,0.089415591)
(66.49952,0.097678363)
(66.536381,0.10648762)
(66.573243,0.11585656)
(66.610104,0.12579639)
(66.646965,0.13631613)
(66.683826,0.1474224)
(66.720687,0.15911926)
(66.757548,0.171408)
(66.794409,0.18428703)
};
\addlegendentry{Gaussian reference}
\addplot[titblack,line width=0.7pt,only marks,mark=o,mark size=1.6pt,error bars/.cd,y dir=both,y explicit] coordinates {
(63.792055,0.005) +- (0,0.00097754693)
(63.979702,0.0084) +- (0,0.001264879)
(64.167349,0.0132) +- (0,0.0015817674)
(64.354996,0.0191) +- (0,0.0018970122)
(64.542643,0.02885) +- (0,0.0023198352)
(64.73029,0.03905) +- (0,0.0026847385)
(64.917938,0.0557) +- (0,0.0031785106)
(65.105585,0.0762) +- (0,0.0036771178)
(65.293232,0.0999) +- (0,0.0041559393)
(65.480879,0.1318) +- (0,0.0046882274)
(65.668526,0.16795) +- (0,0.0051809069)
(65.856173,0.20965) +- (0,0.0056415473)
(66.043821,0.26195) +- (0,0.0060938697)
(66.231468,0.31915) +- (0,0.0064604716)
(66.419115,0.3796) +- (0,0.0067257399)
(66.606762,0.43725) +- (0,0.006874858)
(66.794409,0.5) +- (0,0.0069296465)
};
\addlegendentry{Monte Carlo}
\end{groupplot}
\end{tikzpicture}
\caption{Outage probability for $p=n=64$ and $q=0.6$. The full approximation includes the fourth-cumulant correction, and the Gaussian reference sets $\kappa_4=0$. Markers give Monte Carlo probabilities with pointwise $95\%$ error bars.}
\label{fig:mi-outage-curves}
\end{figure}
Figure~\ref{fig:mi-outage-curves} plots outage probability against
transmission rate for $p=n=64$, $q=0.6$, and SNRs of $0$ and $10$ dB.
With Rademacher coefficients, the fourth-cumulant term reduces the
variance and shifts the curve toward higher rates. Centered exponential
coefficients produce the opposite variance correction and shift the
lower quantiles toward smaller rates. Including these corrections
brings the analytical curves closer to the Monte Carlo results and
quantifies the rate adjustment for each coefficient law.

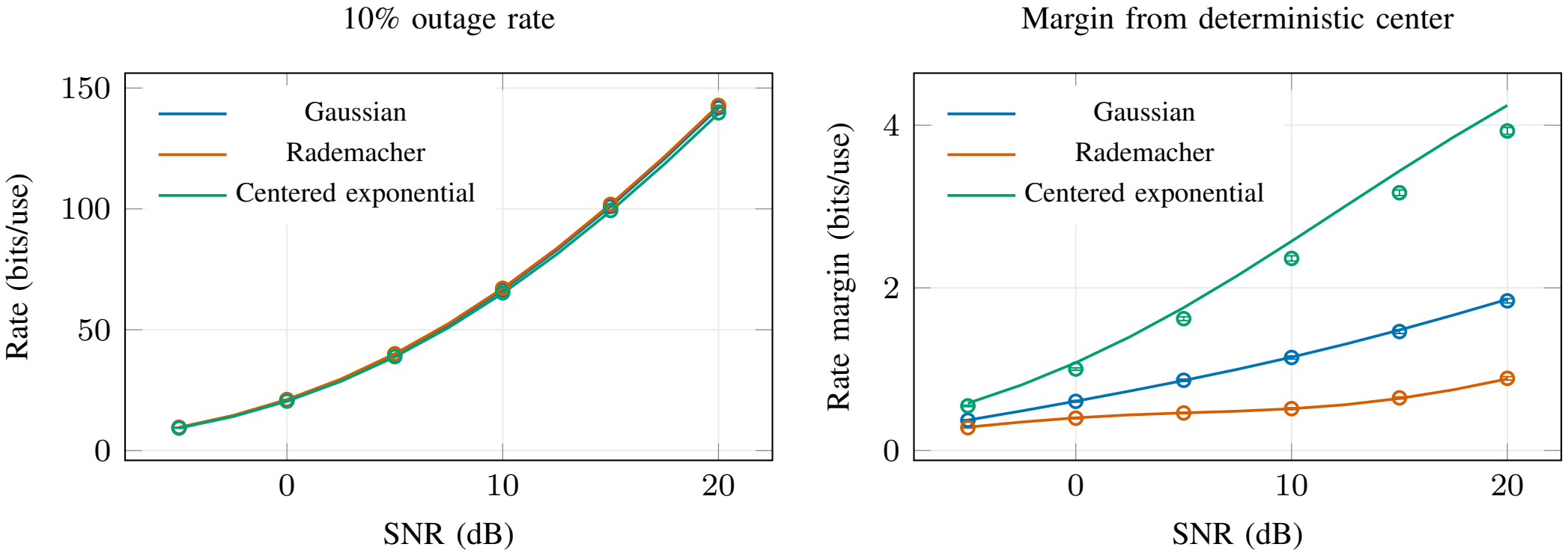
\begin{figure}[htbp]
\centering
\begin{tikzpicture}
\begin{groupplot}[group style={group size=2 by 1,horizontal sep=1.25cm,vertical sep=1.45cm},width=7.3cm,height=5.0cm,scale only axis=false,tick label style={font=\footnotesize},label style={font=\footnotesize},title style={font=\footnotesize},legend style={font=\scriptsize,draw=none,fill=white},grid=major,grid style={gray!15},scaled ticks=false]
\nextgroupplot[title={10\% outage rate},xlabel={SNR (dB)},ylabel={Rate (bits/use)},legend pos=north west]
\addplot[titblue,line width=0.7pt,mark=none] coordinates {
(-5,9.5098237)
(-2.5,14.372802)
(0,20.896192)
(2.5,29.277536)
(5,39.64813)
(7.5,52.065476)
(10,66.509463)
(12.5,82.88525)
(15,101.03515)
(17.5,120.75813)
(20,141.83243)
};
\addlegendentry{Gaussian}
\addplot[titblue,line width=0.7pt,only marks,mark=o,mark size=1.6pt,error bars/.cd,y dir=both,y explicit,/pgfplots/forget plot] coordinates {
(-5,9.5118049) +- (0,0.0071594187)
(0,20.8981) +- (0,0.0093936341)
(5,39.6452) +- (0,0.014002984)
(10,66.513137) +- (0,0.019504164)
(15,101.05369) +- (0,0.02369613)
(20,141.85018) +- (0,0.026763033)
};
\addplot[titorange,line width=0.7pt,mark=none] coordinates {
(-5,9.5968079)
(-2.5,14.509324)
(0,21.100951)
(2.5,29.570275)
(5,40.046437)
(7.5,52.580765)
(10,67.143723)
(12.5,83.63055)
(15,101.87632)
(17.5,121.67681)
(20,142.81034)
};
\addlegendentry{Rademacher}
\addplot[titorange,line width=0.7pt,only marks,mark=o,mark size=1.6pt,error bars/.cd,y dir=both,y explicit,/pgfplots/forget plot] coordinates {
(-5,9.6029978) +- (0,0.0051606025)
(0,21.104893) +- (0,0.0082306262)
(5,40.047346) +- (0,0.0089040625)
(10,67.142339) +- (0,0.011298056)
(15,101.86943) +- (0,0.012523948)
(20,142.80344) +- (0,0.020839062)
};
\addplot[titgreen,line width=0.7pt,mark=none] coordinates {
(-5,9.3026803)
(-2.5,14.052259)
(0,20.423073)
(2.5,28.611533)
(5,38.752536)
(7.5,50.912273)
(10,65.083611)
(12.5,81.186913)
(15,99.079089)
(17.5,118.57056)
(20,139.44649)
};
\addlegendentry{{Centered exponential}}
\addplot[titgreen,line width=0.7pt,only marks,mark=o,mark size=1.6pt,error bars/.cd,y dir=both,y explicit,/pgfplots/forget plot] coordinates {
(-5,9.3350238) +- (0,0.0089501504)
(0,20.500742) +- (0,0.01414977)
(5,38.8874) +- (0,0.023318073)
(10,65.294776) +- (0,0.032416593)
(15,99.346772) +- (0,0.034483616)
(20,139.76081) +- (0,0.042853028)
};
\nextgroupplot[title={Margin from deterministic center},xlabel={SNR (dB)},ylabel={Rate margin (bits/use)},legend pos=north west]
\addplot[titblue,line width=0.7pt,mark=none] coordinates {
(-5,0.37358009)
(-2.5,0.48660537)
(0,0.60623099)
(2.5,0.73058255)
(5,0.8605647)
(7.5,0.99865209)
(10,1.1473755)
(12.5,1.3082267)
(15,1.4812523)
(17.5,1.6652303)
(20,1.8581458)
};
\addlegendentry{Gaussian}
\addplot[titblue,line width=0.7pt,only marks,mark=o,mark size=1.6pt,error bars/.cd,y dir=both,y explicit,/pgfplots/forget plot] coordinates {
(-5,0.37159885) +- (0,0.0071594187)
(0,0.60432241) +- (0,0.0093936341)
(5,0.86349464) +- (0,0.014002984)
(10,1.1437013) +- (0,0.019504164)
(15,1.4627097) +- (0,0.02369613)
(20,1.8403907) +- (0,0.026763033)
};
\addplot[titorange,line width=0.7pt,mark=none] coordinates {
(-5,0.2865959)
(-2.5,0.3500834)
(0,0.40147123)
(2.5,0.43784285)
(5,0.46225787)
(7.5,0.48336325)
(10,0.51311509)
(12.5,0.56292681)
(15,0.64008239)
(17.5,0.74655736)
(20,0.8802294)
};
\addlegendentry{Rademacher}
\addplot[titorange,line width=0.7pt,only marks,mark=o,mark size=1.6pt,error bars/.cd,y dir=both,y explicit,/pgfplots/forget plot] coordinates {
(-5,0.28040596) +- (0,0.0051606025)
(0,0.3975293) +- (0,0.0082306262)
(5,0.46134866) +- (0,0.0089040625)
(10,0.51449934) +- (0,0.011298056)
(15,0.64697566) +- (0,0.012523948)
(20,0.88713254) +- (0,0.020839062)
};
\addplot[titgreen,line width=0.7pt,mark=none] coordinates {
(-5,0.58072349)
(-2.5,0.80714754)
(0,1.0793498)
(2.5,1.3965857)
(5,1.7561581)
(7.5,2.1518557)
(10,2.5732274)
(12.5,3.0065629)
(15,3.4373127)
(17.5,3.8528011)
(20,4.2440802)
};
\addlegendentry{{Centered exponential}}
\addplot[titgreen,line width=0.7pt,only marks,mark=o,mark size=1.6pt,error bars/.cd,y dir=both,y explicit,/pgfplots/forget plot] coordinates {
(-5,0.54837994) +- (0,0.0089501504)
(0,1.0016804) +- (0,0.01414977)
(5,1.6212944) +- (0,0.023318073)
(10,2.3620617) +- (0,0.032416593)
(15,3.1696299) +- (0,0.034483616)
(20,3.9297655) +- (0,0.042853028)
};
\end{groupplot}
\end{tikzpicture}
\caption{Outage rates at $\alpha=0.1$ for $p=n=64$ and $q=0.6$. Left: rates in bits per real channel use. Right: margins below $\mathcal I_n(\rho)/\log 2$. Curves give the full formula, and markers give Monte Carlo quantiles with $95\%$ rank intervals.}
\label{fig:mi-rate-snr}
\end{figure}

Beyond the outage curves at specific SNRs, Figure~\ref{fig:mi-rate-snr} examines the \(10\%\) outage rate over SNRs from 
$-5$ to $20$ dB, together with the margin
$(\mathcal I_n(\rho)-r_{n,0.1})/\log 2$ below the deterministic center.
Although the rates share the leading dependence on SNR, their margins
differ across coefficient laws. Centered exponential coefficients
require the largest margin and Rademacher coefficients the smallest in
these experiments. At $0$ dB with $p=n=64$ and $q=0.6$, the Gaussian
reference exceeds the empirical {centered exponential} outage rate by
$0.395$ bits per use, while the full formula differs from it by $-0.078$
bits per use. For Rademacher coefficients, the corresponding differences
are $-0.209$ and $-0.004$ bits per use.

To further assess the asymptotic accuracy of the proposed approximation, Table~\ref{tab:mi-outage} reports signed rate errors for several array
sizes, aspect ratios and correlation strengths at \(0\) dB. Positive errors
indicate rates above the empirical \(10\%\) outage rate, and negative
errors indicate conservative rate choices. With centered exponential
coefficients at \(q=0.6\), the absolute error of the full formula falls
from \(0.229\) to \(0.078\) and \(0.041\) bits per use as the square array size
increases from \(16\) to \(64\) and \(128\). For this setups, the corresponding empirical 
outage probabilities at the full-formula rates are \(3.55\%\), \(7.91\%\), and 
\(8.97\%\), respectively, converging toward the target \(10\%\) as the dimension grows. 
Moreover, the empirical \(1\%\) quantiles of the standardized mutual information 
are \(-1.63\), \(-2.11\), and \(-2.21\), approaching the standard normal value 
\(\Phi^{-1}(0.01)=-2.33\). Both rectangular antenna configurations show the same direction of correction.

\begin{table}[htbp]
\centering
\caption{Signed error in the $10\%$ outage rate at $0$ dB, in bits
per real channel use. Each entry is the analytical rate minus the
Monte Carlo quantile. For Gaussian coefficients the two formulas coincide.}
\label{tab:mi-outage}
\small
\begin{tabular}{lrrrrrr}
\hline
 & & Gaussian & \multicolumn{2}{c}{Rademacher}
 & \multicolumn{2}{c}{Centered exponential}\\
$(p,n)$ & $q$ & Full & Reference & Full & Reference & Full\\
\hline
$(16,16)$ & 0.6 & -0.008 & -0.208 & 0.005 & 0.259 & -0.229 \\
$(64,64)$ & 0.6 & -0.002 & -0.209 & -0.004 & 0.395 & -0.078 \\
$(128,128)$ & 0.6 & -0.005 & -0.202 & 0.001 & 0.430 & -0.041 \\
$(32,64)$ & 0.6 & -0.002 & -0.157 & -0.001 & 0.292 & -0.070 \\
$(64,32)$ & 0.6 & -0.005 & -0.248 & -0.005 & 0.435 & -0.118 \\
$(64,64)$ & 0 & 0.003 & -0.485 & -0.002 & 0.718 & -0.087 \\
$(64,64)$ & 0.85 & -0.013 & -0.071 & -0.010 & 0.112 & -0.057 \\
\hline
\end{tabular}
\end{table}

\subsection{Outage performance at fixed correlation spectra}

\begin{figure}[htbp]
\centering
\begin{tikzpicture}
\begin{groupplot}[group style={group size=2 by 1,horizontal sep=1.25cm,vertical sep=1.45cm},width=7.3cm,height=5.0cm,scale only axis=false,tick label style={font=\footnotesize},label style={font=\footnotesize},title style={font=\footnotesize},legend style={font=\scriptsize,draw=none,fill=white},grid=major,grid style={gray!15},scaled ticks=false]
\nextgroupplot[title={Mutual-information variance},xlabel={$\theta/\pi$},ylabel={Variance (bits/use)$^2$},legend to name=miFixedSpectraLegend,legend columns=3]
\addplot[titblue,line width=0.7pt,mark=none] coordinates {
(0,0.21203736)
(0.0625,0.21203736)
(0.125,0.21203736)
(0.1875,0.21203736)
(0.25,0.21203736)
};
\addlegendentry{Gaussian}
\addplot[titblue,line width=0.7pt,only marks,mark=o,mark size=1.6pt,error bars/.cd,y dir=both,y explicit,error bar style={draw=red},/pgfplots/forget plot] coordinates {
(0,0.20911307) +- (0,0.0040668913)
(0.0625,0.20986785) +- (0,0.004087224)
(0.125,0.21085262) +- (0,0.0041202451)
(0.1875,0.21194771) +- (0,0.0041460245)
(0.25,0.21272718) +- (0,0.0041729758)
};
\addplot[titorange,line width=0.7pt,mark=none] coordinates {
(0,0.020205815)
(0.0625,0.037179415)
(0.125,0.074917506)
(0.1875,0.10807382)
(0.25,0.12046565)
};
\addlegendentry{Rademacher}
\addplot[titorange,line width=0.7pt,only marks,mark=o,mark size=1.6pt,error bars/.cd,y dir=both,y explicit,error bar style={draw=red},/pgfplots/forget plot] coordinates {
(0,0.020321615) +- (0,0.00039505913)
(0.0625,0.037371926) +- (0,0.00073562185)
(0.125,0.075587273) +- (0,0.0015013668)
(0.1875,0.10907275) +- (0,0.0021640767)
(0.25,0.12142422) +- (0,0.0023958173)
};
\addplot[titgreen,line width=0.7pt,mark=none] coordinates {
(0,0.78753199)
(0.0625,0.73661119)
(0.125,0.62339692)
(0.1875,0.52392797)
(0.25,0.48675249)
};
\addlegendentry{{Centered exponential}}
\addplot[titgreen,line width=0.7pt,only marks,mark=o,mark size=1.6pt,error bars/.cd,y dir=both,y explicit,error bar style={draw=red},/pgfplots/forget plot] coordinates {
(0,0.66951216) +- (0,0.013341962)
(0.0625,0.63513887) +- (0,0.012639378)
(0.125,0.55599963) +- (0,0.011011018)
(0.1875,0.48359202) +- (0,0.0094979247)
(0.25,0.45438324) +- (0,0.0088755507)
};
\nextgroupplot[title={Margin at 10\% outage},xlabel={$\theta/\pi$},ylabel={Rate margin (bits/use)}]
\addplot[titblue,line width=0.7pt,mark=none] coordinates {
(0,0.66360919)
(0.0625,0.66360919)
(0.125,0.66360919)
(0.1875,0.66360919)
(0.25,0.66360919)
};
\addplot[titblue,line width=0.7pt,only marks,mark=o,mark size=1.6pt,error bars/.cd,y dir=both,y explicit,/pgfplots/forget plot] coordinates {
(0,0.66968631) +- (0,0.011797269)
(0.0625,0.66672939) +- (0,0.011996428)
(0.125,0.66999011) +- (0,0.012030555)
(0.1875,0.66822223) +- (0,0.012365404)
(0.25,0.6712951) +- (0,0.01280364)
};
\addplot[titorange,line width=0.7pt,mark=none] coordinates {
(0,0.12268797)
(0.0625,0.19939257)
(0.125,0.32921659)
(0.1875,0.42272925)
(0.25,0.45481687)
};
\addplot[titorange,line width=0.7pt,only marks,mark=o,mark size=1.6pt,error bars/.cd,y dir=both,y explicit,/pgfplots/forget plot] coordinates {
(0,0.12096788) +- (0,0.0038087602)
(0.0625,0.19931429) +- (0,0.0053244045)
(0.125,0.32830339) +- (0,0.0067516198)
(0.1875,0.42222861) +- (0,0.0085686974)
(0.25,0.45410666) +- (0,0.0090132402)
};
\addplot[titgreen,line width=0.7pt,mark=none] coordinates {
(0,1.6096763)
(0.0625,1.5369986)
(0.125,1.3704746)
(0.1875,1.2172964)
(0.25,1.158013)
};
\addplot[titgreen,line width=0.7pt,only marks,mark=o,mark size=1.6pt,error bars/.cd,y dir=both,y explicit,/pgfplots/forget plot] coordinates {
(0,1.4654893) +- (0,0.018855943)
(0.0625,1.4077395) +- (0,0.018602646)
(0.125,1.2791858) +- (0,0.021034058)
(0.1875,1.1592457) +- (0,0.018687724)
(0.25,1.1054657) +- (0,0.017632326)
};
\end{groupplot}
\path (group c1r1.south west) -- (group c2r1.south east) node[midway,below=10mm] {\pgfplotslegendfromname{miFixedSpectraLegend}};
\end{tikzpicture}
\caption{Effect of the correlation eigenvectors with both spectra fixed, for \(p = n = 64\) at \(0\) dB. Left: mutual-information variance. Right: the \(10\%\) outage-rate margin below \(\mathcal{I}_n(\rho)/\log 2\). Solid curves give the analytical formulas and markers give Monte Carlo values. Variance error bars indicate pointwise \(95\%\) Monte Carlo intervals derived from the standard error of the squared centered observations; rate markers include \(95\%\) rank intervals.}
\label{fig:mi-coordinate-effect}
\end{figure}
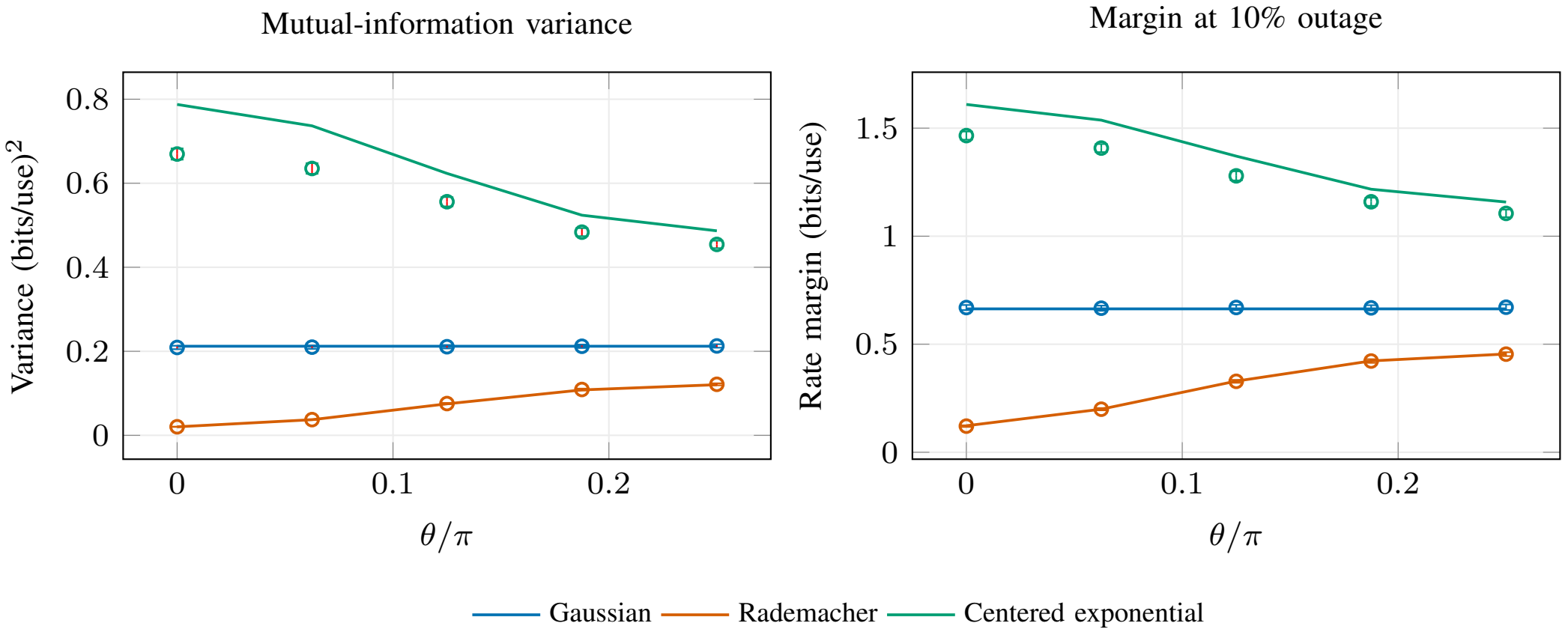

To isolate the dependence on the correlation eigenvectors, we define the rotation matrix \(\mathbf{O}_\theta\) and the matrix \(\mathbf{B}_\theta\) as
\begin{equation*}
	\mathbf{O}_\theta=\begin{pmatrix} \cos\theta & -\sin\theta \\ \sin\theta & \cos\theta \end{pmatrix},
	\qquad
	\mathbf{B}_\theta=\mathbf{O}_\theta \begin{pmatrix} 0.2 & 0 \\ 0 & 1.8 \end{pmatrix} \mathbf{O}_\theta^T,
\end{equation*}
and construct the correlation matrices as
\[
\bSigma_n = \Id_{p/2} \otimes \mathbf{B}_\theta, \qquad
\bT_{2n} = \Id_{n/2} \otimes \mathbf{B}_\theta, \qquad 0 \le \theta \le \pi/4.
\]
Varying \(\theta\) rotates the correlation eigenvectors in the coordinates of the independent array \(\bX_n\). While the spectra, traces, and the kernel \(d_{n,\rho}\) remain strictly fixed, the kernel \(a_{n,\rho}\) changes with \(\theta\). Additionally, because the diagonal entries of \(\mathbf{B}_\theta\) vary with \(\theta\), the individual antenna powers also vary across the settings in Figure~\ref{fig:mi-coordinate-effect}. We reuse the same realizations of \(\bX_n\) at the five values \(\theta = 0, \pi/16, \pi/8, 3\pi/16, \pi/4\).

Figure~\ref{fig:mi-coordinate-effect} shows the mutual-information variance and the \(10\%\) outage-rate margin for \(p = n = 64\) at \(0\) dB. As predicted by the theory, the Gaussian curves (\(\kappa_4=0\)) remain constant across all orientations because \(a_{n,\rho}\) vanishes. For non-Gaussian coefficients, the variance and the rate margin both increase with \(\theta\) for Rademacher inputs (\(\kappa_4 = -2\)), whereas both decrease with \(\theta\) for centered exponential inputs (\(\kappa_4 = 6\)). The analytical formulas and Monte Carlo simulations perfectly agree on these opposing trends. These differences in outage-rate margins, despite having identical correlation spectra, are a direct consequence of the orientation dependence of \(a_{n,\rho}\) in 
\eqref{eq:mi-mean}--\eqref{eq:mi-variance}.

{
\subsection{Fixed covariance and matched fourth moments}
\label{sec:mi-numerical-checks}
To hold the full covariance fixed, take \(p=n=64\),
\(\bSigma_n=\Id_{p/2}\otimes\bB_0\), and
\(\bT_{2n}=\Id_{n/2}\otimes\bB_{\pi/4}\). We set \(\bT_{1n}=\bSigma_n^{1/2}(\Id_{p/2}\otimes\mathbf O_\theta)\) and
use the same array realizations at \(\theta=0\) and \(\theta=\pi/4\). Because the channel covariance remains strictly unchanged, any variation in performance isolates the effect of the coordinate orientation. Note that
both \(\bT_{1n}^T\bT_{1n}\) and \(\bT_{2n}\) are nondiagonal at
\(\theta=\pi/4\).
At \(0\) dB, the rotation lowers \(a_{n,\rho}\) from \(0.1274\) to
\(0.0880\). Table~\ref{tab:fixed-covariance} shows that the empirical
\(10\%\) outage rate falls by \(0.106\) bits per use for Rademacher
coefficients and rises by \(0.160\) bits per use for centered exponential
coefficients, closely matching the predicted shifts of \(-0.112\) and \(+0.192\) bits per use.
\begin{table}[htbp]
	\centering
	\caption{Rates at the \(10\%\) target and achieved outage at \(0\) dB for fixed covariance. MC denotes the Monte Carlo quantile. The full and reference outage columns evaluate their respective formula rates and include pointwise \(95\%\) Wilson intervals.}
	\label{tab:fixed-covariance}
	\small
	\setlength{\tabcolsep}{5pt}
	\begin{tabular}{lrrrrrr}
		\hline
		& & & \multicolumn{2}{c}{Rate (bits/use)}
		& \multicolumn{2}{c}{Achieved outage (\%)}\\
		Coefficients & \(p=n\) & \(\theta\) & Full & MC & Full & Reference\\
		\hline
		Rademacher & 64 & \(0\)     &\quad 22.280 & \quad22.274 &\quad 10.440 [10.02, 10.87] & 0.910 [0.79, 1.05]\\
		Rademacher & 64 & \(\pi/4\) & 22.168 & 22.168 & 10.015 [9.61, 10.44] & 3.130 [2.90, 3.38]\\
		Centered exponential & 64 & \(0\)     & 21.273 & 21.342 & 8.330 [7.95, 8.72] & 32.695 [32.05, 33.35]\\
		Centered exponential & 64 & \(\pi/4\) & 21.465 & 21.502 & 8.935 [8.55, 9.34] & \quad27.460 [26.85, 28.08]\\
		\hline
	\end{tabular}
\end{table}

}

Furthermore, to verify that our central limit theorem relies strictly on the fourth moment and is robust against heavy tails, we perform a separate comparison at \(q=0.6\). We use centered exponential coefficients and \(\sqrt{3/5}\) times a Student \(t_5\) variable. Both laws have unit variance and \(\kappa_4=6\), so the full formula predicts the same rate for both at each array size. However, the standardized \(t_5\) law has an infinite fifth absolute moment, serving as a stress test for the finite fourth-moment condition. As shown in Table~\ref{tab:matched-moments}, at both sizes, the full rate improves calibration for each law relative to the Gaussian reference, and the \(t_5\) samples still show a smaller achieved outage than the centered exponential samples. At \(p=n=64\), the predicted bias is \(-0.237\) bits per use and the variance is \(0.432\) (bits/use)\(^2\). The empirical bias and variance are \((-0.206, 0.386)\) for centered exponential coefficients and \((-0.187, 0.341)\) for standardized \(t_5\) coefficients, demonstrating excellent agreement and confirming the sufficiency of the fourth-moment assumption.

\begin{table}[htbp]
	\centering
	\caption{Rates at the \(10\%\) target and achieved outage at \(0\) dB for matched fourth moments with \(q=0.6\). MC denotes the Monte Carlo quantile. The full and reference outage columns evaluate their respective formula rates and include pointwise \(95\%\) Wilson intervals.}
	\label{tab:matched-moments}
	\small
	\setlength{\tabcolsep}{5pt}
	\begin{tabular}{lrrrrr}
		\hline
		& & \multicolumn{2}{c}{Rate (bits/use)}
		& \multicolumn{2}{c}{Achieved outage (\%)}\\
		Coefficients & \quad\(p=n\) & Full & MC & Full & Reference\\
		\hline
		Centered exponential & 32 & 9.713 & 9.836 & \qquad6.495 [6.16, 6.84] & \qquad25.315 [24.72, 25.92]\\
		Standardized \(t_5\) & 32 & 9.713 & 9.924 & 4.735 [4.45, 5.04] & 22.085 [21.52, 22.67]\\
		Centered exponential & 64 & 20.423 & 20.512 & 7.570 [7.21, 7.94] & 26.770 [26.16, 27.39]\\
		Standardized \(t_5\) & 64 & 20.423 & 20.577 & 5.880 [5.56, 6.21] & 23.675 [23.09, 24.27]\\
		\hline
	\end{tabular}
\end{table}

\FloatBarrier
\section{Gaussian approximation for channel spectral statistics}
\label{sec:spectral-statistics}
To state the Gaussian approximation, we first introduce the linear
spectral statistic and its contour representation. 
Let
\begin{equation*}
	L=\limsup_n\|\bSigma_{n}\|\cdot\|\bT_{2n}\|\cdot(1+\sqrt{c_n})^2.
\end{equation*}
For each test function \(f\), real on the real axis and analytic on a
complex neighborhood of \([0,L]\), define
\[
L_n(f)=p\int f(x)\,d(F^{\bS_n}(x)-F_n^0(x))
=\tr f(\bS_n)-p\int f(x)\,dF_n^0(x).
\]
Choose \(b>L\) such that all test functions are analytic in a complex neighborhood of \([0,b]\). If a test function is specified only locally, we evaluate the statistic \(L_n(f)\) by extending its real values on \([0,b]\) to an arbitrary bounded measurable function on \(\mathbb{R}\). This extension is harmless, as the spectrum of \(\bS_n\) lies almost surely in \([0,b]\) for sufficiently large \(n\).  For \(s>0\), define the rectangular contour
\begin{equation}
	R_s=\{z=x+iy:-s<x<b+s,\ |y|<s\},\qquad
	\cC_s=\partial R_s \quad\text{(counterclockwise)}.
	\label{eq:contour-choice}
\end{equation}
Take \(\varepsilon_0>0\) sufficiently small and set
\(\cC=\cC_{\varepsilon_0}\), \(\cC_1=\cC_{\varepsilon_0}\),
\(\cC_2=\cC_{2\varepsilon_0}\). On the event $\{\|\bS_n\|\le b\}$, by Cauchy's integral formula, we have
\[
\operatorname{tr} f(\bS_n)
=-\frac{1}{2\pi i}\oint_{\cC} f(z)\operatorname{tr}(\bS_n-z\Id)^{-1}\,dz.
\]

With the contour representation established, we define the mean and
covariance functionals. For a test
function \(f\), define the mean functional
\begin{align}
\label{eq:mean-f}
\mu_n(f)=\,&\frac1{4\pi i}\oint_{\cC}f(z)\frac {d\log(1-d_n(z,z))}{dz}
\,dz-\kappa_4\frac1{4\pi i}\oint_{\cC}f(z)\frac {da_n(z,z)}{dz}
\,dz\notag\\
=\,&\mu_n^G(f)-\frac{\kappa_4}2\mu_n^D(f).
\end{align}
and for two test functions \(f,h\), define the covariance functional
\begin{align}
\label{eq:cov-f}
	V_n(f,h)=\,&\frac1{2\pi^2}\oint_{\cC_1}\oint_{\cC_2}
			f(z)h(w)\frac{\partial^2}{\partial z\partial w}
			\log(1-d_n(z,w))\,dz\,dw\notag\\
			&-\kappa_4\frac1{4\pi^2}\oint_{\cC_1}\oint_{\cC_2}
			f(z)h(w)\frac{\partial^2}{\partial z\partial w}
			a_n(z,w)\,dz\,dw\notag\\
			=\,&V_n^G(f,h)+\kappa_4V_n^D(f,h).
\end{align}
Here, the derivative \(d/dz\) along the diagonal is understood as \(\partial_1+\partial_2\) evaluated at \(w=z\). On the contour neighborhood, Lemma~\ref{lem:support-stability} ensures \(|d_n|\le\rho<1\) for all sufficiently large \(n\), so the logarithm \(\log(1-d_n)\) is evaluated using the principal power-series branch. We are now ready to state the main Gaussian approximation.
\begin{theorem}
\label{thm:main}
Under (A1)--(A3), let $f_1,\ldots,f_r$ satisfy the stated analyticity
condition and  define \[
\boldsymbol\mu_n=(\mu_n(f_j))_{j=1}^r,\qquad
\bV_n=(V_n(f_j,f_k))_{j,k=1}^r.
\] 
Then  for every
fixed $\bt\in\R^r$, we have
\begin{equation*}
\E\exp\left\{i\sum_{j=1}^r t_jL_n(f_j)\right\}
-\exp\Bigl\{i\bt^T\boldsymbol\mu_n-\tfrac12\bt^T\bV_n\bt\Bigr\}
\longrightarrow 0.
\end{equation*}
\end{theorem}
\begin{remark}\label{rem:limit-mu-V}
	If \(a_n(z,w)\) converges locally uniformly on a
	neighborhood of the contours and their diagonal to a limit \(a(z,w)\),
	then \(\boldsymbol\mu_n\to\boldsymbol\mu\) and
	\(\bV_n\to\bV\succeq0\), where \(\boldsymbol\mu,\bV\) are obtained by
	replacing \(d_n(z,w),a_n(z,w)\) with their limits \(d(z,w),a(z,w)\) in the definitions of
	\(\mu_n,V_n\). Consequently, we have
	\[
	(L_n(f_1),\ldots,L_n(f_r))^T
	\xrightarrow{D} N_r(\boldsymbol\mu,\bV).
	\]
\end{remark}

The assertion in Remark~\ref{rem:limit-mu-V} is proved as follows.
{By Appendix~\ref{sec:Gaussian}, \(d_n(z,w)\) converges locally
uniformly on the contour neighborhood to \(d(z,w)\).}
Proposition~\ref{prop:positive-kernel} gives \(\bV_n\succeq0\) for all large
\(n\), and the support and stability estimates give uniformly bounded
parameters. Consequently, \(\boldsymbol\mu_n\to\boldsymbol\mu\) and
\(\bV_n\to\bV\succeq0\). By Lévy's continuity theorem, the
convergence in distribution in Remark~\ref{rem:limit-mu-V} follows.

\section{Proof of Theorem~\ref{thm:main}}
\label{sec:strategy}
The Gaussian case is already known. If \(\bX_n\) is Gaussian, then
\(\kappa_4=0\), and Theorem~\ref{thm:main} follows from
{\cite[Theorem 1.2(ii)]{LiYinZheng2021}} under (A2)--(A3). In terms of our finite-\(n\) parameters, this Gaussian CLT implies that the mean and covariance functionals are given by \(\mu_n^{\rm G}(f)\) and \(V_n^{\rm G}(f,h)\). The explicit conversion from the limiting forms in \cite{BaiLiPan2019} to these finite-\(n\) contour integrals is provided in Appendix~\ref{sec:Gaussian}.

For non-Gaussian \(\bX_n\), we compare the characteristic function with
its Gaussian counterpart.  Let \(\bY_n=(y_{jk})\) be
independent of \(\bX_n\), with independent standard real Gaussian
entries.  To avoid higher-order moment assumptions, we truncate, center, and 
standardize the entries of \(\bX_n\) at \(\eta_n \sqrt{n}\). We choose 
\(\eta_n \downarrow 0\) arbitrarily slowly such that \(\eta_n \sqrt{n} \to \infty\) and
\[
\eta_n^{-4} \E\left[|x_{11}|^4 \mathbf{1}_{\{|x_{11}| > \eta_n \sqrt{n}\}}\right] \to 0,
\]
which is possible under the finite fourth-moment condition (A1). By standard truncation arguments, the probability that any entry is truncated is \(o(1)\), and the spectral norm remains bounded with probability tending to one. Furthermore, centering introduces a rank-one perturbation, and standardizing introduces a scaling error, both of which alter the Gram matrix in nuclear norm by \(o_p(1)\). Since \(f\) is Lipschitz on the support, these perturbations change the statistic \(L_n(f)\) by \(o_p(1)\). We still denote the resulting array by \(\bX_n=(x_{jk})\). The entries are i.i.d. and satisfy
\begin{align*}
	|x_{jk}|\le \eta_n\sqrt n,\quad \E x_{jk}=0,\quad \E x_{jk}^2=1,\quad 
	\kappa_{3n}=\E x_{jk}^3\to\kappa_3,\quad \kappa_{4n}=\E x_{jk}^4-3\to\kappa_4.
\end{align*} 
For \(0\le\theta\le\pi/2\), define the interpolation
\begin{align*}
	\bW_n(\theta)&=\bX_n\sin\theta+\bY_n\cos\theta,\qquad
	\bG_n(\theta)=\frac1n\bT_{1n}\bW_n(\theta)\bT_{2n}
	\bW_n^T(\theta)\bT_{1n}^T.
\end{align*}
Extend
\(f\) to a real function \(f_*\in C_c^\infty(\R)\) that agrees with \(f\)
near \([0,b]\), so that \(f_*(\bG_n(\theta))\) is well defined for all
\(\theta\). For a fixed real \(x\),  set
\begin{align*}
	Z_n(x,\theta)&=\E e^{ixS(\theta)},\qquad
	S(\theta)=\tr f_*(\bG_n(\theta))-p\int f(x)\,dF_n^0(x).
\end{align*}
The comparison between the Gaussian and non-Gaussian characteristic
functions is as follows.

\begin{proposition}
\label{prop:LSS-comparison}
Under the conditions of Theorem \ref{thm:main}, for each fixed $x\in\R$, we have
\begin{equation*}
 Z_n(x,\pi/2)=Z_n(x,0)
 \exp\left\{-\frac{\kappa_4}{2}
          \bigl(ix\mu_n^D(f_*)+x^2V_n^D(f_*,f_*)\bigr)\right\}+o(1).
\end{equation*}
\end{proposition}
The proof of Theorem~\ref{thm:main} reduces to
Proposition~\ref{prop:LSS-comparison}. Indeed, for the Gaussian case
\(\theta=0\), the
characteristic function is
\[
Z_n(x,0)=\exp\Bigl\{ix\mu_n^G(f_*)-\tfrac12x^2V_n^G(f_*,f_*)\Bigr\}+o(1).
\]
By Proposition \ref{prop:LSS-comparison}, we obtain
\[
Z_n(x,\pi/2)=\exp\Bigl\{ix\mu_n(f_*)-\tfrac12x^2V_n(f_*,f_*)\Bigr\}+o(1).
\]
Recalling the definition of  \(f_{j,*}\), it follows that
\[
\left|\E e^{i\sum_jt_jL_n(f_j)}
-\E e^{i\sum_jt_jL_n(f_{j,*})}\right|
\le2{\rm P}\left(\|\bS_n\|>b\right)=o(1).
\]
Taking \(x=1\) and \(f=\sum_jt_jf_{j}\), it yields
\[
\E e^{i\sum_jt_jL_n(f_{j})}=\E e^{i\sum_jt_jL_n(f_{j,*})}+o(1)
=\exp\left\{i\bt^T\boldsymbol\mu_n-\tfrac12\bt^T\bV_n\bt\right\}+o(1),
\]
which completes the proof of Theorem~\ref{thm:main}. Thus it remains only to prove
Proposition~\ref{prop:LSS-comparison}.

To prove the comparison in Proposition~\ref{prop:LSS-comparison}, we
use the fundamental theorem of calculus to write
\begin{equation}\label{zpi0rela}
	Z_n(x,\pi/2)-Z_n(x,0)
	=\int_0^{\pi/2}\frac{\partial Z_n(x,\theta)}{\partial \theta}\,d\theta.
\end{equation}
The main task is to compute \(\frac{\partial Z_n(x,\theta)}{\partial \theta}\).  For brevity, let \(\partial_{jk}\) denote
differentiation with respect to the \((j,k)\)-entry \(w_{jk}\) of \(\bW\). To handle the matrix function, we use the Fourier transform convention
\[
\widehat f_*(u)=\frac1{2\pi}\int_\R f_*(v)e^{-iuv}\,dv.
\]
Fourier inversion gives
\[
f_*(v)=\int_\R \widehat f_*(u)e^{iuv}\,du.
\]
Replacing the scalar \(v\) by the real symmetric matrix \(\bG_n(\theta)\), one finds
\[
f_*'(\bG_n(\theta))=i\int_\R u\widehat f_*(u)e^{iu\bG_n(\theta)}\,du.
\]
The chain rule and cyclicity of the trace give
\begin{equation*}
 \partial_{jk}S(\theta)=\frac2n
  [\bT_{1n}^Tf_*'(\bG_n(\theta))\bT_{1n}\bW_n(\theta)\bT_{2n}]_{jk}.
\end{equation*}
Consequently, it implies that
\begin{align*}
\frac{\partial Z_n(x,\theta)}{\partial\theta}
=&\E\left[ix\,e^{ixS(\theta)}\,\sum_{jk}\partial_{jk}S(\theta)\,w'_{jk}\right]
=\frac{2ix}{n}\sum_{jk}
\E\Bigl\{w'_{jk}
\left[\bT_{1n}^Tf_*'(\bG_n(\theta))\bT_{1n}\bW_n(\theta)\bT_{2n}\right]_{jk}
e^{ixS(\theta)}\Bigr\}.
\end{align*}
To expand entry by entry, fix \((j,k)\) and let
\(\bW_{njk}(w,\theta)\) be \(\bW_n(\theta)\) with its \((j,k)\)-entry
replaced by a real variable \(w\). Define \(\bG_{njk}(w,\theta)\) and
\(S(w,\theta)\) accordingly. This gives
\begin{equation*}
\frac{\partial Z_n(x,\theta)}{\partial\theta}
	=\frac{2ix}{n}\sum_{jk}\E\Big\{w'_{jk}\,\varphi_{jk}(w_{jk})\Big\}.
\end{equation*}
with $\varphi_{jk}(w)=
\left[\bT_{1n}^Tf_*'(\bG_{njk}(w,\theta))\bT_{1n}
\bW_{njk}(w,\theta)\bT_{2n}\right]_{jk}\,e^{ixS(w,\theta)}.$

Since \(w'_{jk}\) and \(\varphi_{jk}(w_{jk})\) are dependent, we
condition on all other entries. By Taylor's formula, we expand \(\varphi_{jk}(w)\) at
\(w=0\) as
\begin{equation*}
 \varphi_{jk}(w)=\sum_{l=0}^3\frac{w^l}{l!}\varphi_{jk}^{(l)}(0)
  +\frac{w^4}{6}\int_0^1(1-s)^3\varphi_{jk}^{(4)}(sw)\,ds.
\end{equation*}
 Independence and the Gaussian moments give
\begin{align*}
 &\E w'_{jk}=0,\qquad\qquad\qquad\qquad\qquad\qquad\, \E(w'_{jk}w_{jk})=0,\\
 &\E(w'_{jk}w_{jk}^2)=\kappa_{3n}\sin^2\theta\cos\theta,\qquad\qquad \ 
 \E(w'_{jk}w_{jk}^3)=\kappa_{4n}\sin^3\theta\cos\theta.
\end{align*}
Therefore, we see that
\begin{align*}
\frac{\partial Z_n(x,\theta)}{\partial\theta}&=I_1+I_2+I_r,
\end{align*}
where
\begin{align*}
 I_1&=\frac{ix\kappa_{3n}}n\sin^2\theta\cos\theta
                         \sum_{jk}\E\varphi_{jk}''(0),\qquad
 I_2=\frac{ix\kappa_{4n}}{3n}\sin^3\theta\cos\theta
                         \sum_{jk}\E\varphi_{jk}'''(0),\notag\\
 I_r&=\frac{ix}{3n}\sum_{jk}\E\left\{
       w'_{jk}w_{jk}^4\int_0^1(1-s)^3\varphi_{jk}^{(4)}(sw_{jk})\,ds\right\}.
\end{align*}
To estimate \(I_1\), \(I_2\) and \(I_r\), we invoke the following lemma.
\begin{lemma}
	\label{lem:LSS-transfer}
	Under the conditions of Theorem~\ref{thm:main}, the following estimates hold uniformly in \(\theta \in [0,\pi/2]\).
	
	\begin{enumerate}
		\item[(i)] The fifth-order partial derivative satisfies
		\[
		\left|\partial_{jk}^5 e^{ixS(\theta)}\right| \le C n^{-5/2}.
		\]
		
		\item[(ii)] The sum of the third-order terms admits the bound
		\[
		\left|\E\sum_{jk}\partial_{jk}^3 e^{ixS(\theta)}\right| \le C n^{-1/2}.
		\]
		
		\item[(iii)] The sum of the fourth-order terms has the asymptotic expansion
		\[
		\E\sum_{jk}\partial_{jk}^4 e^{ixS(\theta)} = -12\Big\{ix\mu_n^D(f_*)+x^2V_n^D(f_*,f_*)\Big\}Z_n(x,\theta)+o(1).
		\]
	\end{enumerate}
\end{lemma}
These bounds are proved in Appendix~\ref{sec:smooth}.  

With Lemma~\ref{lem:LSS-transfer} at hand, we now estimate the three
terms \(I_1\), \(I_2\) and \(I_r\). To apply the bounds from the lemma, we transform the derivatives of \(\varphi_{jk}\) back into the derivatives of \(e^{ixS(\theta)}\).  Using 
\begin{align}\label{phierela}
\partial_{jk}^{r+1}e^{ixS(\theta)}=\frac{2ix}n\varphi_{jk}^{(r)}(w_{jk}),
\end{align} we obtain
\begin{equation*}
 \sup_\theta|I_r|
 \le Cpn\,n^{-5/2}\sup_\theta\E(|w'_{11}|\,|w_{11}|^4)
 \le C\eta_n\to0.
\end{equation*}
To evaluate \(I_1\) and \(I_2\), we relate the derivatives at the zero-entry array (\(w=0\)) to those at the full array ( \(w=w_{jk}\)). Applying Taylor's formula with the integral remainder to \(e^{ixS(w,\theta)}\) 
at \(w=0\), we obtain
\begin{align*}
	\frac{\partial^3}{\partial w^3} e^{ixS(w,\theta)}\Big|_{w=w_{jk}} 
	&= \frac{\partial^3}{\partial w^3} e^{ixS(w,\theta)}\Big|_{w=0} 
	+ w_{jk} \frac{\partial^4}{\partial w^4} e^{ixS(w,\theta)}\Big|_{w=0} + w_{jk}^2 \int_0^1 (1-s) \frac{\partial^5}{\partial w^5} e^{ixS(w,\theta)}\Big|_{w=sw_{jk}} ds,\\
	\frac{\partial^4}{\partial w^4} e^{ixS(w,\theta)}\Big|_{w=w_{jk}} 
	&= \frac{\partial^4}{\partial w^4} e^{ixS(w,\theta)}\Big|_{w=0}  + w_{jk} \int_0^1 \frac{\partial^5}{\partial w^5} e^{ixS(w,\theta)}\Big|_{w=sw_{jk}} ds.
\end{align*}
Since \(w_{jk}\) is centered and independent of the zero-entry array, the linear terms 
have zero expectation. For the integral remainders, the fifth-order derivative 
is uniformly bounded by \(O(n^{-5/2})\) according to Lemma~\ref{lem:LSS-transfer} (i). 
Consequently, taking the expectation of these remainders yields terms bounded by 
\(\E[w_{jk}^2] \cdot O(n^{-5/2})\) and \(\E[|w_{jk}|] \cdot O(n^{-5/2})\), respectively.  Combining this with \eqref{phierela}, it yields
\begin{align*}
\E\left(\partial_{jk}^3 e^{ixS(\theta)}\right)=\frac{2ix}n\E\varphi_{jk}''(0)+O(n^{-5/2}),\qquad 
\E\left(\partial_{jk}^4 e^{ixS(\theta)}\right)=\frac{2ix}n\E\varphi_{jk}'''(0)+O(n^{-5/2}).
\end{align*}
Substituting these into the definitions of \(I_1\) and \(I_2\), and applying the bounds (ii) and (iii) from Lemma~\ref{lem:LSS-transfer}, one has
\begin{align*}
	I_1&=\frac{\kappa_{3n}}2\sin^2\theta\cos\theta
	\sum_{jk}\E\left(\partial_{jk}^3 e^{ixS(\theta)}\right)+O(n^{-1/2})=O(n^{-1/2}),\\
	I_2&=\frac{\kappa_{4n}}{6}\sin^3\theta\cos\theta
	\sum_{jk}\E\left(\partial_{jk}^4 e^{ixS(\theta)}\right)+O(n^{-1/2})\\
	&=-2\kappa_{4n}\sin^3\theta\cos\theta
	\Big\{ix\mu_n^D(f_*)+x^2V_n^D(f_*,f_*)\Big\}Z_n(x,\theta)+o(1).
\end{align*}
Hence, we get the linear differential equation
\begin{align*}
	\frac{\partial Z_n(x,\theta)}{\partial\theta}&=-2\kappa_{4n}\sin^3\theta\cos\theta
	\Big\{ix\mu_n^D(f_*)+x^2V_n^D(f_*,f_*)\Big\}Z_n(x,\theta)+o(1).
\end{align*}
Let \(\mathcal{F}(x,\theta)\) denote the coefficient in front of \(Z_n(x,\theta)\). 
From this differential equation and \eqref{zpi0rela}, we solve for \(Z_n(x,\theta)\) 
via the standard integrating factor method. This directly yields
\[
Z_n(x,\pi/2) = Z_n(x,0) \exp\left\{ \int_0^{\pi/2} \mathcal{F}(x,\theta) \,d\theta \right\} + o(1).
\]
Taking the limit \(\kappa_{4n} \to \kappa_4\) and evaluating the integral 
\(\int_0^{\pi/2} \sin^3\theta\cos\theta \,d\theta = 1/4\),  we obtain
\begin{equation*}
	Z_n(x,\pi/2)=Z_n(x,0)
	\exp\left\{-\frac{\kappa_4}{2}
	\bigl(ix\mu_n^D(f_*)+x^2V_n^D(f_*,f_*)\bigr)\right\}+o(1).
\end{equation*}
This completes the proof of Proposition~\ref{prop:LSS-comparison}.

\section{Conclusion}
\label{sec:conclusion}

In this paper, we have analyzed the mutual-information distribution and outage 
performance of spatially correlated non-Gaussian MIMO channels. A key physical 
insight is that the fourth-cumulant correction depends not only on the correlation 
eigenvalues but also on {the orientation of the correlation factors.} Consequently, channels with identical 
{covariances} can exhibit distinct outage-rate margins depending on the 
orientation of {these factors.} The derived analytical framework is highly 
tractable, as it relies solely on two scalar fixed-point equations along with 
matrix traces and diagonal sums, making it suitable for efficient system-level 
evaluations. Numerical results demonstrate that incorporating the fourth-cumulant 
term significantly enhances the accuracy of outage predictions across various 
fading distributions and antenna configurations. These findings can provide 
useful guidelines for robust rate selection in practical non-Gaussian MIMO systems.

\appendices
\section{}\label{sec:smooth}
Throughout this section, we set \(z = \zeta^2\) for nonreal \(\zeta\). By the 
analytic continuation established in Section II, all quantities are well-defined 
on the cut plane. We now prove the bounds in Lemma~\ref{lem:LSS-transfer}. The pointwise derivative and third-order bounds are established via the resolvent representation, while the fourth-order term is computed using the Cauchy--Pompeiu formula and the lifted contours in the \(\zeta\)-plane.

\subsection{Integral representation}
Define
\[
\bA(\theta)=\frac1{\sqrt n}\bT_{1n}\bW_n(\theta)\bT_{2n}^{1/2},
\qquad
\boldsymbol\Xi(\theta)=
\begin{pmatrix}
	0 & \bA(\theta)\\
	\bA^T(\theta) & 0
\end{pmatrix},
\qquad
g(v)=\frac12 f_*(v^2).
\]
The eigenvalues of \(\boldsymbol\Xi(\theta)\) are the positive and
negative singular values of \(\bA(\theta)\), together with \(|n-p|\)
additional zeros. Then we have
\[
\tr f_*(\bG_n(\theta))
=\tr f_*(\bA(\theta)\bA^T(\theta))
=\tr g(\boldsymbol\Xi(\theta))-\frac{n-p}{2}f_*(0).
\]
Substituting this into the definition of \(S(\theta)\) gives
\[
S(\theta)
=\tr g(\boldsymbol\Xi(\theta))
-\frac{n-p}{2}f_*(0)
-p\int f(x)\,dF_n^0(x).
\]
 Since the
last two terms do not depend on \(\bW\), for every \(r\ge1\), it follows that
\begin{align}\label{derisxi}
\partial_{jk}^r S(\theta)
=\partial_{jk}^r\tr g(\boldsymbol\Xi(\theta)).
\end{align}

To evaluate the entrywise derivatives of \(\tr g(\boldsymbol\Xi)\), we
express it as an integral of the resolvent \((\boldsymbol\Xi-\zeta\Id)^{-1}\).
By the Cauchy--Pompeiu formula, for a compactly supported
extension \(\widetilde g\in C_c^\infty(\mathbb C)\) of \(g\), we have
\begin{align}\label{caupf}
	g(\lambda)
	=\frac1\pi\int_{\mathbb C}
	\frac{\partial_{\bar\zeta}\widetilde g(\zeta)}
	{\lambda-\zeta}\,d^2\zeta,
	\qquad \lambda\in\mathbb R.
\end{align}
The formula itself only requires \(\widetilde g\) to be compactly
supported and continuously differentiable. Since the resolvent is singular on the real axis,
however, we further need the extension to have an antiholomorphic
derivative that decays sufficiently fast near the real axis, so that the
area integrals remain integrable up to the real axis.

We now construct such an extension. First, we build a preliminary extension by Taylor expansion
\[
\widetilde g_0(x+iy)=\chi_0(y)\sum_{k=0}^{6}\frac{(iy)^k}{k!}g^{(k)}(x),
\]
where \(\chi_0\in C_c^\infty(\mathbb R)\) is real, even, and equals
\(1\) near \(0\). Then \(\widetilde g_0\) has compact support in \(y\) and agrees with \(g\) on the real axis near \([-\sqrt b,\sqrt b]\). 
Since \(\chi_0=1\) and \(\chi_0'=0\) near \(y=0\), we have for small \(|y|\),
\[
\partial_{\bar\zeta}\widetilde g_0(x+iy)
=\frac12(\partial_x+i\partial_y)\widetilde g_0(x+iy)
=-\frac{y^6}{2\cdot6!}g^{(7)}(x)
=O(|y|^6).
\]
Next, we modify \(\widetilde g_0\) so that it agrees with the analytic
function \(\tfrac12 f(\zeta^2)\) in a complex neighborhood of
\([-\sqrt b,\sqrt b]\). By the choice of \(\varepsilon_0\), we may assume
\(g(x)=\tfrac12 f(x^2)\) on the real projection of a slightly larger
neighborhood.  Choose a real cutoff function \(\chi_1\in C_c^\infty(\mathbb C)\) such that
\[
\chi_1(\bar\zeta)=\chi_1(\zeta),\qquad
\chi_1(-\zeta)=\chi_1(\zeta)
\qquad(\zeta\in\mathbb C),
\]
and such that
\[
\chi_1(\zeta)=
\begin{cases}
	1, & \zeta \text{ in a smaller neighborhood of }
	[-\sqrt b,\sqrt b],\\[2pt]
	0, & \zeta \text{ outside a larger neighborhood of }
	[-\sqrt b,\sqrt b].
\end{cases}
\]
{To ensure convergence, we choose the support of \(\chi_1\) such that 
	\(\mathrm{supp}(\chi_1) \subset \{\zeta: \chi_0(\Im\zeta) = 1\}\) and the entire 
	support lies within the analytic convergence neighborhood of \(f(\zeta^2)/2\).} Since \(f(\zeta^2)\) is analytic near \(\operatorname{supp}\chi_1\), define
\[
\widetilde g(\zeta)
=\chi_1(\zeta)\,\tfrac12 f(\zeta^2)
+\bigl(1-\chi_1(\zeta)\bigr)\widetilde g_0(\zeta).
\]
Then \(\widetilde g=\tfrac12 f(\zeta^2)\) on the smaller neighborhood
and \(\widetilde g=\widetilde g_0\) outside the larger one.

Rewrite 
\[
\widetilde g(\zeta)
=\tfrac12 f(\zeta^2)
-(1-\chi_1(\zeta))\Bigl(\tfrac12 f(\zeta^2)-\widetilde g_0\Bigr).
\]
Since \(\tfrac12 f(\zeta^2)\) is analytic, we have
\[
\partial_{\bar\zeta}\Bigl(\tfrac12 f(\zeta^2)\Bigr)=0.
\]
Hence, it implies 
\[
\partial_{\bar\zeta}\widetilde g
=-\partial_{\bar\zeta}\Bigl[
(1-\chi_1)\Bigl(\tfrac12 f(\zeta^2)-\widetilde g_0\Bigr)
\Bigr]
=-\bigl(\partial_{\bar\zeta}(1-\chi_1)\bigr)
\Bigl(\tfrac12 f(\zeta^2)-\widetilde g_0\Bigr)
-(1-\chi_1)\,
\partial_{\bar\zeta}\Bigl(\tfrac12 f(\zeta^2)-\widetilde g_0\Bigr).
\]
{On the support of \(\chi_1\), and as \(y = \Im\zeta \to 0\), the 
	difference is}
\begin{align*}
	\frac{1}{2}f(\zeta^2) - \tilde{g}_0(\zeta) 
	&= \frac{(iy)^7}{7!} g^{(7)}(x) + O(|y|^8),
\end{align*}
{where the remainder \(O(|y|^8)\) holds uniformly for \(x\) in the 
	compact support.}
Since \(\chi_1\in C_c^\infty(\mathbb C)\), both \(\chi_1\) and
\(\partial_{\bar\zeta}\chi_1\) are bounded. Together with the above two equalities, it gives
\begin{equation}
	\partial_{\bar\zeta}\widetilde g=O(|y|^{6}).
	\label{eq:almost-analytic1}
\end{equation}
Differentiating once more in \(\zeta\), we obtain
\begin{equation}
	w_g=\partial_\zeta\partial_{\bar\zeta}\widetilde g=O(|y|^{5})
	\qquad(y\to0).
	\label{eq:almost-analytic2}
\end{equation}
Finally, since \(\chi_1\) and \(\widetilde g_0\) are compactly
supported, \(\widetilde g\) is compactly supported, and hence so is its
derivative \(w_g\).

By \eqref{caupf} and the construction of \(\widetilde g\), it follows that
\begin{equation*}
	\tr g(\boldsymbol\Xi)
	=\frac1\pi\lim_{\epsilon\downarrow0}
	\int_{|\Im\zeta|>\epsilon}
	\partial_{\bar\zeta}\widetilde g(\zeta)\,
	\tr(\boldsymbol\Xi-\zeta\Id)^{-1}\,d^2\zeta
	.
\end{equation*}
To differentiate \(\tr g(\boldsymbol\Xi)\) with respect to \(w_{jk}\),
we need the corresponding derivatives of the resolvent
\(\tr(\boldsymbol\Xi-\zeta\Id)^{-1}\).

\subsection{Resolvent polynomials}
Let \(\be_j^{(p)},\be_k^{(n)}\) be the standard coordinate vectors, and set
\[
\bu_j=\binom{\bT_{1n}\be_j^{(p)}}0,\qquad
\bv_k=\binom0{\bT_{2n}^{1/2}\be_k^{(n)}},\qquad
\bK_{jk}=\bu_j\bv_k^T+\bv_k\bu_j^T.
\]
Define \(\bU=(\bu_1,\ldots,\bu_p)\), \(\bV=(\bv_1,\ldots,\bv_n)\), and
\begin{align}\label{expressab}
A_j(\zeta)=\bu_j^T(\boldsymbol\Xi-\zeta\Id)^{-1}\bu_j,\quad
B_k(\zeta)=\bv_k^T(\boldsymbol\Xi-\zeta\Id)^{-1}\bv_k,\quad
\bD(\zeta)=\bU^T(\boldsymbol\Xi-\zeta\Id)^{-1}\bV=(D_{jk}(\zeta)).
\end{align}
Then
\[
\partial_{jk}\boldsymbol\Xi=n^{-1/2}\bK_{jk},\qquad
\rank(\bK_{jk})\le2,\qquad
\|\bK_{jk}\|\le C,
\]
and
\begin{equation}
	|A_j(\zeta)|\le C|\Im\zeta|^{-1},\quad|B_k(\zeta)|\le C|\Im\zeta|^{-1},\quad\|\bD(\zeta)\|\le C|\Im\zeta|^{-1},\quad\|\bD(\zeta)\|_F^2\le Cn|\Im\zeta|^{-2}.
	\label{eq:D-bounds}
\end{equation}

Note that
\[
(\boldsymbol\Xi-\zeta\Id)^{-1}(\boldsymbol\Xi-\zeta\Id)=\Id.
\]
Differentiating both sides with respect to \(w_{jk}\), it yields 
\[
\partial_{jk}\bigl[(\boldsymbol\Xi-\zeta\Id)^{-1}\bigr]
(\boldsymbol\Xi-\zeta\Id)
+(\boldsymbol\Xi-\zeta\Id)^{-1}
(\partial_{jk}\boldsymbol\Xi)=0,
\]
Hence, we get
\[
\partial_{jk}(\boldsymbol\Xi-\zeta\Id)^{-1}
=-n^{-1/2}
(\boldsymbol\Xi-\zeta\Id)^{-1}
\bK_{jk}
(\boldsymbol\Xi-\zeta\Id)^{-1}.
\]
Repeating the procedure \(t\) times, we deduce that
\begin{equation*}
	\partial_{jk}^t(\boldsymbol\Xi-\zeta\Id)^{-1}=(-1)^tt!n^{-t/2}(\boldsymbol\Xi-\zeta\Id)^{-1}
	(\bK_{jk}(\boldsymbol\Xi-\zeta\Id)^{-1})^t.
\end{equation*}
For $r\ge1$, define 
\begin{equation*}
	P_{r,jk}(\zeta)=(-1)^{r-1}(r-1)!n^{-r/2}
	\tr((\boldsymbol\Xi-\zeta\Id)^{-1}\bK_{jk})^r.
\end{equation*}
Differentiating the resolvent and using the cyclicity of the trace, we obtain
\begin{equation}
	\partial_{jk}^r\tr(\boldsymbol\Xi-\zeta\Id)^{-1}=-\partial_\zeta P_{r,jk}(\zeta).
	\label{eq:polynomial-derivative}
\end{equation}
Using $\|(\boldsymbol\Xi-\zeta\Id)^{-1}\|\le|\Im\zeta|^{-1}$
and $\|\bK_{jk}\|\le C$,  it implies
\begin{equation}
	\|\partial_{jk}^t(\boldsymbol\Xi-\zeta\Id)^{-1}\|_*
	\le C_tn^{-t/2}|\Im\zeta|^{-t-1},\qquad	|P_{t,jk}(\zeta)|\le C_t n^{-t/2}|\Im\zeta|^{-t},\qquad t\ge1.
	\label{eq:G-derivabound}
\end{equation}

For later use, we expand \(P_{r,jk}\) for \(1\le r\le4\) in terms of the
coordinate functions \(A_j\), \(B_k\), and \(D_{jk}\). This explicit
form will be used to evaluate the fourth-order correction. Since\[
\bK_{jk}
=\begin{pmatrix}\bu_j&\bv_k\end{pmatrix}
\begin{pmatrix}\bv_k^T\\ \bu_j^T\end{pmatrix},
\] the cyclicity of the trace gives
\begin{align*}
	\tr((\boldsymbol\Xi-\zeta\Id)^{-1}\bK_{jk})^r=	\tr\left(	\begin{pmatrix}\bv_k^T\\ \bu_j^T\end{pmatrix}(\boldsymbol\Xi-\zeta\Id)^{-1}\begin{pmatrix}\bu_j&\bv_k\end{pmatrix}
	\right)^r=\tr\left(\begin{pmatrix}
		D_{jk}(\zeta) & B_k(\zeta)\\
		A_j(\zeta) & D_{jk}(\zeta)
	\end{pmatrix}^r\right).
\end{align*}
Hence, we get
\begin{align}
	P_{1,jk}(\zeta)=&\,2n^{-1/2}D_{jk}(\zeta),\qquad\qquad\qquad\quad\,\quad
	P_{3,jk}(\zeta)=4n^{-3/2}(D_{jk}^3(\zeta)+3A_j(\zeta)B_k(\zeta)D_{jk}(\zeta)),\notag\\
P_{2,jk}(\zeta)=&-2n^{-1}(A_j(\zeta)B_k(\zeta)+D_{jk}^2(\zeta)),	\quad
	P_{4,jk}(\zeta)=-12n^{-2}(A_j^2(\zeta)B_k^2(\zeta)+6A_j(\zeta)B_k(\zeta)D_{jk}^2(\zeta)+D_{jk}^4(\zeta)).
	\label{eq:first-four}
\end{align}

Having computed the resolvent derivatives, we return to the
differentiation of the integral representation. It follows from differentiating under the integral sign that
\[
\partial_{jk}^r\tr g(\boldsymbol\Xi)
=\frac1\pi\lim_{\epsilon\downarrow0}
\int_{|\Im\zeta|>\epsilon}
\partial_{\bar\zeta}\widetilde g(\zeta)\,
\partial_{jk}^r\tr(\boldsymbol\Xi-\zeta\Id)^{-1}\,d^2\zeta.
\]
Substituting \eqref{eq:polynomial-derivative}, we obtain
\[
\partial_{jk}^r\tr g(\boldsymbol\Xi)
=-\frac1\pi\lim_{\epsilon\downarrow0}
\int_{|\Im\zeta|>\epsilon}
\partial_{\bar\zeta}\widetilde g(\zeta)\,
\partial_\zeta P_{r,jk}(\zeta)\,d^2\zeta.
\]
For \(\epsilon>0\), set \(D_\epsilon=\{\zeta:\ |\Im\zeta|>\epsilon\}\). Using the complex Stokes formula, we can get
\[
\int_{D_\epsilon} \partial_\zeta h(\zeta)\,d^2\zeta
=-\frac{1}{2i}\oint_{\partial D_\epsilon} h(\zeta)\,d\bar\zeta
\]
where $h(\zeta)=(\partial_{\bar\zeta}\widetilde g(\zeta))\,P_{r,jk}(\zeta).$ 
Together with
\[
\partial_\zeta h(\zeta)
=w_g(\zeta)\,P_{r,jk}(\zeta)
+\partial_{\bar\zeta}\widetilde g(\zeta)\,\partial_\zeta P_{r,jk}(\zeta),
\]
it yields
\begin{equation*}
	\int_{D_\epsilon} \partial_{\bar\zeta}\widetilde g(\zeta)\,\partial_\zeta P_{r,jk}(\zeta)\,d^2\zeta
	=-\int_{D_\epsilon} w_g\,P_{r,jk}(\zeta)\,d^2\zeta
	-\frac{1}{2i}\oint_{\partial D_\epsilon}
	(\partial_{\bar\zeta}\widetilde g(\zeta))\,P_{r,jk}(\zeta)\,d\bar\zeta.
\end{equation*}
On the boundary \(\partial D_\epsilon\), we have \(|\Im\zeta|=\epsilon\). Combining with \eqref{eq:almost-analytic1} and  \eqref{eq:polynomial-derivative}, the boundary term satisfies
\[
\left|\oint_{\partial D_\epsilon}
\partial_{\bar\zeta}\widetilde g\,P_{r,jk}\,d\bar\zeta\right|
\le C_r n^{-r/2}\epsilon^{6-r}.
\]
For \(1\le r\le5\), we obtain
\[
\partial_{jk}^r\tr g(\boldsymbol\Xi)
=\frac1\pi\lim_{\epsilon\downarrow0}
\int_{D_\epsilon}
w_g(\zeta)\,P_{r,jk}(\zeta)\,d^2\zeta=\frac1\pi\int_{\mathbb C\setminus\mathbb R}
w_g(\zeta)\,P_{r,jk}(\zeta)\,d^2\zeta.
\]
Defining the weighted functional
\begin{equation*}
	\mathcal T_g (h)
	=\frac1\pi\int_{\mathbb C\setminus\mathbb R}
	w_g(\zeta)h(\zeta)\,d^2\zeta,
\end{equation*}
we obtain from \eqref{derisxi}
\begin{equation*}
	S_r=\partial_{jk}^rS(\theta)
	=\mathcal T_g( P_{r,jk}),
	\qquad 1\le r\le5.
\end{equation*}

\subsection{Third-order term and remainder}
We first establish the individual derivative bounds. Using \eqref{eq:almost-analytic2} and \eqref{eq:G-derivabound}, it follows that
\[
|S_r|
\le \frac1\pi\int_{\operatorname{supp}w_g}
|w_g(\zeta)|\,|P_{r,jk}(\zeta)|\,d^2\zeta
\le C_r n^{-r/2}
\int_{\operatorname{supp}w_g}
|\Im\zeta|^{5-r}\,d^2\zeta.
\]
Since \(\operatorname{supp}w_g\) is bounded and
\(|\Im\zeta|^{5-r}\) is integrable there for \(1\le r\le5\), the
integral is finite. Hence
\begin{equation*}
|S_r|\le C_r n^{-r/2},
	\qquad 1\le r\le5.
\end{equation*}
By the chain rule, it yields
\begin{align*}
	\partial_{jk}^3 e^{ixS(\theta)}
	&=e^{ixS(\theta)}\Bigl[
	i x S_3
	-3 x^2 S_1S_2
	-i x^3 S_1^3
	\Bigr],\\[2mm]
	\partial_{jk}^4 e^{ixS(\theta)}
	&=e^{ixS(\theta)}\Bigl[
	i x S_4
	-4 x^2 S_1S_3
	-3 x^2 S_2^2
	-6 i x^3 S_1^2S_2
	+x^4 S_1^4
	\Bigr],\\[2mm]
	\partial_{jk}^5 e^{ixS(\theta)}
	&=e^{ixS(\theta)}\Bigl[
	i x S_5
	-5 x^2 S_1S_4
	-10 x^2 S_2S_3
	-10 i x^3 S_1^2S_3
	-15 i x^3 S_1S_2^2
	+10 x^4 S_1^3S_2
	+i x^5 S_1^5
	\Bigr].
\end{align*}
Therefore, together with $|e^{ixS(\theta)}|=1$, we conclude that
\[
\bigl|\partial_{jk}^5 e^{ixS(\theta)}\bigr|
\le C n^{-5/2}.
\]
This proves assertion (i).

Now we turn to the third-order term. Summing the identity for \(\partial_{jk}^3 e^{ixS(\theta)}\)
over \(j,k\), it gives
\[
\sum_{jk}\partial_{jk}^3 e^{ixS(\theta)}
=e^{ixS(\theta)}\Bigl[
i x \sum_{jk}S_3-3 x^2 \sum_{jk}S_1S_2-i x^3 \sum_{jk}S_1^3
\Bigr].
\]Since \(|e^{ixS}|=1\), it suffices to bound
\(\sum_{jk}S_3\), \(\sum_{jk}S_1S_2\), and \(\sum_{jk}S_1^3\). By \eqref{eq:first-four}, we have
\[
\sum_{jk}S_3
=4n^{-3/2}\mathcal T_g\Bigl\{
\sum_{jk}(D_{jk}^3(\zeta)+3A_j(\zeta)B_k(\zeta)D_{jk}(\zeta))\Bigr\}.
\]
Applying \eqref{eq:D-bounds}, it follows that
\begin{equation*}
\left|	\sum_{jk}A_j(\zeta)B_k(\zeta)D_{jk}(\zeta)\right|=|\boldsymbol\alpha^T\bD(\zeta)\boldsymbol\beta|\le\|\bD(\zeta)\|\cdot\|\boldsymbol{\alpha}\|_2 \|\boldsymbol{\beta}\|_2 \le Cn|\Im\zeta|^{-3}
\end{equation*}
and
\begin{equation*}
	\sum_{jk}|D_{jk}(\zeta)|^3\le\|\bD(\zeta)\|_F^2\|\bD(\zeta)\|\le Cn|\Im\zeta|^{-3}.
\end{equation*}
where $\boldsymbol\alpha=(A_1(\zeta),\cdots,A_p(\zeta))^T$, $\boldsymbol\beta=(B_1(\zeta),\cdots,B_n(\zeta))^T$, and \(\|\cdot\|_2\) 
denotes the standard Euclidean norm for complex vectors. 
Together with \eqref{eq:almost-analytic2}, we get
\[
\Bigl|\sum_{jk}S_3\Bigr|\le Cn^{-1/2}\int_{\operatorname{supp}w_g}
|\Im\zeta|^{2}\,d^2\zeta\le Cn^{-1/2}.
\]
The same argument yields
\[
\sum_{jk}S_1S_2=O(n^{-1/2}),\qquad
\sum_{jk}S_1^3
=O(n^{-1/2}).
\]
Therefore, we conclude that
\begin{equation*}
	\Bigl|\E\sum_{jk}\partial_{jk}^3 e^{ixS(\theta)}\Bigr|
	\le Cn^{-1/2}.
\end{equation*}
This establishes assertion (ii).

\subsection{The fourth-order term}
\label{sec:general-LSS}
Recall that
\begin{align*}
	\sum_{jk}\partial_{jk}^4 e^{ixS(\theta)}
	&=e^{ixS(\theta)}\Bigl[
	i x \sum_{jk}S_4
	-4 x^2 \sum_{jk}S_1S_3
	-3 x^2 \sum_{jk}S_2^2
	-6 i x^3 \sum_{jk}S_1^2S_2
	+x^4\sum_{jk} S_1^4
	\Bigr].
\end{align*}
 By \eqref{eq:first-four}, it follows that
\[
\sum_{jk}S_4
=-12n^{-2}\mathcal T_g\left\{\sum_{jk}A_j^2(\zeta)B_k^2(\zeta)+6\sum_{jk}A_j(\zeta)B_k(\zeta)D_{jk}^2(\zeta)+\sum_{jk}D_{jk}^4(\zeta)\right\}.
\]
The last two terms contain at least two \(D_{jk}\) factors. By
\eqref{eq:D-bounds} and \(|D_{jk}(\zeta)|\le\|\bD(\zeta)\|\),  we get
\[
n^{-2}\sum_{jk}|A_j(\zeta)B_k(\zeta)D_{jk}^2(\zeta)|
\le Cn^{-2}|\Im\zeta|^{-2}\|\bD(\zeta)\|_F^2
\le Cn^{-1}|\Im\zeta|^{-4}
\]
and
\[
n^{-2}\sum_{jk}|D_{jk}(\zeta)|^4
\le n^{-2}\|\bD(\zeta)\|_F^2\|\bD(\zeta)\|^2
\le Cn^{-1}|\Im\zeta|^{-4}.
\]
Combining the two estimates, it is apparent that
\[
n^{-2}\mathcal T_g\left\{6\sum_{jk}A_j(\zeta)B_k(\zeta)D_{jk}^2(\zeta)+\sum_{jk}D_{jk}^4(\zeta)\right\}\le Cn^{-1}\int_{\operatorname{supp}w_g}
|\Im\zeta|\,d^2\zeta\le Cn^{-1}.
\]
Hence, we see that
\[
\sum_{jk}S_4
=-12\mathcal T_g\{J_n(\zeta,\zeta)\}+O(n^{-1})
\]
where
\begin{equation*}
	J_n(\zeta_1,\zeta_2)=\frac1{n^2}
	\sum_j A_j(\zeta_1)A_j(\zeta_2)
	\sum_k B_k(\zeta_1)B_k(\zeta_2).
\end{equation*}

  For \(S_2^2\), we get from \eqref{eq:first-four}
  \begin{align*}
  	\sum_{jk}S_2^2=\frac4{n^2\pi^2}\int_{\mathbb C\setminus\mathbb R}\int_{\mathbb C\setminus\mathbb R}
  	w_g(\zeta_1)w_g(\zeta_2)\sum_{jk}\Big(A_j(\zeta_1)B_k(\zeta_1)+D_{jk}^2(\zeta_1)\Big)
  	\Big(A_j(\zeta_2)B_k(\zeta_2)+D_{jk}^2(\zeta_2)\Big)\,d^2\zeta_1d^2\zeta_2.
  \end{align*}
  Expanding the product, the term without \(D_{jk}\) factors is
  \[
  \sum_{jk}A_j(\zeta_1)B_k(\zeta_1)A_j(\zeta_2)B_k(\zeta_2)
  =n^2J_n(\zeta_1,\zeta_2).
  \]
This gives the
  main contribution
  \[
  4(\mathcal T_g\otimes\mathcal T_g)J_n(\zeta_1,\zeta_2).
  \]
 The remaining three terms each contain at least two \(D_{jk}\) factors.
 By the same argument as for \(S_4\), they are all \(O(n^{-1})\) after
 integration.  Hence, we obtain
 \begin{align*}
 	\sum_{jk}S_2^2&=4(\cT_g\otimes\cT_g)J_n(\zeta_1,\zeta_2)
 	+O(n^{-1}).
 \end{align*} 
 The other terms \(S_1S_3\), \(S_1^2S_2\), and \(S_1^4\) in the
fourth-order expansion also contain at least two \(D_{jk}\) factors. The same argument as for \(S_4\) and \(S_2^2\)
gives
\[
\sum_{jk}S_1S_3=O(n^{-1}),\qquad
\sum_{jk}S_1^2S_2=O(n^{-1}),\qquad
\sum_{jk}S_1^4=O(n^{-1}),
\]
uniformly over all real arrays. Therefore, we conclude that
\begin{align}
	\sum_{jk}\partial_{jk}^4 e^{ixS(\theta)}
&=-12e^{ixS(\theta)}\Bigl[
i x \mathcal T_g\{J_n(\zeta,\zeta)\}
+ x^2(\cT_g\otimes\cT_g)J_n(\zeta_1,\zeta_2)
\Bigr]+O(n^{-1}).
	\label{eq:integrated-fourth}
\end{align}

We now replace the random kernel \(J_n\) by its deterministic counterpart \(a_n\). Define the deterministic coordinates
\[
A_j^0(\zeta)=-\zeta^{-1}[\bQ_1(\zeta^2)]_{jj},\qquad
B_k^0(\zeta)=-\zeta^{-1}[\bQ_2(\zeta^2)]_{kk}.
\]
To establish the replacement, we first prove the pointwise convergence. Expanding the difference yields
\[
A_j(\zeta_1)A_j(\zeta_2)-A_j^0(\zeta_1)A_j^0(\zeta_2)
=(A_j(\zeta_1)-A_j^0(\zeta_1))A_j(\zeta_2)
+A_j^0(\zeta_1)(A_j(\zeta_2)-A_j^0(\zeta_2)).
\]
By \eqref{expressab}, the random coordinates satisfy
\begin{equation}\label{ajbound}
	|A_j(\zeta)|\le \|\bu_j\|^2\|(\boldsymbol\Xi-\zeta\Id)^{-1}\|\le \frac{1}{|\Im\zeta|}{\left[\bT_{1n}^T\bT_{1n}\right]_{jj}}.
\end{equation}
Together with Lemma \ref{lem:support-stability}, it implies
\begin{align*}
\frac1p\sum_{j=1}^p\E|A_j(\zeta)|^2 \le \frac{C}{|\Im\zeta|^2},\quad\qquad \frac1p\sum_{j=1}^p\E|A_j^0(\zeta)|^2 \le \frac{C}{|\Im\zeta|^2}.
\end{align*}
Using  Proposition~\ref{prop:coordinate-DE} and the Cauchy--Schwarz inequality, we obtain
\begin{align*}
	\E\left|\frac1p\sum_j
	\{A_j(\zeta_1)A_j(\zeta_2)-A_j^0(\zeta_1)A_j^0(\zeta_2)\}\right|
	&\le C\sum_{\ell=1}^2
	\left(\frac1p\sum_j\E\left|A_j(\zeta_{\ell})-A_j^0(\zeta_{\ell})\right|^2\right)^{1/2}=o(1).
\end{align*}
The same bound holds for the sum over \(k\).  Since the product of the two deterministic sums equals
\[
\sum_j A_j^0(\zeta_1)A_j^0(\zeta_2)
\sum_k B_k^0(\zeta_1)B_k^0(\zeta_2)
=n^2a_n(\zeta_1^2,\zeta_2^2),
\]
we obtain
\begin{equation}
	\sup_\theta\E|J_{n}(\zeta_1,\zeta_2)
	-a_n(\zeta_1^2,\zeta_2^2)|\longrightarrow0
	\label{eq:kernel-replacement}
\end{equation}
for every fixed nonreal pair, including equal arguments. 

Since this convergence lacks uniformity in \(\zeta_1, \zeta_2\) near the real axis, we cannot directly interchange the limit and the integral. To justify the replacement of \(J_n(\zeta_1,\zeta_2)\) by \(a_n(\zeta_1^2,\zeta_2^2)\) inside the contour integrals, we require a uniform envelope bound on the error term. To this end, let
\[
R_{n,\theta}(\zeta_1,\zeta_2)
= \E\bigl|J_{n}(\zeta_1,\zeta_2) - a_n(\zeta_1^2,\zeta_2^2)\bigr|.
\]
We first bound the random kernel \(J_n\) using the sample-wise coordinate bounds. Applying \eqref{ajbound}, it follows that
$$\sum_{j=1}^p |A_j(\zeta_1)A_j(\zeta_2)|\le  \frac{\tr(\bSigma_{n}^2)}{|\Im\zeta_1\Im\zeta_2|}.$$
By the completely analogous argument, the coordinates \(B_k\) satisfy $|B_k(\zeta)|\le {|\Im\zeta|}^{-1} [\bT_{2n}]_{kk},$ which yields
\[
\sum_{k=1}^n |B_k(\zeta_1)B_k(\zeta_2)|
\le \frac{\tr(\bT_{2n}^2)}{|\Im\zeta_1\Im\zeta_2|}.
\]
Hence, one has
\[
\E|J_{n}(\zeta_1,\zeta_2)|
\le \frac{C}{|\Im\zeta_1\Im\zeta_2|^2}.
\]
Because the deterministic coordinates \(A_j^0\) and \(B_k^0\) satisfy the exact same bounds, the deterministic kernel \(a_n\) obeys the identical estimate. Consequently, the error term satisfies
\begin{equation}
R_{n,\theta}(\zeta_1,\zeta_2) \le \frac{C}{|\Im\zeta_1\Im\zeta_2|^2}.
	\label{eq:kernel-integrable-envelope}
\end{equation}
In particular, on the diagonal \(\zeta_1 = \zeta_2 = \zeta\), we have 
\begin{equation}
	R_{n,\theta}(\zeta,\zeta)\le C|\Im\zeta|^{-4}.
	\label{eq:kernel-integrable-envelope1}
\end{equation}

With this envelope bound in hand, we can now justify the replacement by decomposing the integration domain into two regions: \(D_\epsilon = \{\zeta: |\Im\zeta| \ge \epsilon\}\) and its complement \(D_\epsilon^c\) near the real axis. On the region \(D_\epsilon\), by \eqref{eq:kernel-replacement} and the dominated convergence theorem,  we see that the integrated error vanishes as \(n\to\infty\), uniformly in \(\theta\). For regions involving the singular strip \(D_\epsilon^c\), combining \eqref{eq:almost-analytic2} with  \eqref{eq:kernel-integrable-envelope} and \eqref{eq:kernel-integrable-envelope1}, we have 
\begin{align*}
	&\sup_{n,\theta}\int_{D_\epsilon^c}
	|w_g(\zeta)|R_{n,\theta}(\zeta,\zeta)\,d^2\zeta
	\le C\epsilon^2, \qquad\sup_{n,\theta}\iint_{D_\epsilon^c \times D_\epsilon^c}
	|w_g(\zeta_1)w_g(\zeta_2)|R_{n,\theta}(\zeta_1,\zeta_2)
	\,d^2\zeta_1d^2\zeta_2
	\le C\epsilon^8, \\
	&\sup_{n,\theta}\iint_{(D_\epsilon \times D_\epsilon^c) \cup (D_\epsilon^c \times D_\epsilon)}
	|w_g(\zeta_1)w_g(\zeta_2)|R_{n,\theta}(\zeta_1,\zeta_2)
	\,d^2\zeta_1d^2\zeta_2
	\le C\epsilon^4.
\end{align*}By first taking \(n\to\infty\) and then letting \(\epsilon\downarrow0\), both contributions vanish. Since \(|e^{ixS(\theta)}|=1\), this justifies replacing \(J_n\) by \(a_n\) inside \eqref{eq:integrated-fourth} in the sense of expectations and integrals. Therefore, we  obtain
\begin{equation}
\E\sum_{jk}\partial_{jk}^4 e^{ixS(\theta)}
=-12 \E\left[ e^{ixS(\theta)}\Bigl(
i x \cT_g\{a_n(\zeta^2,\zeta^2)\}
+ x^2(\cT_g\otimes\cT_g)a_n(\zeta_1^2,\zeta_2^2)
\Bigr) \right]+o(1).
\label{eq:fourth-replaced}
\end{equation}
Finally, the contour calculation in the next subsection establishes the deterministic bridge
\begin{equation}
	\cT_g\{a_n(\zeta^2,\zeta^2)\}=\mu_n^D(f_*),\qquad
	(\cT_g\otimes\cT_g)a_n(\zeta_1^2,\zeta_2^2)=V_n^D(f_*,f_*).
	\label{eq:deterministic-bridge}
\end{equation}
Substituting this into \eqref{eq:fourth-replaced}, it yields
\begin{align*}
	\E\sum_{jk}\partial_{jk}^4 e^{ixS(\theta)}
	&=-12 \E\left[ e^{ixS(\theta)} \Bigl( i x \mu_n^D(f_*) + x^2 V_n^D(f_*,f_*) \Bigr) \right] + o(1) \\
	&=-12 \{ix\mu_n^D(f_*) + x^2V_n^D(f_*,f_*)\} Z_n(x,\theta) + o(1).
\end{align*}
This proves the fourth-order expansion (iii). Together with the previously established bounds, this completes the proof of Lemma~\ref{lem:LSS-transfer}.

\subsection{Recovering the contour functional}

We prove the identities \eqref{eq:deterministic-bridge}. By definition, the functional applied to \(a_n(\zeta^2,\zeta^2)\) is
\[
\cT_g\{a_n(\zeta^2,\zeta^2)\}
= \frac1\pi\int_{\mathbb C\setminus\mathbb R}
\partial_\zeta\partial_{\bar\zeta}\widetilde g(\zeta)\,
a_n(\zeta^2,\zeta^2)\,d^2\zeta.
\]Let \(h_0(z) = a_n(z,z)\). Since \(h_0(\zeta^2)\) is analytic outside the spectral interval \([-\sqrt b, \sqrt b]\), the function \(h_0(\zeta^2)\) has no anti-holomorphic dependence. To lift the contours of \eqref{eq:contour-choice} to the \(\zeta\)-plane, set
\begin{equation*}
	\Omega_s=\{\zeta:\zeta^2\in R_s\},\qquad
	\mathcal K_s=\partial\Omega_s \quad\text{(counterclockwise)}.
\end{equation*}
Then \(\mathcal K_s\) is a piecewise smooth simple closed contour formed by 
{eight} hyperbolic arcs, since each of the four sides of the rectangle 
\(R_s\) lifts to two preimages under the mapping \(z=\zeta^2\). It encloses the 
interval \([-\sqrt b,\sqrt b]\), which is precisely the preimage of the branch cut 
\([0,b]\) on the \(z\)-plane. It crosses the real axis at \(\pm\sqrt{b+s}\), and 
crosses the imaginary axis at \(\pm i\sqrt s\). For \(s>0\),
\[
\operatorname{dist}(\mathcal K_s,[-\sqrt b,\sqrt b])
\ge \frac{s}{\max_{\zeta\in\mathcal K_s}|\zeta|+\sqrt b}
\ge \frac{s}{((b+s)^2+s^2)^{1/4}+\sqrt b}>0.
\]

Take $\mathcal K=\mathcal K_{\varepsilon_0}$. By the choice of $\chi_1$, the identity
$\widetilde g(\zeta)=f(\zeta^2)/2$ holds on a neighborhood of
$\overline{\Omega_{\varepsilon_0}}$, including its boundary.
Let $D=\C\setminus\overline{\Omega_{\varepsilon_0}}$. Since \(h_0(\zeta^2)\) is analytic on \(D\), we have \(\partial_{\bar\zeta}h_0(\zeta^2)=0\). Applying the complex Stokes formula to
\[
F(\zeta)=\bigl(\partial_\zeta\widetilde g(\zeta)\bigr)h_0(\zeta^2)
\]
on \(D\),  we obtain
\[
\int_D \partial_{\bar\zeta}\partial_\zeta\widetilde g(\zeta)\,h_0(\zeta^2)\,d^2\zeta
=
-\frac1{2i}\oint_{\mathcal K}
\bigl(\partial_\zeta\widetilde g(\zeta)\bigr)h_0(\zeta^2)\,d\zeta.
\]
Inside \(\mathcal K\),  it follows that \(\partial_{\bar\zeta}\partial_\zeta\widetilde g=0\), because  \(\widetilde g(\zeta)=\tfrac12 f(\zeta^2)\) is analytic. Hence, the integral over \(D\) equals the full integral over \(\mathbb{C}\), and
\[
\cT_g\{a_n(\zeta^2,\zeta^2)\}
= \frac1\pi\int_{\mathbb{C}}
\partial_{\bar\zeta}\partial_\zeta\widetilde g(\zeta)\,
h_0(\zeta^2)\,d^2\zeta
=
-\frac1{2\pi i}\oint_{\mathcal K}
\zeta f'(\zeta^2)h_0(\zeta^2)\,d\zeta.
\]
The map $\zeta\mapsto\zeta^2$ sends $\mathcal K_{\varepsilon_0}$ onto
$\cC_{\varepsilon_0}$ twice with positive orientation. Thus its image cycle
is exactly twice the chosen covariance contour. This multiplicity
cancels the factor $1/2$ in $\zeta\,d\zeta=dz/2$, giving
\[
-\frac1{2\pi i}\oint_{\mathcal K}
\zeta f'(\zeta^2)h_0(\zeta^2)\,d\zeta
=
-\frac1{2\pi i}\oint_{\mathcal C}
f'(z)h_0(z)\,dz
=
\mu_n^D(f_*).
\]
This proves the first identity in \eqref{eq:deterministic-bridge}. 

For two test functions $f,h$, let $g_f(x)=f_*(x^2)/2$ and
$g_h(x)=h_*(x^2)/2$, with their extensions constructed above.
Applying the same argument in each variable, we integrate along \(\mathcal K_{\varepsilon_0}\) in the first variable and \(\mathcal K_{2\varepsilon_0}\) in the second. By the choice of \(\chi_1\), both extensions are analytic throughout the respective enclosed domains. The two image contours under the map \(\zeta \mapsto \zeta^2\) are precisely \(\cC_1\) and \(\cC_2\) from \eqref{eq:contour-choice}. This yields the tensor identity
\[
(\cT_{g_f}\otimes\cT_{g_h})a_n(\zeta_1^2,\zeta_2^2)
=\frac1{\pi^2}\int_{\mathbb C}\int_{\mathbb C}
\partial_{\zeta_1}\partial_{\bar\zeta_1}\widetilde g_f(\zeta_1)\,
\partial_{\zeta_2}\partial_{\bar\zeta_2}\widetilde g_h(\zeta_2)\,
a_n(\zeta_1^2,\zeta_2^2)\,d^2\zeta_1d^2\zeta_2
=
V_n^D(f,h).
\]
This proves the second identity in \eqref{eq:deterministic-bridge}. 

\section{}
\label{sec:DE}
This section establishes {three essential results for the fourth-order calculation:} the support bound for \(F_n^0\), the deterministic bounds for \(A_j^0\) and \(B_k^0\), {and the uniform contour stability for \(d_n(z,w)\).} These bounds are derived using a Gaussian auxiliary model (Lemma~\ref{lem:support-stability}). {Subsequently, these results} are used to prove the mean-square convergence of the random coordinates to their deterministic limits (Proposition~\ref{prop:coordinate-DE}), uniformly on compact sets and along the interpolation.

\subsection{Deterministic support, coordinate bounds, and stability}
The {quantities \(F_n^0,g_{1n},g_{2n}\)} depend only on $c_n$, $\bSigma_n$, and
$\bT_{2n}$. We construct their spectral measures using a Gaussian
auxiliary model and then derive the coordinate and stability bounds.

\begin{lemma}
\label{lem:support-stability}
Under (A1)--(A3), set
$r_n=\sqrt{\|\bSigma_n\|\|\bT_{2n}\|}(1+\sqrt{c_n})$.
The distribution $F_n^0$ is supported in $[0,r_n^2]$.
For nonreal $\zeta$, we have
\[
 |A_j^0(\zeta)|\le\frac{{\left[\bT_{1n}^T\bT_{1n}\right]_{jj}}}{|\Im\zeta|},\qquad
 |B_k^0(\zeta)|\le\frac{[\bT_{2n}]_{kk}}{|\Im\zeta|}.
\]
For a bounded neighborhood \(U\) of the contours in \eqref{eq:contour-choice} and the closed region between them, there exists a constant \(\rho<1\), independent of \(n\), such that for all sufficiently large \(n\),
\begin{equation}
	\sup_{z,w\in\overline U}|d_n(z,w)|\le\rho .
	\label{eq:full-contour-stability}
\end{equation}
\end{lemma}

\begin{proof}
Fix \(n\). We first treat the degenerate case where one of the
population matrices vanishes. If \(\bSigma_n=0\), then the canonical equations \eqref{eq:fixed-point}
give \(\bQ_1\equiv0\), hence \(g_{1n}\equiv0\). Consequently, it follows that
\[
A_j^0(\zeta)=-\zeta^{-1}[\bQ_1(\zeta^2)]_{jj}=0,\qquad
B_k^0(\zeta)=-\zeta^{-1}[\bT_{2n}]_{kk},
\]
so that
\[
|A_j^0(\zeta)|\le{\left[\bT_{1n}^T\bT_{1n}\right]_{jj}}/|\Im\zeta|=0,\qquad
|B_k^0(\zeta)|\le[\bT_{2n}]_{kk}/|\Im\zeta|.
\]
Since \(\bS_n=0\), the distribution
\(F_n^0=\delta_0\) is supported in \([0,r_n^2]\). The case \(\bT_{2n}=0\) is symmetric. Thus the lemma holds in the degenerate
case.  Hence, we  assume that both \(\bSigma_n\) and \(\bT_{2n}\) are nonzero.

To handle the non-degenerate case,  write
\[
 \bSigma_n=\mathbf O_{1n}\bD_{1n}\mathbf O_{1n}^T,\qquad
 \bT_{2n}=\mathbf O_{2n}\bD_{2n}\mathbf O_{2n}^T,
\]
where the matrices $\mathbf O_{1n},\mathbf O_{2n}$ are orthogonal and
$\bD_{1n}=\diag(\lambda_1,\ldots,\lambda_p)$,
$\bD_{2n}=\diag(\tau_1,\ldots,\tau_n)$.
Repeat each diagonal block $m$ times to form
$\bSigma_1^{[m]}=\Id_m\otimes\bD_{1n}$ and
$\bT_2^{[m]}=\Id_m\otimes\bD_{2n}$, and set
\[
 \bA^{[m]}=(mn)^{-1/2}(\bSigma_1^{[m]})^{1/2}
              \bW^{[m]}(\bT_2^{[m]})^{1/2},
\]
where $\bW^{[m]}$ has $mp\times mn$ independent standard Gaussian entries.
Applying HLNV \cite[Theorem~1.1]{HachemLoubatonNajimVallet2013} to the replicated model, its hypotheses are satisfied for fixed  $n$, since the aspect ratio is $c_n$ and the normalized traces remain positive independent of $m$. Because the factor 
$m$ cancels in these traces, the canonical transforms in the theorem coincide exactly with  \(g_{1n}(z)\) and
\(g_{2n}(z)\). Indeed, the normalized traces satisfy
\[
\frac{1}{mp}\operatorname{tr}(\bSigma_1^{[m]})
=\frac{1}{p}\operatorname{tr}(\bSigma_n),\qquad
\frac{1}{mn}\operatorname{tr}(\bT_2^{[m]})
=\frac{1}{n}\operatorname{tr}(\bT_{2n}),
\]
so the factor \(m\) cancels in each normalized trace. Hence the
canonical equations for the replicated model coincide with the fixed-point
system \eqref{eq:fixed-point} for \(g_{1n}(z),g_{2n}(z)\). By the existence and uniqueness of the solution 
to these canonical equations along with the analytic branch condition (see 
\cite[(1.3)--(1.4)]{HachemLoubatonNajimVallet2013}), the transforms \(g_{1n}, g_{2n}\) at this 
fixed \(n\) are uniquely determined. Therefore, the deterministic coordinates 
\(A_j^0\) and \(B_k^0\) are well defined.

We now establish the support bound for \(F_n^0\). By \cite[Theorem 3.1]{YinBaiKrishnaiah1988}, it yields
\[
 \limsup_m\|\bA^{[m]}\|
 \le \limsup_m\sqrt{\|\bSigma_n\|\|\bT_{2n}\|}
       \frac{\|\bW^{[m]}\|}{\sqrt{mn}}\le{r_n},
 \quad\text{almost surely}.
\]
For each \(j\), let 
\(\mu_j^{(m)}\) be the probability measure that assigns mass \(|w_l(j)|^2\) to 
each eigenvalue \(\alpha_l\) of \(\bA^{[m]}(\bA^{[m]})^T\), where \(\bw_l=(w_l(j))\) 
is the corresponding unit eigenvector. Equivalently, its Stieltjes transform is
\[
\int\frac{d\mu_j^{(m)}(x)}{x-z}
=\bigl[(\bA^{[m]}(\bA^{[m]})^T-z\Id)^{-1}\bigr]_{jj},
\qquad z\in\mathbb C\setminus\mathbb R.
\]
For any \(\epsilon > 0\), on the event \(\{\|\bA^{[m]}\|\le r_n+\epsilon\}\), the spectrum of
\(\bA^{[m]}(\bA^{[m]})^T\) lies in \([0,(r_n+\epsilon)^2]\), so 
\(\mu_j^{(m)}\bigl((r_n+\epsilon)^2,\infty\bigr)=0.\) On the complementary event, the tail mass is bounded by \(1\). Hence, it follows that
\[
\mu_j^{(m)}\bigl((r_n+\epsilon)^2,\infty\bigr)
\le \mathbf 1_{\{\|\bA^{[m]}\|>r_n+\epsilon\}}.
\]
Using the boundedness of the indicator and dominated convergence theorem, we obtain
\[
\limsup_{m\to\infty} \E\mu_j^{(m)}\bigl((r_n+\epsilon)^2,\infty\bigr) = 0
\]
for any \(\epsilon>0\). Since the sequence of expected measures \(\E\mu_j^{(m)}\) is tight, this implies that any weak limit is supported on \([0,r_n^2]\). The same argument applies to the coordinate measures of \((\bA^{[m]})^T\bA^{[m]}\). Consequently, the limiting distribution \(F_n^0\) is supported in \([0, r_n^2]\).

{We identify these limits with the canonical transforms.} Let \(\zeta\) range over a fixed compact subset
\(K_\zeta\subset\mathbb C\setminus\mathbb R\) with
\(\operatorname{dist}(K_\zeta,\mathbb R)>0\), and set \(z=\zeta^2\).
Then \(z\) lies in a compact subset of
\(\mathbb C\setminus\mathbb R^+\). Let \(\lambda_j\) and \(\tau_k\) denote the eigenvalues of
\(\bSigma_n\) and \(\bT_{2n}\), respectively. Applying Theorem~1.1 of
\cite{HachemLoubatonNajimVallet2013} to the replicated model with
deterministic unit coordinate vectors, we get, as \(m\to\infty\),
\[
\E\left[(\bA^{[m]}(\bA^{[m]})^T-z\Id)^{-1}\right]_{jj}
\longrightarrow
-\Bigl[z(1+\lambda_j g_{2n}(z))\Bigr]^{-1},
\]
The corresponding limit for the transposed Gram matrix follows analogously
\[
\E\left[((\bA^{[m]})^T\bA^{[m]}-z\Id)^{-1}\right]_{kk}
\longrightarrow
-\Bigl[z(1+\tau_k g_{1n}(z))\Bigr]^{-1}.
\] 
The left-hand side of the first limit is the Stieltjes transform of the
probability measure \(\E\mu_j^{(m)}\). By the uniqueness of the
Stieltjes transform, this limit identifies a probability measure
\(\mu_j\), supported in \([0,r_n^2]\), whose
Stieltjes transform is
\[
M_j(z)=-\Bigl[z(1+\lambda_j g_{2n}(z))\Bigr]^{-1}.
\] Analogously, the second limit identifies a probability measure
\(\widetilde\mu_k\) supported in \([0,r_n^2]\) with Stieltjes transform
\[
\widetilde M_k(z)=-\Bigl[z(1+\tau_k g_{1n}(z))\Bigr]^{-1}.
\]
We now symmetrize \(\mu_j\) and \(\widetilde\mu_k\) to obtain measures
on \([-r_n,r_n]\).

For each \(j\), define the symmetrization \(\nu_j\) of \(\mu_j\) on
\([-r_n,r_n]\) by
\begin{equation*}
	\int f(x)\,d\nu_j(x)
	=\frac12\int \bigl[f(\sqrt{y})+f(-\sqrt{y})\bigr]\,d\mu_j(y)
\end{equation*}
for every bounded Borel function \(f\). The symmetrization
\(\widetilde\nu_k\) of \(\widetilde\mu_k\) is defined analogously.  Let
\(m_j\) and \(\widetilde m_k\) denote the Stieltjes transforms of
\(\nu_j\) and \(\widetilde\nu_k\), then direct computation gives
\begin{align}\label{mjkim}
	\begin{split}
		m_j(\zeta)=&\int\frac{1}{x-\zeta}d\nu_j(x)=\zeta\int\frac{d\mu_j(y)}{y-\zeta^2}=
		\,\zeta\,M_j(\zeta^2)
		=-\frac{1}{\zeta(1+\lambda_j g_{2n}(\zeta^2))}
		=-\frac{1}{\zeta+\lambda_j q_2(\zeta)},\\
		\widetilde m_k(\zeta)
		=&\int\frac{1}{x-\zeta}d\widetilde\nu_k(x)=\zeta\int\frac{d\widetilde\mu_k(y)}{y-\zeta^2}=\,\zeta\,\widetilde M_k(\zeta^2)
		=-\frac{1}{\zeta(1+\tau_k g_{1n}(\zeta^2))}
		=-\frac{1}{\zeta+\tau_k q_1(\zeta)},
\end{split}\end{align}
where
\[
q_1(\zeta)=\zeta g_{1n}(\zeta^2),\qquad
q_2(\zeta)=\zeta g_{2n}(\zeta^2).
\]
Define the deterministic linearized blocks
\[
\bM_1^0(\zeta)=-\zeta^{-1}\bigl(\Id+g_{2n}(\zeta^2)\bSigma_n\bigr)^{-1},
\qquad
\bM_2^0(\zeta)=-\zeta^{-1}\bigl(\Id+g_{1n}(\zeta^2)\bT_{2n}\bigr)^{-1}.
\]  Then, we have
\begin{align}\label{m1ex}
		\bM_1^0(\zeta)
		=\mathbf O_{1n}\operatorname{diag}\bigl(m_1(\zeta),\dots,m_p(\zeta)\bigr)\mathbf O_{1n}^T,\\
		\bM_2^0(\zeta)
		=\mathbf O_{2n}\operatorname{diag}\bigl(\widetilde m_1(\zeta),\dots,\widetilde m_n(\zeta)\bigr)\mathbf O_{2n}^T.
\end{align}
Consequently, the coordinate functions can be explicitly expressed as
\begin{align*}
A_j^0(\zeta)={[\bT_{1n}^T\bM_1^0(\zeta)\bT_{1n}]_{jj}}
={\sum_l|(\mathbf O_{1n}^T\bT_{1n})_{lj}|^2m_l(\zeta)},\quad B_k^0(\zeta)=[\bT_{2n}\bM_2^0(\zeta)]_{kk}=\sum_l\tau_l|(\mathbf O_{2n})_{kl}|^2\widetilde m_l(\zeta).
\end{align*}

Since each \(m_l(\zeta) = \int \frac{d\nu_l(x)}{x-\zeta}\), we have
\[
A_j^0(\zeta)
=\int \frac{1}{x-\zeta} \, d\left({\sum_{l=1}^p |(\mathbf O_{1n}^T\bT_{1n})_{lj}|^2\,\nu_l} \right)(x).
\]
Thus \(A_j^0(\zeta)\) is the Stieltjes transform of the positive measure
\[
\mu_{1,j} = {\sum_{l=1}^p |(\mathbf O_{1n}^T\bT_{1n})_{lj}|^2\,\nu_l}.
\]
Since each \(\nu_l\) is a probability measure, its total mass is
\[
\mu_{1,j}(\mathbb R)
={\sum_{l=1}^p |(\mathbf O_{1n}^T\bT_{1n})_{lj}|^2}
={[\bT_{1n}^T\mathbf O_{1n}\mathbf O_{1n}^T\bT_{1n}]_{jj}}
={\left[\bT_{1n}^T\bT_{1n}\right]_{jj}}.
\]
For any positive measure \(\rho\), its Stieltjes transform satisfies
\[
\left|\int\frac{d\rho(x)}{x-\zeta}\right|
\le\frac{\rho(\mathbb R)}{|\Im\zeta|}.
\]
Applying the Stieltjes transform estimate to \(\rho=\mu_{1,j}\) gives
\[
|A_j^0(\zeta)|
\le\frac{{\left[\bT_{1n}^T\bT_{1n}\right]_{jj}}}{|\Im\zeta|}.
\]
The same argument, {applied to \(\bT_{2n}^{1/2}\),} yields
$
|B_k^0(\zeta)|
\le |\Im\zeta|^{-1}{[\bT_{2n}]_{kk}}.$

To prove the contour stability, we define the compact set \(K=\{\zeta\in\mathbb C:\zeta^2\in\overline U\}\), which is disjoint from \([-\sqrt b,\sqrt b]\) and includes the relevant real points above the right contour crossings under the square map. We now establish uniform bounds on \(K\). Set
\[
d=\operatorname{dist}(K,[-\sqrt b,\sqrt b])>0,
\qquad
Z_K=\sup_K|\zeta|<+\infty.
\]
Since \(\limsup r_n^2=L<b\), all the preceding
measures are supported in \([-\sqrt b,\sqrt b]\) for large \(n\). Consequently, for every \(\zeta\in K\) and every \(x\in[-\sqrt b,\sqrt b]\),
we have \(|x-\zeta|\ge d\). Since \(\nu_i\) and \(\widetilde\nu_k\) are
probability measures, it follows that
\[
|m_i(\zeta)|
=\left|\int\frac{d\nu_i(x)}{x-\zeta}\right|
\le \frac{\nu_i(\mathbb R)}{d}
=\frac{1}{d},
\]
and similarly
\[
|\widetilde m_k(\zeta)|\le\frac{1}{d}.
\]
From \eqref{eq:fixed-point} with \(z=\zeta^2\), it follows that
\begin{align*}
	\zeta^2 g_{1n}(\zeta^2)
	=-\frac{\zeta}{n}\sum_j\frac{\lambda_j}{\zeta+\lambda_j q_2(\zeta)}=\frac{\zeta}{n}\sum_j \lambda_j m_j(\zeta)\\
	\zeta^2 g_{2n}(\zeta^2)
	=-\frac{\zeta}{n}\sum_k\frac{\tau_k}{\zeta+\tau_k q_1(\zeta)}=\frac{\zeta}{n}\sum_k \tau_k \widetilde m_k(\zeta)
\end{align*}
On the other hand, the left-hand side is
\(\zeta q_1(\zeta)\) and \(\zeta q_2(\zeta)\).
Dividing by \(\zeta\), it yields the linearized canonical equations
\begin{equation}\label{eq:linearized-canonical}
	q_1(\zeta)=\frac1n\sum_j \lambda_j m_j(\zeta),\qquad
	q_2(\zeta)=\frac1n\sum_k \tau_k \widetilde m_k(\zeta).
\end{equation}
This implies
\[
|q_1(\zeta)|
\le\frac1n\sum_j\lambda_j|{m_j}(\zeta)|
\le\frac{\tr(\bSigma_n)}{nd},
\qquad
|q_2(\zeta)|
\le\frac1n\sum_k\tau_k|\widetilde m_k(\zeta)|
\le\frac{\tr(\bT_{2n})}{nd}.
\]

Next, we record the matrix bounds. Rewrite
\begin{align}\label{q1rep}
	\bQ_1(\zeta^2)
	={-\zeta\,\bT_{1n}^T\bM_1^0(\zeta)\bT_{1n}}.
\end{align}
By \eqref{m1ex} and the
orthogonality of \(\mathbf O_{1n}\), we have
\[
\|\bM_1^0(\zeta)\|
=\max_{1\le i\le p}|m_i(\zeta)|
\le d^{-1},\qquad \zeta\in K.
\]
Then, one gets
\[
\|\bQ_1(\zeta^2)\|
\le |\zeta|\,\|\bSigma_n\|\,\|\bM_1^0(\zeta)\|
\le Z_K\,\|\bSigma_n\|\,d^{-1}.
\]
The same argument, with \(\bT_{2n}\) in place of \(\bSigma_n\), yields $\|\bQ_2(\zeta^2)\|\le Z_K\,\|\bT_{2n}\|\,d^{-1}$. 

With these uniform bounds on \(K\), we are ready to prove the stability
margin. Define \begin{align*}
	a_1(\zeta)=\frac1n\sum_j\lambda_j^2|m_j(\zeta)|^2,\qquad
	a_2(\zeta)=\frac1n\sum_k\tau_k^2|\widetilde m_k(\zeta)|^2.
\end{align*}Recall that
\[
d_n(z,\bar z)
=\frac{1}{n^2|z|^2}
\tr\{\bQ_1(z)\bQ_1(\bar z)\}\,
\tr\{\bQ_2(z)\bQ_2(\bar z)\}.
\]
Using \eqref{m1ex}, \eqref{q1rep}, and cyclicity of the trace with
\(\bT_{1n}\bT_{1n}^T=\bSigma_n\), we obtain
\[
\tr\{\bQ_1(\zeta^2)\bQ_1(\bar\zeta^2)\}
=|\zeta|^2\sum_{j=1}^p\lambda_j^2|m_j(\zeta)|^2
=|\zeta|^2 n\,a_1(\zeta).
\]
Similarly,
\[
\tr\{\bQ_2(\zeta^2)\bQ_2(\bar\zeta^2)\}
=|\zeta|^2\sum_{k=1}^n\tau_k^2|\widetilde m_k(\zeta)|^2
=|\zeta|^2 n\,a_2(\zeta).
\]
Substituting these into the definition of \(d_n\), it yields
\[
 d_n(\zeta^2,\overline{\zeta^2})
=\frac{1}{n^2|\zeta|^4}
\bigl(|\zeta|^2 n\,a_1(\zeta)\bigr)
\bigl(|\zeta|^2 n\,a_2(\zeta)\bigr)
=a_1(\zeta)a_2(\zeta).
\]
It remains to bound \(a_1(\zeta)a_2(\zeta)\). To this end, we take imaginary parts
of the linearized canonical equations.

Taking imaginary parts of \eqref{mjkim}, one has
\begin{align*}
	\Im m_j(\zeta)=\frac{\Im(\zeta+\lambda_j q_2(\zeta))}{|\zeta+\lambda_j q_2(\zeta)|^2}
	=\Big(\Im\zeta+\lambda_j\,\Im q_2(\zeta)\Big)|m_j(\zeta)|^2,	\\
	\Im \widetilde m_k(\zeta)
	=\frac{\Im(\zeta+\tau_k q_1(\zeta))}{|\zeta+\tau_k q_1(\zeta)|^2}
	=\Big(\Im\zeta+\tau_k\,\Im q_1(\zeta)\Big)|\widetilde m_k(\zeta)|^2.
\end{align*}
Then, it follows that from \eqref{eq:linearized-canonical}
\begin{align*} 
	\Im q_1(\zeta)=\frac1n\sum_j \lambda_j\Im m_j(\zeta)=\Im\zeta\cdot s_1(\zeta)+\Im q_2(\zeta)\cdot a_1(\zeta),\\
	\Im	q_2(\zeta)=\frac1n\sum_k \tau_k \Im\widetilde m_k(\zeta)=\Im\zeta\cdot s_2(\zeta)+\Im q_1(\zeta)\cdot a_2(\zeta),
\end{align*}
where 
\[
s_1(\zeta)=\frac1n\sum_j\lambda_j|m_j(\zeta)|^2,\quad
s_2(\zeta)=\frac1n\sum_k\tau_k|\widetilde m_k(\zeta)|^2.
\]
For \(\Im\zeta>0\) and nonzero population masses,
combining the two identities gives
\[
a_1(\zeta)a_2(\zeta)
=\left(1-\frac{\Im\zeta\cdot s_1(\zeta)}{\Im q_1(\zeta)}\right)
\left(1-\frac{\Im\zeta\cdot s_2(\zeta)}{\Im q_2(\zeta)}\right).
\]
Here both factors on the right belong to \([0,1)\).
In view of this expression, we need lower bounds on \(s_1(\zeta),s_2(\zeta)\) and
upper bounds on \(\Im q_1(\zeta),\Im q_2(\zeta)\).

Choose a fixed $D_K>0$ greater than
\[
Z_K+\sup_n\max\left\{
\|\bSigma_n\|\frac{\tr\bT_{2n}}{nd},\ 
\|\bT_{2n}\|\frac{\tr\bSigma_n}{nd}
\right\}.
\]
Then, we have
\begin{align*}
	|m_j(\zeta)|\ge\frac1{|\zeta|+\lambda_j|q_2(\zeta)| }\ge \frac1{Z_K+\|\bSigma_n\|\frac{\tr(\bT_{2n})}{nd} }>\frac1{D_K} ,\\
	|\widetilde m_k(\zeta)| \ge \frac1{|\zeta|+\tau_k|q_1(\zeta)|}\ge\frac1{Z_K+\|\bT_{2n}\|\frac{\tr(\bSigma_n)}{nd}}>\frac1{D_K}.
\end{align*}
This yields
\[
s_1(\zeta)
>  \frac{\tr\bSigma_n}{nD_K^2},\qquad\qquad
s_2(\zeta)
>  \frac{\tr\bT_{2n}}{nD_K^2}.
\]
From \eqref{eq:linearized-canonical}, we calculate
\begin{align*}
	\Im q_1(\zeta)
	=&\frac1n\sum_{j=1}^p\lambda_j\,\Im m_j(\zeta)=\frac1n\sum_{j=1}^p\lambda_j\int\frac{\Im\zeta}{|x-\zeta|^2}\,d\nu_j(x)\le\Im\zeta \frac{\operatorname{tr}\bSigma_n}{nd^2},\\
	\Im q_2(\zeta)
	=&\frac1n\sum_{k=1}^n\tau_k\,\Im\widetilde m_k(\zeta)=\frac1n\sum_{k=1}^n\tau_k\int\frac{\Im\zeta}{|y-\zeta|^2}\,d\widetilde\nu_k(y)\le \Im\zeta\frac{\operatorname{tr}\bT_{2n}}{nd^2}.
\end{align*}
Together with these bounds, it follows that 
\[
a_1(\zeta)a_2(\zeta)\le 
\left(1-\frac{d^2}{D_K^2}\right)^2.
\]
Set
\[
\epsilon_K=\min\left\{\frac12,\frac{d^2}{2D_K^2}\right\}>0.
\]
By this definition,
\begin{equation*}
	a_1(\zeta)a_2(\zeta)\le(1-\epsilon_K)^2<1.
\end{equation*}
The masses $M_j$ have cancelled, so the margin is uniform even when
one of them tends to zero. If a mass is zero, $a_1a_2=0$ directly.
The same bound holds in the lower half-plane by conjugation.
{At real points of \(K\), apply the same estimate on a larger
compact neighborhood disjoint from \([-\sqrt b,\sqrt b]\) and take
\(\Im\zeta\downarrow0\). The spectral representations give continuity at
those points, with the same positive margin from the larger set.}

{The identity \(d_n(\zeta^2,\overline{\zeta^2})=a_1a_2\)
now bounds \(d_n(z,\bar z)\) for all \(z\in\overline U\).}
By Cauchy--Schwarz inequality, we deduce that
\[
|d_n(z,w)|\le\{d_n(z,\bar z)\,d_n(w,\bar w)\}^{1/2}\le\rho<1.
\]
This proves the contour stability, including both real-axis crossings.
\end{proof}

\subsection{Convergence of the random coordinates}
\begin{proposition}
	\label{prop:coordinate-DE}
	Under (A1)--(A3), we have
	\begin{equation}	\label{eq:Hachem-coordinate-DE}
		\frac1p\sum_j\E|A_j(\zeta)-A_j^0(\zeta)|^2 \longrightarrow 0,\qquad
		\frac1n\sum_k\E|B_k(\zeta)-B_k^0(\zeta)|^2 \longrightarrow 0,
	\end{equation}
	uniformly on fixed compact subsets of \(\mathbb{C}\setminus\mathbb{R}\)
	and along the interpolation \(0\le\theta\le\pi/2\). 
\end{proposition}
\begin{proof}
The proof proceeds in two steps. We first establish the estimate for the Gaussian case by invoking the HLNV resolvent theorem, and subsequently extend the result to general entries satisfying (A1) via the standard entry replacement argument. Since we aim to prove uniform convergence, it is enough to fix an arbitrary compact set \(K_\zeta \subset \mathbb{C} \setminus \mathbb{R}\) with \(\operatorname{dist}(K_\zeta, \mathbb{R}) > 0\). Let \(K_z = \{\zeta^2 : \zeta \in K_\zeta\}\), which is a compact subset of \(\mathbb{C} \setminus [0, \infty)\). 

We first consider the case where \(\bW_n\) is a standard Gaussian array. To invoke the HLNV resolvent theorem, we express the random coordinates \(A_j(\zeta)\) and \(B_k(\zeta)\) as anisotropic resolvent quadratic forms.  {Write}
\[
{\bT_{1n}=\mathbf O_{1n}\bD_{1n}^{1/2}\mathbf R_{1n}^T,\qquad \mathbf R_{1n}^T\mathbf R_{1n}=\Id_p,}
\]
{and set}
\[
\widetilde{\bW}_n={\mathbf R_{1n}^T}\bW_n\mathbf O_{2n}\stackrel{d}=\bW_n,
\]
so that \(\widetilde{\bW}_n\) is again a standard Gaussian array. Then we have
\[
\bA=n^{-1/2}\bT_{1n}\bW_n\bT_{2n}^{1/2}
=\mathbf O_{1n}\Bigl(n^{-1/2}\bD_{1n}^{1/2}\widetilde{\bW}_n\bD_{2n}^{1/2}\Bigr)\mathbf O_{2n}^T=\mathbf O_{1n}\widetilde{\bA}\mathbf O_{2n}^T.
\]
Let \(\bP_{11}(\zeta)\) and \(\bP_{22}(\zeta)\) be the \(p\times p\) and \(n\times n\) diagonal blocks of \((\boldsymbol\Xi-\zeta\Id)^{-1}\). By the block inversion formula, it follows that
\begin{equation*}
	\bP_{11}(\zeta)= \zeta \big(\bA\bA^T-\zeta^2 \Id_p\big)^{-1},\qquad
	\bP_{22}(\zeta)=\zeta \big(\bA^T\bA-\zeta^2 \Id_n\big)^{-1}.
\end{equation*} 
Substituting this into \eqref{expressab} and absorbing the orthogonal matrices into
\[
\ba_j={\mathbf O_{1n}^T\bT_{1n}\be_j^{(p)}},\qquad
\bb_k=\bD_{2n}^{1/2}\mathbf O_{2n}^T\be_k^{(n)},
\]
we obtain the anisotropic resolvent quadratic forms
\begin{align}\label{bkex}
A_j(\zeta)=\zeta\,\ba_j^T( \widetilde{\bA} \widetilde{\bA}^T-\zeta^2\Id_p)^{-1}\ba_j,\qquad
B_k(\zeta)=\zeta\,\bb_k^T( \widetilde{\bA}^T \widetilde{\bA}-\zeta^2\Id_n)^{-1}\bb_k.
\end{align}

The anisotropic resolvent theorem of HLNV
\cite[Theorem~1.1]{HachemLoubatonNajimVallet2013} applies under the
nondegeneracy condition
\begin{align}\label{decondition}
	\inf_n \frac1p\operatorname{tr}(\bSigma_{n})>0,\qquad
	\inf_n \frac1n\operatorname{tr}(\bT_{2n})>0.
\end{align}
Under this condition, applying the theorem to the anisotropic quadratic forms associated with \(\widetilde{\bA}\widetilde{\bA}^T\) and its transpose \(\widetilde{\bA}^T\widetilde{\bA}\), we obtain, for \(z \in K_z\),
\begin{align*}
	&\E\left|\ba_j^T\Big\{( \widetilde{\bA} \widetilde{\bA}^T-z\Id)^{-1}+z^{-1}(\Id_p+g_{2n}(z)\bD_{1n})^{-1}\Big\}\ba_j\right|^{2}\le\frac {C_K}n,\\
	&\E\left|\bb_k^T\Big\{( \widetilde{\bA}^T\widetilde{\bA} -z\Id)^{-1}+z^{-1}(\Id_n+g_{1n}(z)\bD_{2n})^{-1}\Big\}\bb_k\right|^{2}\le\frac{C_K}n,
\end{align*}
where the constant \(C_K\) depends only on the compact set \(K_z\). Substituting \(z = \zeta^2\) with \(\zeta \in K_\zeta\),  these bounds translate to
\[
\E|A_j(\zeta) - A_j^0(\zeta)|^2 \le \frac{C_K'}{n}, \qquad
\E|B_k(\zeta) - B_k^0(\zeta)|^2 \le \frac{C_K'}{n},
\] Averaging over \(j\) and \(k\), we obtain
\begin{equation*}
	\frac1p\sum_j\E|A_j(\zeta)-A_j^0(\zeta)|^2=O(n^{-1}),\qquad
	\frac1n\sum_k\E|B_k(\zeta)-B_k^0(\zeta)|^2=O(n^{-1}),
\end{equation*}
uniformly for \(\zeta \in K_\zeta\).

By (A2)--(A3), both normalized population traces converge. If both limits are strictly positive, condition \eqref{decondition} is satisfied for all sufficiently large \(n\). Consequently, in this non-degenerate case, the estimate \eqref{eq:Hachem-coordinate-DE} holds for the Gaussian array. For the remaining case, at least one limiting trace is zero. Without loss of generality, assume that \begin{align}\label{conditionn}
	p^{-1}\tr(\bSigma_n) \to 0.
\end{align}
It follows that from \eqref{ajbound}
\[
 \frac1p\sum_j\E|A_j(\zeta)|^2
 \le \frac{\|\bSigma_{n}\|}{|\Im\zeta|^2}\cdot\frac{1}{p}\tr \bSigma_{n}=o(1).
\]
Using Lemma \ref{lem:support-stability} and \eqref{conditionn}, we obtain
\[
\frac1p\sum_{j=1}^p|A_j^0(\zeta)|^2
\le \frac{1}{p|\Im\zeta|^2}{\sum_{j=1}^p\left[\bT_{1n}^T\bT_{1n}\right]_{jj}^2}\le \frac{\|\bSigma_n\|}{|\Im\zeta|^2}\cdot\frac{\operatorname{tr}(\bSigma_n)}{p}=o(1).
\]
Combining with the above bounds, it yields 
\begin{align*}
\frac1p\sum_j\E|A_j(\zeta)-A_j^0(\zeta)|^2=o(1).
\end{align*}

For the second block, we extract the leading diagonal term by rewriting both \(B_k^0(\zeta)\) and \(B_k(\zeta)\). Using \eqref{bkex} and
 $$\bA^{-1}-\bB^{-1}=\bA^{-1}(\bB-\bA)\bB^{-1},$$ one gets
\begin{align}
	B_k(\zeta)+\zeta^{-1}[\bT_{2n}]_{kk}
	=&\,\zeta^{-1}\bb_k^T\Big(\widetilde{\bA}^T\widetilde{\bA}-\zeta^2\Id\Big)^{-1}\widetilde{\bA}^T\widetilde{\bA}\bb_k,\label{breplace}\\
	B_k^0(\zeta)+\zeta^{-1}[\bT_{2n}]_{kk}
	=&\,g_{1n}(\zeta^2)\zeta^{-1}\Big[\bT_{2n}(\Id+g_{1n}(\zeta^2)\bT_{2n})^{-1}\bT_{2n}\Big]_{kk}.\label{b0replace}
\end{align}
By the fixed-point equation \eqref{eq:fixed-point}, it gives
\[
|g_{1n}(z)| = \frac{1}{n|z|} \left| \operatorname{tr}\left[\bSigma_n(\Id+g_{2n}(z)\bSigma_n)^{-1}\right] \right|.
\]
Since \(z \in K_z\) stays at a positive distance from the nonnegative real axis,  the matrix \((\Id+g_{2n}(z)\bSigma_n)^{-1}\) is well-conditioned, and its spectral norm is uniformly bounded by some constant \(C>0\). Applying \eqref{conditionn} and \(|\tr(\bA\bSigma_n)| \le \|\bA\| \tr(\bSigma_n)\), we obtain
\[
|g_{1n}(z)| \le \frac{C}{n} \operatorname{tr}(\bSigma_n)=o(1).
\]
Then it is apparent from \eqref{b0replace}
\begin{align}\label{bkapp}
	B_k^0(\zeta)+\zeta^{-1}[\bT_{2n}]_{kk}=o(1)
\end{align}

For \(z \in K_z\),  \(\|(\widetilde{\bA}^T\widetilde{\bA}-z\Id)^{-1}\|\) is bounded. Using \(\bb_k^T\bb_k = [\bT_{2n}]_{kk} \le \|\bT_{2n}\|\) and  Cauchy--Schwarz inequality, one finds
\[
\left|\bb_k^T(\widetilde{\bA}^T\widetilde{\bA}-z\Id)^{-1}\widetilde{\bA}^T\widetilde{\bA}\bb_k\right|^2
\le \left\|(\widetilde{\bA}^T\widetilde{\bA}-z\Id)^{-2}\right\|\cdot\bb_k^T\bb_k\cdot\bb_k^T(\widetilde{\bA}^T\widetilde{\bA})^2\bb_k\le C\,\bb_k^T(\widetilde{\bA}^T\widetilde{\bA})^2\bb_k.
\]
Together with \eqref{breplace}, it follows that
\begin{align*}
	\frac1n\sum_k\E\Big|B_k(\zeta)+\zeta^{-1}[\bT_{2n}]_{kk}\Big|^2
	&\le\frac{C'}{n}
	\sum_k\E\Big(\bb_k^T(\widetilde{\bA}^T\widetilde{\bA})^2\bb_k\Big)=\frac{C'}{n}\E\tr\Big((\widetilde{\bA}^T\widetilde{\bA})^2\bD_{2n}\Big)\le \frac{C'\|\bT_{2n}\|}{n}\E\tr\Big((\widetilde{\bA}^T\widetilde{\bA})^2\Big).
\end{align*}
A direct computation yields
\[
\frac1n\E\operatorname{tr}\!\left[(\widetilde{\bA}^T\widetilde{\bA})^2\right]
=\frac{1}{n^3}\bigg\{
(\operatorname{tr}\bT_{2n})^2\operatorname{tr}\bSigma_{n}^2
+{\operatorname{tr}\bT_{2n}^2(\operatorname{tr}\bSigma_{n})^2}
+{\operatorname{tr}\bT_{2n}^2\operatorname{tr}\bSigma_{n}^2}
\bigg\}=o(1).
\]
where the last equality is from
\begin{align*}
	\frac1p\tr \bSigma_{n}^2\le \|\bSigma_{n}\|\cdot\frac1p\tr \bSigma_{n}\to 0.
\end{align*}
Consequently, we have
\begin{align}\label{bko}
\frac1n\sum_k\E\left|B_k(\zeta)+\zeta^{-1}[\bT_{2n}]_{kk}\right|^2=o(1).	
\end{align}
Combining  with \eqref{bkapp} and \eqref{bko}, we conclude that
\[
\frac1n\sum_k\E|B_k(\zeta)-B_k^0(\zeta)|^2=o(1).
\]
Thus \eqref{eq:Hachem-coordinate-DE} holds for the Gaussian case  in the degenerate case. The argument for the case \(n^{-1}\tr \bT_{2n}\to0\) is symmetric. This completes the proof for all Gaussian arrays. 

We now extend the coordinate estimates \eqref{eq:Hachem-coordinate-DE} to general arrays satisfying (A1).  Consider the nonnegative bounded function
$$F(\bW_n)=\frac1p\sum_{\ell}|A_{\ell}(\zeta)-A_{\ell}^0(\zeta)|^2.$$
Differentiating $F$ three times and applying the Leibniz rule, the derivative of each product expands as 
\begin{align*}
\partial^3_{jk}F(\bW_n)=&\frac1p\sum_{\ell}\partial^3_{jk}A_{\ell}(\zeta)\left(A_{\ell}(\bar\zeta)-A_{\ell}^0(\bar\zeta)\right)+\frac3p\sum_{\ell}\partial^2_{jk}A_{\ell}(\zeta)\partial_{jk}A_{\ell}(\bar\zeta)\\
&+\frac3p\sum_{\ell}\partial_{jk}A_{\ell}(\zeta)\partial^2_{jk}A_{\ell}(\bar\zeta)+\frac1p\sum_{\ell}\left(A_{\ell}(\zeta)-A_{\ell}^0(\zeta)\right)\partial^3_{jk}A_{\ell}(\bar\zeta).
\end{align*}
By \eqref{expressab} and Lemma \ref{lem:support-stability}, we have for $\zeta\in K_{\zeta}$, $|A_{\ell}(\zeta)|$ and $|A_{\ell}^0(\zeta)|$ are bounded.  Using the trace inequality $\sum_{\ell}|a_{{\ell}{\ell}}|\le\|\bA\|_*,$ which holds for any square matrix $\bA=(a_{jk})$, we obtain
\begin{align*}
	\left|\partial^3_{jk}F(\bW_n)\right|\le&\frac Cp\sum_{\ell}\left| \partial^3_{jk}A_{\ell}(\zeta)\right| +\frac3p\sum_{\ell}\left| \partial^2_{jk}A_{\ell}(\zeta)\right|\cdot\left| \partial_{jk}A_{\ell}(\bar\zeta)\right|\notag\\
	&+\frac3p\sum_{\ell}\left| \partial_{jk}A_{\ell}(\zeta)\right|\cdot\left| \partial^2_{jk}A_{\ell}(\bar\zeta)\right|+\frac Cp\sum_{\ell}\left| \partial^3_{jk}A_{\ell}(\bar\zeta)\right|\notag\\
	\le&\frac Cp	\left\|\bU^T\partial_{jk}^3(\boldsymbol\Xi-\zeta\Id)^{-1}\bU\right\|_* +\frac3p	\left\|\bU^T\partial_{jk}^2(\boldsymbol\Xi-\zeta\Id)^{-1}\bU\right\|_*\cdot	\left\|\bU^T\partial_{jk}(\boldsymbol\Xi-\bar\zeta\Id)^{-1}\bU\right\|\notag\\
	&+\frac3p	\left\|\bU^T\partial_{jk}(\boldsymbol\Xi-\zeta\Id)^{-1}\bU\right\|_*\cdot	\left\|\bU^T\partial_{jk}^2(\boldsymbol\Xi-\bar\zeta\Id)^{-1}\bU\right\|+\frac Cp	\left\|\bU^T\partial_{jk}^3(\boldsymbol\Xi-\bar\zeta\Id)^{-1}\bU\right\|_*\notag\\
	\le&\frac Cp	\left\|\partial_{jk}^3(\boldsymbol\Xi-\zeta\Id)^{-1}\right\|_* +\frac3p	\left\|\partial_{jk}^2(\boldsymbol\Xi-\zeta\Id)^{-1}\right\|_*\cdot	\left\|\partial_{jk}(\boldsymbol\Xi-\bar\zeta\Id)^{-1}\right\|\notag\\
&+\frac3p	\left\|\partial_{jk}(\boldsymbol\Xi-\zeta\Id)^{-1}\right\|_*\cdot	\left\|\partial_{jk}^2(\boldsymbol\Xi-\bar\zeta\Id)^{-1}\right\|+\frac Cp	\left\|\partial_{jk}^3(\boldsymbol\Xi-\bar\zeta\Id)^{-1}\right\|_*.
\end{align*} 
Combining with \eqref{eq:G-derivabound}, it follows that
\begin{align}
	\left|\partial^3_{jk}F(\bW_n)\right|\le&\frac C{p n^{3/2}}. \label{eq:F-third}
\end{align}

We replace the entries of \(\bW_n\) one at a time by those of an independent standard Gaussian array \(\bY_n\). Let $$\bW^{(0)}=\bW_n,\dots,\bW^{(pn)}=\bY_n,$$
 where each \(\bW^{(m)}\) differs from \(\bW^{(m-1)}\) only in the \(m\)-th entry. For a fixed step \(m\), let \((j,k)\) be the position of the replaced entry, with old value \(w_{jk}\) and new value \(y_{jk}\). Fix all other entries and define the one-variable function
\[
g_m(t)=F\bigl(\bW^{(m-1)}\big|_{w_{jk}=t}\bigr).
\]
Then \(g_m(w_{jk})=F(\bW^{(m-1)})\) and \(g_m(y_{jk})=F(\bW^{(m)})\). Hence,   by decomposing the total difference into single-entry replacements and conditioning on the remaining entries, we have
\begin{align}\label{extenon}
\E\left[ F(\bW_n)- F(\bY_n)\right]
=\sum_{m=1}^{pn}\E\left[ F(\bW^{(m-1)})- F(\bW^{(m)})\right]
=\sum_{m=1}^{pn}\E\Bigl[g_m(w_{jk})-g_m(y_{jk})\Bigr].
\end{align}
Expanding \(g_m(t)\) at \(t=0\), it yields
\begin{equation*}
	g_m(t) = g_m(0) + g_m'(0)t + \frac{1}{2}g_m''(0)t^2 + \frac{1}{6}g_m'''(\xi_t)t^3,
\end{equation*}
where \(\xi_t\) lies between \(0\) and \(t\). Substituting \(t=w_{jk}\) and \(t=y_{jk}\), and taking the difference, we obtain 
\[
\bigl|\E[g_m(w_{jk})-g_m(y_{jk})]\bigr|
\le\tfrac16\sup_{\bW}\bigl|\partial_{jk}^3F(\bW)\bigr|\cdot \E\bigl(|w_{jk}|^3+|y_{jk}|^3\bigr)
\le {C}\sup_{\bW}\bigl|\partial_{jk}^3F(\bW)|.
\]
 By \eqref{eq:F-third} and \eqref{extenon}, it gives
\begin{equation*}
	\bigl|\E \left(F(\bW_n)- F(\bY_n)\right)\bigr|\le C\,n^{-1/2}.
\end{equation*}
It has been proved that \(\E F(\bY_n)=o(1)\). Then we deduce  $$|\E F(\bW_n)|\le |\E F(\bY_n)|+C n^{-1/2}=o(1),$$
which proves the first assertion of Proposition~\ref{prop:coordinate-DE}. The second assertion follows by the same argument.

All constants in the replacement bound depend on the entry law only through a common third absolute moment bound. For the interpolated entries \(w_{jk}(\theta)=x_{jk}\sin\theta+y_{jk}\cos\theta\), we have
\[
\sup_{0\le\theta\le\pi/2}\E|w_{jk}(\theta)|^3
\le 4(\E|x_{11}|^3 + \E|y_{11}|^3) < \infty.
\]
Since this bound is independent of \(\theta\), the entry replacement error is uniform along the interpolation.  This establishes both assertions of the proposition uniformly on \(K_\zeta\) and along \(0\le\theta\le\pi/2\), completing the proof.
\end{proof}

\section{}
This section provides two technical ingredients for the Gaussian approximation
and the subsequent rate analysis. First, we express the Gaussian reference
parameters in finite-\(n\) form, so that the bias and variance can be evaluated
from the fixed-point equations and matrix traces used in the sequel, and verify 
their consistency via exact moment checks. Second, we prove that the covariance 
kernel is nonnegative definite before taking the limit, which ensures that the 
limiting Gaussian law and the covariance matrix in the main theorem are well defined.

\subsection{Gaussian reference formulas}
\label{sec:Gaussian}
The Gaussian comparison result follows directly from the real Gaussian case of \cite[Theorem 1.2(ii)]{LiYinZheng2021} (based on \cite[Theorem 2.1(i)]{BaiLiPan2019}). All required conditions—including the \(1/n\) normalization, moment bounds, population assumptions (A2)--(A3), the rank constraint \(\operatorname{rank}(\bT_{2n})\le n\), and the analytic interval \([0,L]\)—are readily satisfied by our model. In the degenerate case where a population matrix vanishes along a subsequence, the statistic and kernels also vanish.

The cited Gaussian covariance formula is expressed via the limiting kernel
\[
d(z,w)=\frac1{zw}
\frac{zg_1(z)-wg_1(w)}{g_2(z)-g_2(w)}
\frac{zg_2(z)-wg_2(w)}{g_1(z)-g_1(w)}.
\]
By subtracting the fixed-point equations in \eqref{eq:fixed-point}, we obtain the exact finite-dimensional identities
\begin{align*}
	zg_{1n}(z)-wg_{1n}(w)
	&=\frac{g_{2n}(z)-g_{2n}(w)}n
	\tr\{\bQ_1(z)\bQ_1(w)\},\notag\\
	zg_{2n}(z)-wg_{2n}(w)
	&=\frac{g_{1n}(z)-g_{1n}(w)}n
	\tr\{\bQ_2(z)\bQ_2(w)\}.
\end{align*}
Hence, the trace-product expressions not only define \(d_n(z,w)\) in \eqref{eq:Delta} while avoiding singularities at vanishing denominators, but their asymptotic limit reduces exactly to the kernel given in \cite[(1.7)]{LiYinZheng2021}.

To express the cited Gaussian mean formula in terms of our finite-\(n\) kernel, we consider the total derivative of \(d_n(z,z)\) defined in \eqref{eq:Delta}. By calculation, it evaluates to
\[
\frac d{dz}d_n(z,z)
=-\frac{2}zd_n(z,z)
-\frac2{n^2z^2}\Bigl[
g_{2n}'(z)\tr \bQ_1^3(z)\tr \bQ_2^2(z)
+g_{1n}'(z)\tr \bQ_1^2(z)\tr \bQ_2^3(z)\Bigr],
\]
which involves the derivatives \(g_{1n}'(z)\) and \(g_{2n}'(z)\). Then,  differentiating the fixed-point equations \eqref{eq:fixed-point} with respect to \(z\), we obtain
\begin{align*}
	z g_{1n}'(z) + g_{1n}(z) &= \frac{\tr(\bQ_1^2(z))}{n} g_{2n}'(z),\\
	z g_{2n}'(z) + g_{2n}(z) &= \frac{\tr(\bQ_2^2(z))}{n} g_{1n}'(z).
\end{align*}
Solving this linear system, it yields
\begin{align*}
	g_{1n}'(z) &= -\frac{1}{z(1 - d_n(z,z))} \left( g_{1n}(z) + \frac{\tr(\bQ_1^2(z))}{nz} g_{2n}(z) \right),\\
	g_{2n}'(z) &= -\frac{1}{z(1 - d_n(z,z))} \left( g_{2n}(z) + \frac{\tr(\bQ_2^2(z))}{nz} g_{1n}(z) \right).
\end{align*}
Substituting these derivatives into the total derivative of \(d_n(z,z)\) and using \eqref{eq:fixed-point}, the finite-\(n\) integrand exactly matches the derivative of the log-determinant term in \cite[(1.6)]{LiYinZheng2021}. Hence, with our resolvent convention, the mean kernel is
\begin{equation*}
	\mu_n^{\rm G}(z)=-\frac12\frac d{dz}
	\log\{1-d_n(z,z)\}.
\end{equation*}
When \(\kappa_4=0\), \eqref{eq:mean-f}--\eqref{eq:cov-f} are the corresponding finite-\(n\) functionals.

To pass to the limit, standard normal-family compactness and uniqueness of the canonical equations (established via \eqref{eq:linearized-canonical} and (A2)) give \(d_n(z,w) \to d(z,w)\) locally uniformly on the contour domain. By Cauchy's integral formula, the derivatives in \eqref{eq:mean-f} and \eqref{eq:cov-f} also converge, so the finite-\(n\) Gaussian parameters differ from their limiting values by \(o(1)\).

As a finite-sample sanity check for the kernels in the LSS approximation, the tests \(f(x)=x\) and \(f(x)=x^2\) yield exact evaluations. By expanding the auxiliary transforms 
\begin{align*}
	g_{2n}(z) = -\frac{\tr\bT_{2n}}{nz} -\frac{\tr\bSigma_n\tr\bT_{2n}^2}{n^2z^2} +O(z^{-3}),\quad {\rm as}\ z \to -\infty,
\end{align*} 
the Stieltjes transform of \(F_n^0\) satisfies
\begin{align*}
	m_n^0(z) &= -\frac{1}{pz} \tr\left[ (\Id + g_{2n}(z)\bSigma_n)^{-1} \right]= -\frac{1}{pz} \tr\left[\Id-g_{2n}(z)\bSigma_n+g_{2n}^2(z)\bSigma_n^2+O(z^{-3}) \right]\\
	&= -\frac{1}{z} - \frac{\tr(\bSigma_n)\tr(\bT_{2n})}{pn z^2} - \frac{\tr(\bSigma_n^2)(\tr\bT_{2n})^2 + (\tr\bSigma_n)^2\tr(\bT_{2n}^2)}{pn^2 z^3} + O(z^{-4}).
\end{align*}
Comparing the coefficients with the general spectral expansion 
\[m_n^0(z) = -\frac{1}{z} - \frac{1}{z^2}\int x dF_n^0 - \frac{1}{z^3}\int x^2 dF_n^0 + O(z^{-4}),\]
 we directly obtain the exact limiting integrals
\[
p\int x\,dF_n^0=\frac{1}{n}(\tr\bSigma_n)(\tr\bT_{2n}), \quad
p\int x^2\,dF_n^0
=\frac{1}{n^2}\tr(\bSigma_n^2)(\tr\bT_{2n})^2+(\tr\bSigma_n)^2\tr(\bT_{2n}^2).
\]

To verify the trace-product representations of the kernels, let \(\bT_{1n}^T\bT_{1n}=(a_{jk})\) and \(\bT_{2n}=(t_{jk})\). By standard expectation over the independent entries, we have
\begin{align*}
	\E\tr\bS_n =\frac1n\sum_{ijk\ell}\E(x_{ij}x_{\ell k})t_{jk}a_{\ell i}=\frac1n(\tr\bSigma_n)(\tr\bT_{2n})
\end{align*}
and
\begin{align*}
	\E\tr\bS_n^2& =\frac1{n^2}\sum_{ijk\ell uvsh}\E(x_{ij}x_{\ell k}x_{uv}x_{hs})t_{jk}t_{vs}a_{\ell i}a_{hu}\\
	&=\frac{1}{n^2} \Big( (\tr\bSigma_n)^2(\tr\bT_{2n})^2 + 2\tr(\bSigma_n^2)\tr(\bT_{2n}^2) \Big) + \frac{\kappa_4}{n^2}\tr\Big((\bT_{1n}^T\bT_{1n})\circ(\bT_{1n}^T\bT_{1n})\Big)\tr(\bT_{2n}\circ\bT_{2n}).
\end{align*}
Then, the exact finite-sample variance is
\begin{align*}
	\Var(\tr\bS_n) &= \E\tr\bS_n^2 - (\E\tr\bS_n)^2 = \frac{2\tr(\bSigma_n^2)\tr(\bT_{2n}^2)}{n^2} + \frac{\kappa_4}{n^2}\tr\Big((\bT_{1n}^T\bT_{1n})\circ(\bT_{1n}^T\bT_{1n})\Big)\tr(\bT_{2n}\circ\bT_{2n}).
\end{align*}

Taking the limit \(z \to -\infty\), the auxiliary transforms vanish (\(g_{1n}, g_{2n} \to 0\)), so the matrices in the kernel definitions reduce to \(\bQ_1(z) \to \bT_{1n}^T\bT_{1n}\) and \(\bQ_2(z) \to \bT_{2n}\). Hence, we obtain
\[
\lim_{z\to-\infty} z^2 d_n(z,z) = \frac{\tr(\bSigma_n^2)\tr(\bT_{2n}^2)}{n^2}, \quad
\lim_{z\to-\infty} z^2 a_n(z,z) = \frac{1}{n^2}\tr\Big((\bT_{1n}^T\bT_{1n})\circ(\bT_{1n}^T\bT_{1n})\Big)\tr(\bT_{2n}\circ\bT_{2n}).
\]
For polynomial test functions \(f(x)=x\) and \(f(x)=x^2\), the contour functionals are entirely determined by their large spectral parameter limits due to Cauchy's integral formula. Substituting these limits into \(L_n(f) = \tr f(\bS_n) - p \int f dF_n^0\), we verify that
\begin{align*}
	\Var L_n(x) &= \lim_{z\to-\infty} z^2\{2d_n(z,z)+\kappa_4a_n(z,z)\}, \\
	\E L_n(x^2) &= \lim_{z\to-\infty} z^2\{d_n(z,z)+\kappa_4a_n(z,z)\}.
\end{align*}
These limits exactly match the direct finite-sample calculations derived above. This confirms that the contour kernels correctly recover the exact moment coefficients.

\subsection{Nonnegative definiteness of the covariance}
\label{sec:Gram-contours}
Write
\begin{equation*}
 K_n(z,w)=-2\log(1-d_n(z,w))+\kappa_4a_n(z,w),\qquad
 \Lambda_f h=-\frac1{2\pi i}\oint_{\cC}f'(z)h(z)\,dz.
\end{equation*}
By \eqref{eq:cov-f} and two contour integrations by parts, we have
\begin{align*}
	V_n(f,h)
	&=\frac{1}{2\pi^2}\oint_{\cC_1}\oint_{\cC_2}
	f'(z)h'(w)\log(1-d_n(z,w))\,dz\,dw\\
	&\qquad
	-\kappa_4\frac{1}{4\pi^2}\oint_{\cC_1}\oint_{\cC_2}
	f'(z)h'(w)a_n(z,w)\,dz\,dw\\
	&=-\frac{1}{4\pi^2}\oint_{\cC_1}\oint_{\cC_2}
	f'(z)h'(w)K_n(z,w)\,dz\,dw
	=(\Lambda_f\otimes\Lambda_h)K_n.
\end{align*}
This rewriting separates the action of the test functions \(f,h\) from the
kernel \(K_n\), and reduces the analysis of \(V_n\) to that of \(K_n\). We
construct a Gram representation of \(K_n\), which then yields the nonnegative
definiteness of the covariance \(V_n(f,h)\).

To this end, we express both kernels as inner products in a common Hilbert
space. Let $\cH_n$ be the real Hilbert space of \(pn\times pn\) matrices equipped
with the Frobenius inner product. For nonreal \(z\), the resolvents
\(\bQ_1(z)\) and \(\bQ_2(z)\) are complex matrices, so we complexify
\(\cH_n\) to accommodate them. On the complexified space, we keep the bilinear
extension $\langle\bA,\bB\rangle_{\rm bil}=\tr(\bA^T\bB)$ for algebraic identities, while norms are always taken with conjugation. Define
\begin{equation*}
 \bF_n(z)=\frac{\bQ_1(z)\otimes \bQ_2(z)}{nz},\qquad
 \cP\bA=\diag(a_{11},\ldots,a_{pn,pn})\quad\text{for }\bA=(a_{jk}).
\end{equation*}
The matrix \(\bF_n(z)\) is chosen so that both kernels become inner
products of the same object. Using \(\tr(\bA\otimes\bB)=\tr(\bA)\tr(\bB)\) and \[
(\bA\otimes\bB)(\bC\otimes\bD)
=(\bA\bC)\otimes(\bB\bD),
\] we have
\begin{align*}
	\langle\bF_n(z),\bF_n(w)\rangle_{\rm bil}
	&=\frac{1}{n^2zw}
	\tr\Bigl\{(\bQ_1(z)\otimes\bQ_2(z))
	(\bQ_1(w)\otimes\bQ_2(w))\Bigr\}\\
	&=\frac{1}{n^2zw}
	\tr\Bigl\{\bigl(\bQ_1(z)\bQ_1(w)\bigr)\otimes(\bQ_2(z)\bQ_2(w))\Bigr\}\\
	&=\frac{1}{n^2zw}
	\tr\{\bQ_1(z)\bQ_1(w)\}
	\tr\{\bQ_2(z)\bQ_2(w)\}
	=d_n(z,w).
\end{align*}
Since \(\cP\) keeps only the diagonal entries of \(\bF_n(z)\), these
entries are
\[
[\cP\bF_n(z)]_{(i,k),(i,k)}
=\frac{[\bQ_1(z)]_{ii}[\bQ_2(z)]_{kk}}{nz}.
\]
Consequently, it follows that
\begin{align*}
	\langle\cP\bF_n(z),\cP\bF_n(w)\rangle_{\rm bil}
	&=\sum_{i=1}^p\sum_{k=1}^n
	[\cP\bF_n(z)]_{(i,k),(i,k)}
	[\cP\bF_n(w)]_{(i,k),(i,k)}\\
	&=\sum_{i=1}^p\sum_{k=1}^n
	\frac{[\bQ_1(z)]_{ii}[\bQ_2(z)]_{kk}}{nz}
	\frac{[\bQ_1(w)]_{ii}[\bQ_2(w)]_{kk}}{nw}\\
	&=\frac{1}{n^2zw}
	\tr\{\bQ_1(z)\circ\bQ_1(w)\}
	\tr\{\bQ_2(z)\circ\bQ_2(w)\}=a_n(z,w).
\end{align*}
Therefore, the difference between the two kernels can be expressed as
\begin{align}
	d_n(z,w)-a_n(z,w)
	&=\langle(\Id-\cP)\bF_n(z),(\Id-\cP)\bF_n(w)\rangle_{\rm bil}.
	\label{eq:three-Grams}
\end{align}
Consequently, \(d_n\), \(a_n\), and \(d_n-a_n\) are respectively the full,
diagonal, and off-diagonal inner products of the same feature matrix
\(\bF_n(z)\). This common Gram structure is the starting point for the Gram
representation of \(K_n\).

We now prove that the contour transforms
of \(K_n\) are nonnegative definite.
\begin{proposition}
\label{prop:positive-kernel}
Assume (A1)--(A3). For all sufficiently large \(n\), the contour transforms
\(V_n(f,h)=(\Lambda_f\otimes\Lambda_h)K_n\) are nonnegative definite for
real analytic test functions \(f,h\).
\end{proposition}
\begin{proof}
By \eqref{eq:full-contour-stability}, the
	logarithm admits the expansion
	\[
	-\log(1-d_n)=\sum_{m\ge1}\frac{d_n^m}{m}.
	\]
Separating the diagonal
and off-diagonal components, we obtain
\begin{equation*}
 K_n=2(d_n-a_n)+(\kappa_4+2)a_n
                      +2\sum_{m\ge2}\frac{d_n^{\,m}}m.
\end{equation*}
All coefficients in this decomposition are nonnegative, since 
\(\kappa_4+2=\E x_{11}^4-1=\Var(x_{11}^2)\ge0\) and \(2/m>0\) for \(m\ge1\).

To represent each term in the decomposition of \(K_n\) as an inner product,
we collect the corresponding feature vectors into the real Hilbert direct sum
\(\cH_n\oplus\cH_n\oplus\bigoplus_{m\ge2}\cH_n^{\otimes m}\) and define
\begin{equation*}
	\boldsymbol\Phi_n(z)=
	\left(\sqrt2(\Id-\cP)\bF_n(z),\
	\sqrt{\kappa_4+2}\,\cP \bF_n(z),\
	\left\{\sqrt{2/m}\,\bF_n(z)^{\otimes m}\right\}_{m\ge2}\right).
\end{equation*}
Since \(\|\bF_n(z)\|_F^2=d_n(z,\bar z)\le\rho<1\) uniformly on a fixed
neighborhood of the contours, the squared norm of the tail in the Hilbert
direct sum is bounded by \(2\sum_{m>M}\rho^m/m\to0\), uniformly there. By the property of tensor products, we have
$$\langle\bF_n(z)^{\otimes m},\bF_n(w)^{\otimes m}\rangle_{\rm bil}=d_n^m(z,w).$$
Together with \eqref{eq:three-Grams}, this yields the Gram representation
\[
K_n(z,w)=\langle\boldsymbol\Phi_n(z),\boldsymbol\Phi_n(w)\rangle_{\rm bil}.
\]

Because the defining series of \(\boldsymbol\Phi_n(z)\) converges uniformly, 
the Hilbert-space integral \(\Lambda_f\boldsymbol\Phi_n\) is well defined, and 
termwise integration is justified. Thus, we can move the contour integrals 
inside the inner product. By Fubini's theorem, we obtain
\[
V_n(f,h) 
= \langle \Lambda_f\boldsymbol\Phi_n, \Lambda_h\boldsymbol\Phi_n \rangle_{\rm bil}.
\] 
To ensure this inner product yields a nonnegative real value, we verify that 
\(\Lambda_f\boldsymbol\Phi_n\) is real. Taking its complex conjugate, we have
\begin{align*}
	\overline{\Lambda_f\boldsymbol\Phi_n} &= \frac{1}{2\pi i}\oint_{\cC} f'(\bar{z})\boldsymbol\Phi_n(\bar{z}) \,d\bar{z}.
\end{align*}
Make the change of variables \(w=\bar{z}\). Since \(\cC\) is a positively 
oriented symmetric contour, the map \(z \mapsto \bar{z}\) reverses its 
orientation and produces a minus sign. Thus
\[
\overline{\Lambda_f\boldsymbol\Phi_n}
= \frac{1}{2\pi i}\left(-\oint_{\cC} f'(w)\boldsymbol\Phi_n(w)\,dw\right)= \Lambda_f\boldsymbol\Phi_n.
\]
Hence, the vector integral is real.  Furthermore,
analyticity on the closed region between \(\cC_1\) and \(\cC_2\), together
with uniform norm convergence of the feature series, makes \(\Lambda_f\boldsymbol\Phi_n\) independent of which of the two
contours is used. Therefore, for any real coefficients \(t_1, \ldots, t_r\), it follows from 
the linearity of the inner product that
\begin{equation*}
	\sum_{jk}t_jt_kV_n(f_j,f_k)=
	\left\|\sum_jt_j(\Lambda_{f_j}\boldsymbol\Phi_n)\right\|^2\ge0.
\end{equation*}
\end{proof}

\section{}
\label{sec:mi-proof}
The proof of Theorem~\ref{thm:mi-clt}  proceeds in three steps. We first establish the uniform bounds 
for the kernel \(d_{n,\rho}\) and the variance \(\sigma_n^2(\rho)\), which 
ensures that the parameters in Theorem~\ref{thm:mi-clt} are well defined. 
Second, we evaluate the contour integrals via the residue theorem to derive 
their explicit expressions. Finally, we apply Theorem~\ref{thm:main} and 
Slutsky's theorem to complete the central limit theorem and the outage rate.
\begin{proof}
We first establish bounds for the kernel \(d_{n,\rho}\) and the variance 
\(\sigma_n^2(\rho)\) at \(z_\rho=-1/\rho\). To this end, 
we start by bounding the auxiliary parameters \(u_{n,\rho}\) and \(v_{n,\rho}\). By the choice of the Stieltjes branch in Section~\ref{sec:statement}, 
\(u_{n,\rho}\) and \(v_{n,\rho}\) are positive for all sufficiently large \(n\). Choose \(M_1,M_2>0\) such that \(\|\bSigma_n\|\le M_1\) and 
\(\|\bT_{2n}\|\le M_2\). The assumptions on \(H_1,H_2\) imply that the normalized traces converge to 
positive limits given by
\begin{align}\label{positi}
\frac{1}{p}\tr\bSigma_n \to \int x\,dH_1(x)>0, \qquad
\frac{1}{n}\tr\bT_{2n} \to \int y\,dH_2(y)>0.
\end{align}
 Substituting \(z_\rho=-1/\rho\) into the fixed-point 
equations \eqref{eq:fixed-point}, we obtain
\begin{align*}
u_{n,\rho} =&\, \frac{\rho}{n}\tr\{\bSigma_n(\Id + v_{n,\rho}\bSigma_n)^{-1}\} 
\le \frac{\rho}{n}\tr\bSigma_n = \rho c_n \left(\frac{1}{p}\tr\bSigma_n\right) \le \rho c_n M_1,\\
v_{n,\rho} = &\,\frac{\rho}{n}\tr\{\bT_{2n}(\Id + u_{n,\rho}\bT_{2n})^{-1}\} 
\le \frac{\rho}{n}\tr\bT_{2n} \le \rho M_2.
\end{align*}

With these bounds on \(u_{n,\rho}\) and \(v_{n,\rho}\), the trace terms satisfy
\begin{align*}
\tr\bQ_1^2(z_\rho)=&\,p\int \frac{x^2}{(1+v_{n,\rho}x)^2}dH_{1n}(x)\ge\frac p{(1+\rho M_1M_2)^2}\int {x^2}dH_{1n}(x),\\
\tr\bQ_2^2(z_\rho)=&\,n\int \frac{y^2}{(1+u_{n,\rho}y)^2}dH_{2n}(y)\ge\frac n{(1+\rho c_nM_1M_2)^2}\int {y^2}dH_{2n}(y).
\end{align*}
Applying the Cauchy--Schwarz inequalities 
\[
\int x^2\,dH_{1n}(x) \ge \left(\int x\,dH_{1n}(x)\right)^2, \qquad
\int y^2\,dH_{2n}(y) \ge \left(\int y\,dH_{2n}(y)\right)^2,
\]   it follows from \eqref{eq:Delta} and \eqref{positi} that
\begin{equation*}
	d_{n,\rho}\ge
	\frac{\rho^2c_n}
	{(1+\rho M_1M_2)^2(1+\rho c_nM_1M_2)^2}\left(\int x\,dH_{1n}(x)\right)^2\left(\int y\,dH_{2n}(y)\right)^2>0.
\end{equation*}
To establish the upper bound, we apply \eqref{eq:fixed-point} and the 
elementary pointwise inequalities
\begin{align*}
	\frac{x^2}{(1+v_{n,\rho}x)^2}
	&\le\frac{M_1}{1+v_{n,\rho}M_1}\frac{x}{1+v_{n,\rho}x}
	\qquad (0\le x\le M_1),\\
	\frac{y^2}{(1+u_{n,\rho}y)^2}
	&\le\frac{M_2}{1+u_{n,\rho}M_2}\frac{y}{1+u_{n,\rho}y}
	\qquad (0\le y\le M_2).
\end{align*}
Applying these to the traces, 
it yields\begin{align*}
	\tr\bQ_1^2(z_\rho)&\le\frac{pM_1}{1+v_{n,\rho}M_1}\int \frac{x}{1+v_{n,\rho}x}dH_{1n}(x)=\frac{nM_1u_{n,\rho}}{\rho(1+v_{n,\rho}M_1)},\\
	\tr\bQ_2^2(z_\rho)&\le\frac{nM_2}{1+u_{n,\rho}M_2}\int \frac{y}{1+u_{n,\rho}y}dH_{2n}(y)=\frac{nM_2v_{n,\rho}}{\rho(1+u_{n,\rho}M_2)}.
\end{align*}
Consequently, we obtain
\begin{equation*}
 d_{n,\rho}\le
 \frac{u_{n,\rho}v_{n,\rho}M_1M_2}{(1+v_{n,\rho}M_1)(1+u_{n,\rho}M_2)}<1.
\end{equation*}
Since the lower and upper bounds of $d_{n,\rho}$
are uniformly bounded away from \(0\) and \(1\), respectively, there exist 
constants \(d_-,d_+\), independent of \(n\), such that
\begin{equation}
	0<d_-\le d_{n,\rho}\le d_+<1
	\label{eq:mi-stability}
\end{equation}
for all sufficiently large \(n\).

Using the uniform bounds for \(d_{n,\rho}\) in \eqref{eq:mi-stability}, we 
next derive a strictly positive lower bound for the variance 
\(\sigma_n^2(\rho)\), 
and show that both the bias and variance parameters are uniformly bounded in \(n\). Since \(0\le a_{n,\rho}\le d_{n,\rho}\) and \(\kappa_4\ge-2\), it follows that
\begin{equation*}
 \sigma_n^2(\rho)
 \ge\frac12\{-\log(1-d_{n,\rho})-d_{n,\rho}\}.
\end{equation*}
Using \(-\log(1-x) \ge x + x^2/2\) for \(x\in(0,1)\) and \eqref{eq:mi-stability}, 
we obtain
\[
-\log(1-d_{n,\rho})-d_{n,\rho}
\ge \frac{d_{n,\rho}^2}{2}.
\]
Therefore, one gets
\begin{equation*}
	\sigma_n^2(\rho)
	\ge \frac{d_-^2}{4} > 0.
\end{equation*}
Conversely, because \eqref{eq:mi-stability} and \(0\le a_{n,\rho} \le d_+\),  \(\sigma_n^2(\rho)\) and \(|\mu_n(\rho)|\) are bounded by
\begin{align*}
	\sigma_n^2(\rho) 
	&\le -\frac{1}{2}\log(1-d_{n,\rho}) + \frac{|\kappa_4|}{4}a_{n,\rho} 
	\le -\frac{1}{2}\log(1-d_+) + \frac{K}{4}d_+, \\
	|\mu_n(\rho)| 
	&\le  \frac{1}{4}\left|\log(1-d_{n,\rho})\right|+ \frac{|\kappa_4|}{4}a_{n,\rho} 
	\le \frac{1}{4}\max\Big\{ \left|\log(1-d_-)\right|, \left|\log(1-d_+)\right| \Big\} + \frac{K}{4}d_+,
\end{align*}
where \(K = \sup_n |\kappa_4| < \infty\). Consequently, we conclude 
that both \(\mu_n(\rho)\) and \(\sigma_n^2(\rho)\) are uniformly bounded in \(n\).

Having established the well-posedness of these parameters, we now derive their 
explicit expressions. Recall that Theorem 5.1 expresses the mean and covariance 
functionals for a generic test function \(f\) via contour integrals involving 
\(f'\). 
For the mutual-information test function \(f_\rho(x) = \frac{1}{2}\log(1+\rho x)\), 
its analytic continuation has the derivative
\[
f_\rho'(z) = \frac{\rho}{2(1+\rho z)} = \frac{1}{2(z-z_\rho)}, \qquad z_\rho = -1/\rho.
\]
We choose the positively oriented contours in \eqref{eq:contour-choice} close 
to \([0,b]\) such that \(z_\rho\) lies outside them.  Let \(h(z)\) be analytic off \([0,b]\) and vanish at 
infinity.  Applying the 
Cauchy integral formula to the exterior of the contour, it yields
\begin{equation}
	\frac1{2\pi i}\oint_{\cC}f_\rho'(z)h(z)\,dz
	= \frac1{2\pi i}\oint_{\cC} \frac{h(z)}{2(z-z_\rho)}\,dz
	=-\frac12h(z_\rho).
	\label{eq:mi-residue}
\end{equation}

To apply \eqref{eq:mi-residue}, we expand the logarithmic term into a power series
\[
\log(1-d_n(z,w))=-\sum_{k\ge1}\frac{d_n^k(z,w)}{k}.
\]
Using \eqref{eq:full-contour-stability}, the series converges uniformly, which permits termwise integration. For the mean functional, after integration by parts, the mean formula in 
Theorem~\ref{thm:main}  takes the form
\begin{align*}
	\mu_n(f_\rho)
	&=-\frac1{4\pi i}\oint_{\cC} f_\rho'(z) 
	\{\log(1-d_n(z,z))-\kappa_4a_n(z,z)\}\,dz\\
	&= \sum_{k\ge1} \frac1{4\pi ki}\oint_{\cC} f_\rho'(z) {d_n^k(z,z)} \,dz 
	+ \frac{\kappa_4}{4\pi i}\oint_{\cC} f_\rho'(z) a_n(z,z)\,dz\\
	&= \sum_{k\ge1} \frac{1}{2k} \left( - \frac12 \cdot d_{n,\rho}^k \right)
	+ \frac{\kappa_4}{2} \left( -\frac12 \cdot a_{n,\rho}\right)\\
	&= -\frac14 \sum_{k\ge1} \frac{d_{n,\rho}^k}{k} 
	- \frac{\kappa_4}{4}a_{n,\rho} = \frac14 \log(1-d_{n,\rho}) - \frac{\kappa_4}{4}a_{n,\rho}
	=\mu_n(\rho).
\end{align*}
Similarly, for the covariance, using \eqref{eq:mi-residue} termwise in both 
variables, it gives
\begin{align*}
	V_n(f_\rho,f_\rho)
	&=\frac1{(2\pi i)^2}\oint_{\cC_1}\oint_{\cC_2}
	f_\rho'(z)f_\rho'(w) \{-2\log(1-d_n(z,w))+\kappa_4a_n(z,w)\}\,dz\,dw\\
		&=-\sum_{k\ge1}\frac1{2\pi k i}\oint_{\cC_1}
	f_\rho'(z) {d_n^k(z,z_{\rho})}\,dz-\frac{\kappa_4}{4\pi i}\oint_{\cC_1}
	f_\rho'(z) a_n(z,z_{\rho})\,dz\\
	&= \frac12 \sum_{k\ge1} \frac{d_{n,\rho}^k}{k} + \frac{\kappa_4}{4}a_{n,\rho}= -\frac12\log(1-d_{n,\rho}) + \frac{\kappa_4}{4}a_{n,\rho}
	=\sigma_n^2(\rho).
\end{align*}
As \(f_\rho(x)\) is analytic on the domain containing \([0,b]\), Theorem~\ref{thm:main} yields the Gaussian approximation for \(I_n(\rho)-\mathcal I_n(\rho)\) with the derived parameters.

To obtain the normalized limit, we employ a standard subsequence argument.  For any arbitrary subsequence, we can extract a further 
subsequence along which \(\mu_n(\rho)\to\mu\) and \(\sigma_n^2(\rho)\to\sigma^2>0\). 
Along this convergent subsequence, Theorem~\ref{thm:main} and Lévy's continuity 
theorem imply
\[
I_n(\rho)-\mathcal I_n(\rho)\ \Rightarrow\ N(\mu,\sigma^2).
\]
By Slutsky's theorem, the normalized statistic converges to \(N(0,1)\) along 
this subsequence, i.e.,
\[
\frac{I_n(\rho)-\mathcal I_n(\rho)-\mu_n(\rho)}{\sigma_n(\rho)}
\ \xrightarrow{D}\ N(0,1).
\]
Since this limit is independent of the chosen subsequence, the convergence 
holds for the full sequence. This proves the central limit theorem. Finally, 
substituting the definition of the rate \(r_{n,\alpha}\) and using the continuity 
of the standard normal distribution function \(\Phi\), we obtain
\[
{\rm P}\{I_n(\rho)<r_{n,\alpha}\}
={\rm P}\left\{
\frac{I_n(\rho)-\mathcal I_n(\rho)-\mu_n(\rho)}{\sigma_n(\rho)}
<\Phi^{-1}(\alpha)\right\}\longrightarrow\Phi(\Phi^{-1}(\alpha))=\alpha.
\]
This completes the proof of Theorem~\ref{thm:mi-clt}.
\end{proof}

\end{document}